%% file: paper.tex
\documentclass[11pt]{article}
\usepackage[margin=1in]{geometry}
\usepackage{amsmath,amssymb,amsthm,mathtools,booktabs,tabularx,microtype}
\usepackage{algorithm,algpseudocode,needspace,tikz,placeins}
\usepackage{comment}
\usetikzlibrary{arrows.meta,positioning,decorations.pathreplacing,calc}
\usepackage[nottoc,notlot,notlof,notindex]{tocbibind}
\usepackage[colorlinks=true,linkcolor=blue,citecolor=blue,urlcolor=blue,linktoc=all]{hyperref}
\usepackage{aliascnt}
\usepackage{cleveref}
\makeatletter
\def\theHALG@line{\arabic{algorithm}.\arabic{ALG@line}}
\makeatother
\Crefname{equation}{Eq.}{Eqs.}
\newtheorem{theorem}{Theorem}[section]

\newaliascnt{lemma}{theorem}
\newtheorem{lemma}[lemma]{Lemma}
\aliascntresetthe{lemma}
\newaliascnt{proposition}{theorem}
\newtheorem{proposition}[proposition]{Proposition}
\aliascntresetthe{proposition}
\newaliascnt{corollary}{theorem}
\newtheorem{corollary}[corollary]{Corollary}
\aliascntresetthe{corollary}
\newaliascnt{definition}{theorem}
\newtheorem{definition}[definition]{Definition}
\aliascntresetthe{definition}
\newcommand{\ket}[1]{\lvert #1\rangle}
\newcommand{\bra}[1]{\langle #1\rvert}
\newcommand{\norm}[1]{\left\lVert #1\right\rVert}
\newcommand{\poly}{\operatorname{poly}}
\newcommand{\polylog}{\operatorname{polylog}}
\DeclareMathOperator{\diag}{diag}

\title{Efficient Quantum Hahn and Jacobi Transforms via Clebsch–Gordan Coupling}
\author{
  Chaowen Guan\\
  University of Cincinnati
  \and
  Akshit Katiyar\\
  Pennsylvania State University
}
\date{}
\begin{document}
\maketitle
\begin{abstract}
We give quantum circuits for Clebsch–Gordan, Hahn, and Jacobi transforms whose gate and ancilla-qubit counts are polylogarithmic in all relevant input parameters. The implied constants are independent of the input parameters.
\begin{itemize}
\item \textbf{Clebsch--Gordan.} Previous circuits either couple one
spin-\(\tfrac12\) at a time~\cite{bch} or pass through a Hahn circuit derived from
an \(\mathrm{SU}(2)\) Fourier transform~\cite{prakashsu2}. We couple two arbitrary spins
directly using coherent spin rotations and lowest-weight preparation.
The circuit acts on superpositions of spin labels with gate count
polylogarithmic in the spin sizes and the inverse error. Its inverse
supplies the integer Hahn
subroutine. For two same-sign \(\mathfrak{su}(1,1)\) discrete-series
factors with indices in \(\tfrac12\mathbb Z_{>0}\) held in registers, the
inverse transform reduces to one call of the compact circuit.

\item \textbf{Hahn.} A restriction of the inverse compact transform to a fixed total spin component, followed by a diagonal phase, gives the normalized Hahn transform at nonnegative integer parameters. Basis conversion from a nearby integer pair extends the transform to real \(a,b>-1\).

\item \textbf{Jacobi.} For real \(a,b>-1\), a padded Hahn transform with a diagonal weight correction gives normalized Jacobi synthesis on equispaced grids with parameter-dependent endpoint offsets. The same circuit also approximates continuum Jacobi synthesis in \(L^2\) after embedding its output as weighted functions on the grid cells.

\item \textbf{Extensions and applications.} Parameter reflection covers Hahn parameters \(a,b<-L\) in dimension \(L+1\). An exact reduction to effective parameters gives generalized Jacobi synthesis for all real indices. We also give circuits for fast-forwarding the Hahn spectral operator and synthesizing spherical harmonics on an equal-area grid.
\end{itemize}
\end{abstract}

\tableofcontents 

\section{Introduction}\label{sec:intro}
The quantum Fourier transform (QFT) is the basic example of a dense unitary that a quantum computer applies exponentially faster than a classical computer can write it down. Orthogonal-polynomial transforms are its natural generalization. Throughout, ket notation denotes normalized quantum states. Let $Q_0,\ldots,Q_L$ be polynomials orthogonal on nodes $x=0,\ldots,L$ with positive weights $w(x)$ and squared norms $h_n$. The normalized transform is the real orthogonal matrix with entries $\sqrt{w(x)/h_n}\,Q_n(x)$: it maps $\ket n$ to the normalized vector of values of $Q_n$. A quantum polynomial transform acts on a superposition of degree labels stored in $\lceil\log_2(L+1)\rceil$ qubits. The challenge is to implement this action on every coherent input without listing or loading the entries of the dense matrix.

Classical fast algorithms apply such transforms with $\widetilde O(L)$ arithmetic operations~\cite{driscoll,potts}. Efficient quantum circuits are known for the Hermite~\cite{jain,guan2026efficientquantumhermitetransform} and Kravchuk~\cite{guan} transforms. A concurrent preprint by Prakash et al.~\cite{prakashsu2} gives polylogarithmic circuits for both the Hahn and Jacobi transforms with \emph{nonnegative} integer parameters.

In the Askey scheme, Hahn polynomials sit one level above Kravchuk polynomials. They express the Clebsch--Gordan coefficients of $\mathrm{SU}(2)$~\cite{koornwinder} and describe the spherical functions of the Johnson scheme~\cite{delsarte,dunkl} and Jacobi polynomials are their continuum limit~\cite{dlmf}. We give Hahn synthesis and equispaced Jacobi synthesis circuits with complexity bounds uniform over real $a,b>-1$. We take $a,b>-1$ to be fixed real parameters unless we display their dependence explicitly. The input to each polynomial transform is a coherent state $\ket c=\sum_n c_n\ket n$ with $\|c\|_2=1$. The Hahn transform is an $(L+1)\times(L+1)$ change of basis. For Jacobi synthesis with $N$ retained degrees, the equispaced sampling transform is an $M\times N$ matrix with $M=L+1$, whose output gives one scaled sample per grid point.

\paragraph{Clebsch--Gordan transform.} For two spins of sizes \(j_1,j_2\), let \(\ket{m_1,m_2}\) be the product basis, where \(m_i=-j_i,\ldots,j_i\) is the \(z\)-component of spin \(i\). The coupled basis \(\ket{j,m}\) records the total spin \(j\) and total \(z\)-component \(m\), with \(j=|j_1-j_2|,\ldots,j_1+j_2\) and \(m=-j,\ldots,j\). The Clebsch--Gordan transform \(C\) is the change of basis from product to coupled labels. With integer register labels \(K_i=2j_i\) and \(x_i=m_i+j_i\), its inverse acts as
\begin{equation}\label{eq:cg-transform}
 C^\dagger\ket{K_1,K_2,2j,2m}
 =\sum_{\substack{0\le x_i\le K_i\ (i=1,2)\\ m_1+m_2=m}}
 c^{j,m}_{m_1,m_2}\ket{K_1,K_2,x_1,x_2},
\end{equation}
where \(c^{j,m}_{m_1,m_2}\) are the Condon--Shortley Clebsch--Gordan coefficients~\cite[Eq.~34.1.1]{dlmf} multiplied by \((-1)^{j_1+j_2-j}\). For example, at \(j_1=j_2=\tfrac12\), the \(m=0\) block is
\[
 C^\dagger\big|_{m=0}=\frac1{\sqrt2}\begin{pmatrix}1&1\\1&-1\end{pmatrix},
\]
with product rows ordered by \(m_1=-\tfrac12,\tfrac12\) and coupled columns ordered by \(j=1,0\).

For two positive or two negative discrete-series factors of \(\mathfrak{su}(1,1)\), the transform preserves the total excitation \(L=r_1+r_2\), where \(r_i\) is the excitation of factor \(i\). At fixed \(L\), the product labels \((x,L-x)\) for \(x=0,\ldots,L\) give an \((L+1)\)-dimensional block. \Cref{sec:su11-cg} describes these blocks and their register encoding.

\paragraph{Hahn transform.} For $L\ge1$, define
\begin{equation}\label{eq:hahn-polynomial}
Q_n(x;a,b,L)={}_3F_2\left(
\begin{matrix}-n,n+a+b+1,-x\\a+1,-L\end{matrix};1\right),
\quad 0\le n,x\le L,
\end{equation}
where the hypergeometric sum terminates at $\min(n,x)$. For each node $x\in\{0,\ldots,L\}$, let $w_{\rm H}(x)$ be its Hahn weight and define
\begin{equation}\label{eq:hahn-target-definitions}
w_{\rm H}(x)=\frac{(a+1)_x(b+1)_{L-x}}{x!(L-x)!},\quad
h_n=\sum_{x=0}^Lw_{\rm H}(x)Q_n(x;a,b,L)^2,\quad
(U_{\rm H})_{x,n}=\sqrt{\frac{w_{\rm H}(x)}{h_n}}Q_n(x;a,b,L).
\end{equation}
Here the rising factorial $(z)_k=z(z+1)\cdots(z+k-1)$ and $(z)_0=1$. The matrix is real orthogonal and its columns are positive at $x=0$. For $L=0$, set $U_{\rm H}=[1]$. For example, at $a=b=0$ and $L=1$, the normalized Hahn matrix is the Hadamard matrix
\[
 U_{\rm H}=\frac1{\sqrt2}\begin{pmatrix}1&1\\1&-1\end{pmatrix}.
\]

\paragraph{Continuum Jacobi synthesis.} For $u,v>0$, Euler's beta integral gives~\cite[Eq.~(5.12.1)]{dlmf}
\begin{equation}\label{eq:beta-function}
 \operatorname{Beta}(u,v)
 =\int_0^1 t^{u-1}(1-t)^{v-1}\,dt
 =\frac{\Gamma(u)\Gamma(v)}{\Gamma(u+v)}.
\end{equation}
For $a,b>-1$, let
\begin{equation}\label{eq:jacobi-weight}
w_{\rm J}(x)=\frac{x^a(1-x)^b}{\operatorname{Beta}(a+1,b+1)},\qquad 0<x<1.
\end{equation}
The weight $w_{\rm J}$ integrates to one on $[0,1]$. Let $P_n^{(a,b)}(x)$ be the standard degree-$n$ Jacobi polynomial with parameters $a,b$ on $[-1,1]$~\cite[Table~18.3.1]{dlmf}. Its shifted, normalized version on $[0,1]$ is
\begin{equation}\label{eq:jacobi-normalized-polynomial}
 p_n(t)=\frac{P_n^{(a,b)}(1-2t)}
 {\bigl(\int_0^1 w_{\rm J}(u)[P_n^{(a,b)}(1-2u)]^2\,du\bigr)^{1/2}}.
\end{equation}
These polynomials satisfy $\int_0^1p_m(t)p_n(t)w_{\rm J}(t)\,dt=\delta_{m,n}$ and $p_n(0)>0$. The normalized Jacobi function of Arenas and Ciaurri~\cite[Sec.~1]{arenasciaurri} takes the following form on $[0,1]$ after the change of variables $x=1-2t$.
\begin{equation}\label{eq:jacobi-normalized-function}
 \psi_n(t)=\sqrt{w_{\rm J}(t)}\,p_n(t).
\end{equation}
The continuous Jacobi synthesis map \(F_Nc=\sum_{n<N}c_n\psi_n\) is an isometry from \(\mathbb C^N\) into \(L^2([0,1],dt)\). \Cref{sec:jacobi} defines the matrix of the discretized Jacobi transform on an equispaced grid (\Cref{eq:paper0-target}) and the normalized quantum states obtained from its columns.

\subsection{Results}\label{sec:results}

\begin{table}[!htb]
\centering
\footnotesize
\setlength{\tabcolsep}{4pt}
\renewcommand{\arraystretch}{1.04}
\begin{tabularx}{\textwidth}{@{}
  >{\raggedright\arraybackslash}p{.22\textwidth}
  >{\raggedright\arraybackslash}p{.16\textwidth}
  >{\raggedright\arraybackslash}p{.13\textwidth}
  l
  >{\raggedright\arraybackslash}X@{}}
\toprule
Construction & Parameter range & Target & Gate upper bound & Parameter dependence \(S\)\\
\midrule
\multicolumn{5}{@{}l}{\textbf{Clebsch--Gordan transforms}}\\
\addlinespace[2pt]
Bacon--Chuang--Harrow~\cite{bch}\({}^*\) &
 spin \(j_1\), \(j_2=\tfrac12\) &
 \(\mathfrak{su}(2)\) coupling & \(\poly(X)\) &
 \(D+2\)\\
Prakash et al.~\cite[Thm.~7.9]{prakashsu2} & spins \(j_1,j_2\) &
 \(\mathfrak{su}(2)\) coupling & \(\poly(X)\) &
 \(D+2\)\\
This work (Thm.~\ref{thm:hahn-clebsch-gordan}) & spins \(j_1,j_2\) &
 \(\mathfrak{su}(2)\) coupling & \(\widetilde O(X^3\log(1/\epsilon))\) &
 \(D+2\)\\
This work (Thm.~\ref{thm:su11-clebsch-gordan}, Cor.~\ref{cor:su11-negative-clebsch-gordan}) &
 \(2k_1,2k_2\in\mathbb Z_{>0}\), same-sign series &
 \(\mathfrak{su}(1,1)\) inverse, coherent \(L\) &
 \(\widetilde O(X^3\log(1/\epsilon))\) & \(D+2\)\\
This work (Cor.~\ref{cor:su11-general}) &
 classical \(k_1,k_2>0\), same-sign series &
 \(\mathfrak{su}(1,1)\) inverse, fixed \(L\) & \(\widetilde O(X^5)\) &
 \(\frac{(L+2)(1+k_1+k_2)}{\min\{1,k_1,k_2\}}\)\\
\midrule
\multicolumn{5}{@{}l}{\textbf{Hahn transform}}\\
\addlinespace[2pt]
Prakash et al.~\cite[Thm.~7.6]{prakashsu2} & nonnegative integers \(a,b\) &
 dimension \(L+1\) & \(\poly(X)\) &
 \(L+a+b+2\)\\
Sethi--Bao~\cite[Thm.~1]{sethibao}\({}^\dagger\) &
 rational \(a,b>-\tfrac12\) & dimension \(L+1\) &
 \(\poly(X,b_{\rm in})\) &
 \(L+2\)\\
This work (Cor.~\ref{thm:hahn-integer}) & nonnegative integers \(a,b\) &
 dimension \(L+1\) & \(\widetilde O(X^3\log(1/\epsilon))\) &
 \(2L+a+b+2\)\\
This work (Thm.~\ref{thm:main}) & real \(a,b>-1\) & dimension \(L+1\) &
 \(\widetilde O(X^5)\) & \(\frac{(L+2)(A_*+2)}{\delta_*}\)\\
This work (Thm.~\ref{thm:hahn-special-implementation}) &
 exactly \(a,b\in\{-\tfrac12,\tfrac12\}\) & dimension \(L+1\) &
 \(\widetilde O(X^3)\) & \(L+2\)\\
This work (Cor.~\ref{cor:hahn-second-regime}) &
 \(a=-L-u\), \(b=-L-v\), real \(u,v>0\) & dimension \(L+1\) &
 \(\widetilde O(X^5)\) & \(\frac{(L+2)(A_*+2)}{\delta_*}\)\\
\midrule
\multicolumn{5}{@{}l}{\textbf{Jacobi transform}}\\
\addlinespace[2pt]
Prakash et al.~\cite[Thm.~7.2]{prakashsu2} & nonnegative integers \(a,b\) &
 polar encoding at \(j/M\) & \(\poly(X)\) & \(D+2\)\\
This work (Thm.~\ref{thm:jacobi-complete}) &
 nonnegative integers \(a,b\) in binary & midpoint samples &
 \(\widetilde O(X^3\log(1/\epsilon))\) &
 \((N+2)(a+b+2)\)\\
This work (Thm.~\ref{thm:jacobi-complete}) & real \(a,b>-1\) &
 equispaced samples & \(\widetilde O(X^5)\) &
 \(\frac{(N+2)(A_*+4)}{\delta_*}\)\\
This work (Thm.~\ref{thm:jacobi-complete}) &
 exactly \(a,b\in\{-\tfrac12,\tfrac12\}\) &
 equispaced samples & \(\widetilde O(X^3)\) & \(N+2\)\\
This work (Cor.~\ref{cor:jacobi-generalized-midpoints}) &
 \(a,b\in\mathbb R\) (generalized) & equispaced samples &
 \(\widetilde O(X^5)\) & \(\frac{(N+2)(A_*+4)}{\delta_*}\)\\
\bottomrule
\end{tabularx}
\par\medskip
\begin{minipage}{\textwidth}\footnotesize
\({}^*\) The Bacon--Chuang--Harrow bound is for one coupling step,
including reversible arithmetic on \(O(\log(D+2))\)-bit labels and
rotation synthesis.
\par
\({}^\dagger\) Sethi and Bao~\cite[Theorem~1]{sethibao} give a
polynomial bound in \(X\) and the rational input bit length \(b_{\rm in}\)
for each fixed compact rectangle in \((-1/2,\infty)^2\). Their generator
bound~\cite[Theorem~7]{sethibao} also gives the fixed-real-parameter
guarantee by binary approximation.
\end{minipage}
\caption{Define \(X=\lceil\log_2(S/\epsilon)\rceil\),
where \(S\) is the scale in the last column. The compact rows use the common cutoff \(2j_1+2j_2\le D\). For Prakash et al.’s Jacobi circuit, the common cutoff \(D\) bounds \(2(N-1)+a+b\) throughout the input support. The half-integer discrete-series circuits support superpositions under \(2L+2k_1+2k_2-2\le D\). Same-sign series means two positive or two negative factors. Our bounds count arbitrary one- and two-qubit gates. Prior-work bounds follow their stated gate models.}
\label{tab:results}
\end{table}


We give quantum circuits for the \(\mathfrak{su}(2)\) and
\(\mathfrak{su}(1,1)\) Clebsch--Gordan transforms, the Hahn transform,
and Jacobi synthesis on equispaced grids. The gate and ancilla-qubit
counts are jointly polylogarithmic in all relevant input parameters,
with absolute implied constants. For real parameters, the bounds
include their magnitudes and inverse distances to the boundaries of
the admissible ranges.

Our direct \(\mathfrak{su}(2)\) circuit couples two arbitrary spins
and supplies the integer Hahn circuit. It also gives inverse
\(\mathfrak{su}(1,1)\) coupling for two positive or two negative
discrete-series factors whose representation indices are positive
integers or half-integers. Our Hahn and Jacobi circuits cover real
\(a,b>-1\). Exact reductions extend the Hahn transform in dimension
\(L+1\) to \(a,b<-L\) and generalized Jacobi synthesis to all real
indices. 

Use \((a_*,b_*)=(a,b)\) when \(a,b>-1\), and
\((a_*,b_*)=(-b-L-1,-a-L-1)\) for Hahn at \(a,b<-L\).
For generalized Jacobi, set \(c_*=c\) if \(c>-1\) and \(c_*=-c\)
if \(c\le-1\), for \(c\in\{a,b\}\).
Put \(A_*=\max\{\tfrac12,a_*,b_*\}\) and
\(\delta_*=\min\{\tfrac12,1+a_*,1+b_*\}\). Table~\ref{tab:results} compares the parameter ranges and
gate bounds with prior work.

We count arbitrary one- and two-qubit gates as elementary. The
circuits for general real parameters take binary fixed-point
approximations and certified bounds as classical inputs. For a size
or cutoff \(D\) and target error \(\epsilon\), write \(B_D=\log_2((D+2)/\epsilon)\).

\begin{theorem}[$\mathfrak{su}$(2) Clebsch--Gordan transform]
\label{thm:clebsch-gordan-intro}
Let \(D\ge1\) and \(0<\epsilon<1/10\). A quantum circuit approximates the Clebsch--Gordan transform of two spins on arbitrary superpositions of spin and magnetic labels with \(2j_1+2j_2\le D\). The \(\ell_2\) error on the data and ancilla qubits together is at most \(\epsilon\). The gate and ancilla-qubit counts are polylogarithmic in \(D+2\) and \(1/\epsilon\). The same guarantees hold for the inverse transform.
\end{theorem}

\Cref{thm:hahn-clebsch-gordan} states this result formally. The circuit uses coherent spin rotations and lowest-weight preparation. Restricting the inverse transform to a fixed value of the total spin component along \(z\) and applying a diagonal phase gives the integer-parameter Hahn transform (\Cref{thm:hahn-integer}).

\begin{theorem}[\(\mathfrak{su}(1,1)\) Clebsch--Gordan transform]
\label{thm:su11-intro}
Let \(0<\epsilon<1/10\). A quantum circuit approximates the inverse \(\mathfrak{su}(1,1)\) Clebsch--Gordan transform for two positive discrete-series representations or two negative discrete-series representations. For every supported input state, the \(\ell_2\) error on the data and ancilla qubits together is at most \(\epsilon\).

For positive integer \(2k_1,2k_2\) and \(D\ge1\), the circuit supports superpositions of representation and excitation labels with \(2L+2k_1+2k_2-2\le D\). The gate and ancilla-qubit counts are polylogarithmic in \(D+2\) and \(1/\epsilon\). For fixed total excitation \(L\ge0\) and arbitrary classically supplied \(k_1,k_2>0\), both counts are polylogarithmic in \(L+2\), \(1/\epsilon\), the magnitudes of \(k_1,k_2\), and their inverses.
\end{theorem}
Although the underlying representations are infinite-dimensional, conservation of total excitation decomposes the Clebsch--Gordan transform into exact finite-dimensional unitary blocks. Consequently, implementing an individual block introduces no error from truncating the representation.

To our knowledge, this is the first quantum algorithm for these blocks whose gate and ancilla-qubit counts are jointly polylogarithmic in the excitation level, the representation indices, their inverses, and the inverse target error, for arbitrary classically supplied indices $k_1,k_2>0$.
\Cref{thm:su11-clebsch-gordan} covers two positive discrete-series factors, \Cref{cor:su11-negative-clebsch-gordan} transfers it to two negative factors, and \Cref{cor:su11-general} treats arbitrary \(k_1,k_2>0\) at fixed total excitation through the Hahn transform.

\begin{theorem}[Hahn transform]
\label{thm:hahn-intro}
Let \(L\ge1\), \(0<\epsilon<1/10\), and let \(a,b\) be real with either \(a,b>-1\) or \(a,b<-L\). Our quantum circuit approximates the corresponding \((L+1)\)-dimensional normalized Hahn transform. For every input state, the \(\ell_2\) error on the data and ancilla qubits together is at most \(\epsilon\).

The gate and ancilla-qubit counts are polylogarithmic in \(L+2\), \(1/\epsilon\), the magnitudes of \(a,b\), and their inverse distances from \(-1\) in the first regime or from \(-L\) in the second.
\end{theorem}

\Cref{thm:main} gives the formal statement for \(a,b>-1\), with the certified bounds and input precision specified in \Cref{sec:hahn-transport-implementation}. \Cref{cor:hahn-second-regime} reduces the regime \(a,b<-L\) to the first one through effective parameters. The integer Hahn circuit of \Cref{thm:hahn-integer} works on superpositions of nonnegative integer labels \(L,a,b\) with \(2L+a+b\le D\) and uses \(\widetilde O(B_D^3\log(1/\epsilon))\) gates and \(\widetilde O(B_D^2)\) ancilla qubits. For the exactly specified effective pairs \(a_*,b_*\in\{-\tfrac12,\tfrac12\}\), the direct Kravchuk reduction gives \(\widetilde O(B_{L+1}^3)\) gates and \(O(B_{L+1}^2)\) ancilla qubits (\Cref{thm:hahn-special-implementation,cor:hahn-second-regime}).

\begin{theorem}[Jacobi transform]
\label{thm:jacobi-intro}
Let \(N\ge1\), \(0<\epsilon<1/10\), and \(a,b\in\mathbb R\). Our quantum circuit approximates the Jacobi transform on the equispaced grid. For every \(N\)-dimensional input state, the \(\ell_2\) error on the data and ancilla qubits together is at most \(\epsilon\). The result also covers the generalized Jacobi transform when either parameter is at most \(-1\).

The gate and ancilla-qubit counts are polylogarithmic in \(N+2\), \(1/\epsilon\), the magnitudes of \(a,b\), and the inverse distance from \(-1\) for each parameter above \(-1\).
\end{theorem} 

\Cref{thm:jacobi-complete} gives the formal statement for \(a,b>-1\), and \Cref{cor:jacobi-generalized-midpoints} extends it to the generalized transform through effective parameters. For \(a,b>-1\), \Cref{cor:jacobi-continuum} also shows that the same circuit approximates \(F_N\) in \(L^2\) to error at most \(\epsilon\) after interpreting each output label as the normalized restriction of \(\sqrt{w_{\rm J}}\) to its cell.

The complexity bounds assume the parameter bits are supplied and include reversible arithmetic. For longer parameter encodings, allocate half the input approximation tolerance to the supplied values and half to rounding them to the working format. Exact specifications for special branches are retained. The classical preprocessing cost includes reading and rounding the supplied bits. Appendix~\ref{app:finite-gate-sets} gives the finite-gate bounds.

\paragraph{Concurrent work on the Hahn and Jacobi transforms.} Sethi and Bao~\cite[Theorem~1]{sethibao} use a special-parameter Kravchuk reduction and simulate parameter changes for rational $a,b$ in a fixed compact rectangle in $(-\tfrac12,\infty)^2$. Our real Hahn circuit uses an integer reference transform and a bound on the sum of the simulation normalizations. This gives a uniform complexity bound for real $a,b>-1$.

Prakash et al.~\cite{prakashsu2} give polylogarithmic Hahn and Jacobi circuits for nonnegative integer parameters held in quantum registers. Their Hahn construction uses Jacobi analysis from the $\mathrm{SU}(2)$ Fourier transform. Our integer Hahn circuit uses a direct Clebsch--Gordan transform, which also supplies the integer reference transform in the real-parameter construction.

For the shared Jacobi parameter range, both circuits approximate the
same continuum synthesis map. Prakash et al.~\cite[Sec.~5.1 and
Theorem~7.2]{prakashsu2} use the polar encoding of samples at
\(j/M\). The target in \Cref{eq:paper0-target} uses weighted samples at
equispaced interior nodes with parameter-dependent endpoint offsets.

\subsection{Technical overview}\label{sec:overview}

\subsubsection{Quantum \texorpdfstring{\(\mathfrak{su}(2)\)}{su(2)} Clebsch--Gordan transform}
Our circuit implements the inverse map in \Cref{eq:cg-transform}. For fixed spin sizes \(j_1,j_2\), the Clebsch--Gordan coefficients in the phase convention of \Cref{lem:hahn-spin-basis} are given by the Wigner \(3j\) formula~\cite[Eq.~34.1.1]{dlmf}
\[
 c^{j,m}_{m_1,m_2}
 =(-1)^h(-1)^{j_1-j_2+m}\sqrt{2j+1}
   \begin{pmatrix}
    j_1 & j_2 & j\\
    m_1 & m_2 & -m
   \end{pmatrix},
 \qquad h=j_1+j_2-j.
\]
The \(3j\) symbol has a finite factorial formula~\cite[Eqs.~34.2.4--34.2.5]{dlmf}.

By \Cref{lem:hahn-spin-basis}, applying the total raising operator \(j+m\) times to \(C^\dagger\ket{j,-j}\) and normalizing gives \(C^\dagger\ket{j,m}\). We use \(C^\dagger\ket{j,-j}\) as a common reference vector in each spin sector and prepare it in the product basis by \Cref{lem:hahn-lowest-weight-circuit}. For a general input, we coherently record components of the total spin and use the records to choose a rotation toward the lowest weight. Let \(V_s,V_t\) implement these operations in the product and coupled bases, respectively. They obey \((C\otimes I)V_s=V_t C\), with \(I\) acting on the records.

Let \(\Pi\) project onto coupled labels with \(m=-j\). We reverse the amplified lowest-weight preparation on the product side and select the lowest weight directly on the coupled side. The ideal blocks are
\[
 B_s=(\Pi C\otimes I)V_s
    =(\Pi\otimes I)V_t C=B_t C.
\]
Both blocks have success probability bounded below by a constant on every input state. Amplification preserves the block identity. \Cref{alg:hahn-clebsch-gordan} applies the amplified coupled-basis circuit followed by the inverse amplified product-basis circuit to approximate \(C^\dagger\). The spin rotations use the two-mode mixer and uniform Hermite grid estimates of Guan, Katiyar, and Luo~\cite[Theorem~3 and Lemma~24]{guan2026efficientquantumhermitetransform}.

\subsubsection{Quantum \texorpdfstring{\(\mathfrak{su}(1,1)\)}{su(1,1)} Clebsch--Gordan transform}
The discrete-series representations are infinite-dimensional. Conservation of total excitation \(L\) decomposes the inverse transform into exact \((L+1)\)-dimensional blocks (\Cref{lem:su11-excitation-blocks}). The product excitations are \(x,L-x\), as illustrated in \Cref{fig:su11-excitation-blocks}. The coupled label \(n\) specifies the summand with index \(k_1+k_2+n\) and excitation \(L-n\).

\input{figure_excitation_blocks}

When \(2k_1,2k_2\) are positive integers, put \(a=2k_1-1\), \(b=2k_2-1\), and \(q=(a+b)/2\). Use compact spins with \(2j_1=L+b\), \(2j_2=L+a\) and total \(z\)-component \(m=-q\). The embeddings \(E_{\rm c}\) and \(E_{\rm p}\) send \(n\) to the compact coupled label \((q+n,-q)\) and \(x\) to the product occupations \((x,L-x)\), respectively, at these spin sizes. Matching the coupling operators and phases gives
\[
 C_{1,1;L}^{\dagger}=Z E_{\rm p}^{\dagger} C^{\dagger}E_{\rm c},
 \qquad Z\ket x=(-1)^x\ket x
\]
by \Cref{lem:su11-compact-reduction}. In \Cref{alg:su11-clebsch-gordan}, we compute the compact labels coherently, apply the compact inverse transform, apply the parity phase to the first occupation register, and clear the redundant labels.

For classically supplied \(k_1,k_2>0\) at fixed \(L\), the block is \(U_{\rm H}(2k_1-1,2k_2-1;L)\), so the Hahn circuit implements it (\Cref{cor:su11-general}). The inherited phases of \Cref{cor:su11-negative-clebsch-gordan} give the same blocks for two negative discrete-series factors.

\subsubsection{Quantum Hahn transform}\label{sec:hahn-overview}
\paragraph{Nonnegative integer parameters.} Set \(s=(a+b)/2\) and use the spins \(2j_1=L+b\) and \(2j_2=L+a\). On the subspace of weight \(-s\), identify \(\ket{x,L-x}\) with \(\ket x\). The Hahn identity in \Cref{lem:hahn-spin-restriction} is
\[
 U_{\rm H}(a,b;L)\ket n=Z C^\dagger\ket{s+n,-s},
 \qquad Z\ket x=(-1)^x\ket x .
\]
Thus \Cref{alg:hahn-integer} calls the inverse Clebsch--Gordan circuit once and uses exact relabeling and phase operations.

\paragraph{Basis conversion for real parameters.} Given approximations \((a',b')\), take the integer reference \(U_0=U_{\rm H}(a_0,b_0;L)\) with \(a_0=\max(0,\lfloor a'\rfloor)\) and \(b_0=\max(0,\lfloor b'\rfloor)\). At the rounded endpoint,
\[
 W(T)=U_0^\dagger U_{\rm H}(a',b';L),
 \qquad U_{\rm H}(a',b';L)=U_0W(T).
\]
Let \(U(t)\) denote the Hahn matrix along the parameter path. By \Cref{lem:hahn-generator-transport}, \(W_{\rm sim}(T)=W(T)^\dagger\) is the forward evolution generated by the time-dependent Hamiltonian
\[
 H(t)=-i\,U(t)^\dagger U'(t).
\]
The Hahn connection formulas in \Cref{lem:hahn-connections} give the entries of \(H(t)\). \Cref{alg:hahn} simulates this evolution, inverts the simulation to apply \(W(T)\), and then applies \(U_0\). A coordinate with a nonnegative endpoint moves less than one unit. For a negative endpoint, the path halves the distance to \(-1\) up to the final step. Weighted shifts and a swap give a block encoding on each piece. Summing the normalizations along the path gives the uniform bound in \Cref{thm:main}.

\paragraph{Special parameter ranges.} For exactly specified \(a,b\in\{-\tfrac12,\tfrac12\}\), one Kravchuk transform suffices. The output parity is odd for \(a=\tfrac12\) and even for \(a=-\tfrac12\) (\Cref{lem:hahn-anchor}). For \(a,b<-L\), a degree reflection and a node phase reduce the transform to the effective parameters in \Cref{cor:hahn-second-regime}.

\FloatBarrier
\subsubsection{Quantum Jacobi transform on an equispaced grid}
Theorem~\ref{thm:jacobi-intro} uses the first $N$ columns of a Hahn transform with $L+1$ output labels. The beta--binomial identity below relates those columns to the Jacobi sampling matrix.

\paragraph{Algebraic relation and approximation.}

Draw $Y$ from the Jacobi law $w_{\rm J}(t)\,dt$ on $[0,1]$. Given $Y=t$, let $X$ count the successes in $L$ independent trials, each with success probability $t$. The probabilities $q_j=\Pr(X=j)$ are the Hahn weights normalized to sum to one. The beta average of the orthonormal Jacobi polynomial $p_n$ at node $j$ equals $\sigma_n$ times the normalized Hahn polynomial of degree $n$ at that node, by \Cref{lem:jacobi-channel}, whose proof uses Griffiths and Span\`o's posterior averaging and squared-norm formulas~\cite[Eqs.~(3.1)--(3.2)]{griffithsspano2013}.

The bound $1-\sigma_n^2\le n(n+a+b+1)/L$ controls the error from dropping the column multipliers in \Cref{cor:jacobi-channel-matrix}. We choose the endpoint offsets in \Cref{eq:jacobi-shifted-grid} to account for the mass near singular endpoints. A diagonal matrix $D$ replaces the Hahn weights $\sqrt{q_j}$ by the Jacobi sample weights $\sqrt{w_{\rm J}(t_j)/d}$. With $S=(N+2A+4)^2/\delta$, \Cref{prop:jacobi-shifted-grid} and \Cref{lem:jacobi-diagonal-average} give
\[
 \|U_{\rm J}-D U_{\rm H}P_{L,N}\|\le24S/\sqrt M,
 \qquad \|D\|<1.57 .
\]
\Cref{alg:jacobi} pads the input, applies the Hahn circuit, and rotates a flag with amplitude $D_{jj}/2$ on zero at output label $j$. One round of oblivious amplitude amplification gives the joint-state error in \Cref{thm:jacobi-complete}. The grid has $M=O(S^2/\epsilon^2)$ points, so the Hahn calls and the rotation have complexity polylogarithmic in $N+2$, $A+4$, $1/\delta$, and $1/\epsilon$.

\subsection{Related work}\label{sec:related}
\paragraph{Quantum Clebsch--Gordan transform.} Bacon, Chuang, and Harrow~\cite[Eq.~(6) and Figs.~1--2]{bch} build the qubit Schur transform by repeatedly coupling a spin-\(J\) register to a spin-\(\tfrac12\). Each two-dimensional fixed-\(J_z\) block is implemented by one controlled rotation whose angle is determined by the Clebsch--Gordan coefficients.

For two spins of arbitrary size, normalized Hahn entries agree with the Clebsch--Gordan coefficients in each fixed-\(J_z\) sector up to signs~\cite[Sec.~4]{koornwinder}. Prakash et al.~\cite[Sec.~3.2, Lemma~3.14]{prakash} use this correspondence to obtain integer Hahn synthesis. Their Clebsch--Gordan circuit expands one spin into spin-\(\tfrac12\) constituents, couples them successively to the other spin, and then recouples them. In concurrent work, Prakash et al.~\cite[Algorithms~3--5 and Theorem~7.9]{prakashsu2} couple two spins of arbitrary size with a gate count polylogarithmic in the spin cutoff and inverse error. Their Clebsch--Gordan circuit calls the integer Hahn transform, whose Jacobi subroutine uses their quantum Fourier transform over \(\mathrm{SU}(2)\).

Our circuit directly implements the inverse Clebsch--Gordan transform for two spins of arbitrary size stored in binary registers. It coherently records components of the total spin in each basis and uses those records to control rotations. Matching the lowest-weight outputs gives the factorization in \Cref{lem:hahn-cg-factorization}, and the circuit amplifies the matching blocks before composing them. \Cref{thm:hahn-clebsch-gordan} gives explicit gate and ancilla bounds. We restrict this circuit to a fixed-\(J_z\) sector to obtain the integer Hahn circuit in \Cref{thm:hahn-integer}.

\paragraph{Noncompact Clebsch--Gordan transform.} Rasmussen~\cite[Eq.~(22)]{rasmussen1975} related the coefficients for two same-sign discrete-series representations to the compact coefficients. Koelink and Van der Jeugt~\cite[formula following Eq.~(3.8)]{koelinkvanderjeugt} express the positive discrete-series coefficients in terms of Hahn polynomials with \(a=2k_1-1\) and \(b=2k_2-1\). In concurrent work, Prakash et al.~\cite[Proposition~7.4 and Theorem~7.6]{prakashsu2} derive the Hahn matrix on an oscillator shell and identify the associated \(\mathfrak{su}(1,1)\) Casimir. The adjoint of their Hahn circuit gives inverse coupling for \(2k_1,2k_2\in\mathbb Z_{>0}\), with the indices and excitation held in registers. The Hahn results of Sethi and Bao~\cite[Theorems~1 and~7]{sethibao} give fixed-excitation circuits for classical indices on fixed compact rectangles in \((\tfrac14,\infty)^2\), with rectangle-dependent constants and rational approximation of the supplied indices. Our half-integer circuit uses one call to the compact inverse transform (\Cref{alg:su11-clebsch-gordan}). At fixed excitation, \Cref{cor:su11-general} gives uniform polylogarithmic bounds for classically supplied \(k_1,k_2>0\), including dependence on their magnitudes and inverse distance from zero. 

For example, consider $k_1=\tfrac12$ and $k_2=1/(2L)$
for $L\ge3$, corresponding to the Hahn parameters
$a=0$ and $b=-1+1/L$. By \Cref{cor:su11-general},
our circuit uses
$\widetilde O(\log^5(L/\epsilon))$ gates and
$\widetilde O(\log^2(L/\epsilon))$ ancilla qubits.
This parameter regime lies outside the guarantees of
both prior Hahn constructions, since $2k_2$ is not
an integer and $k_2<\tfrac14$.

\paragraph{Hahn and Jacobi transforms.} Prakash et al.~\cite[Theorem~1.3]{prakash} gave a Hahn synthesis circuit for nonnegative integer parameters. In our notation, their gate upper bound for dimension \(L+1\) is \(O(L\,\polylog((L+a+b+1)/\epsilon))\).

In concurrent work, Prakash et al.~\cite[Theorems~7.2 and~7.6]{prakashsu2} use the quantum Hermite transform to construct an \(\mathrm{SU}(2)\) Fourier transform. They restrict it to fixed Wigner indices to obtain Jacobi analysis, then use the Jacobi circuit in their Hahn construction. Both circuits accept nonnegative integer parameters in quantum registers. Their Hahn circuit implements \(U_{\rm H}^{\mathsf T}\) in our notation, so its inverse implements the same Hahn synthesis on the shared parameter range. The Jacobi analysis in~\cite[Theorem~7.2]{prakashsu2} uses the polar encoding of samples on an equispaced grid. Our synthesis target uses weighted samples on the equispaced grid in \Cref{eq:jacobi-shifted-grid}.

Sethi and Bao~\cite[Theorem~1 and Eq.~(29)]{sethibao} implement Hahn basis conversion using a Hamiltonian block encoding built from weighted shifts. Their polylogarithmic gate bound applies to rational parameters in a fixed compact rectangle inside \((-\tfrac12,\infty)^2\). The segment-count rule on each coordinate leg contains a term linear in the displacement from \(\tfrac12\), with a normalization that depends on the rectangle~\cite[proof of Theorem~10, Eq.~(56)]{sethibao}. Our circuit starts at a nearby nonnegative integer pair and adds a swap to the block encoding to handle the larger entries below \(-\tfrac12\). Summing the simulation normalizations along this path gives the uniform bound in \Cref{thm:main}, with polylogarithmic dependence on the parameter magnitudes and the inverse distance to \(-1\). \Cref{sec:hahn-transport-implementation} compares the two encodings.

Harrow et al.~\cite{harrowspherical} give a polylogarithmic quantum circuit for spherical harmonic synthesis on a weighted equiangular grid. Their input labels are integers \(0\le\ell\le B\) and \(|m|\le\ell\), where \(B\) is the bandlimit. The latitude factor in their spherical harmonics is the associated Legendre function \(P_\ell^{(m)}(\cos\theta)\)~\cite[Eqs.~(18)--(20)]{harrowspherical}. By the associated Legendre formula in~\cite[Eq.~18.11.1]{dlmf}, this factor is proportional to \((1-x^2)^{|m|/2}P_{\ell-|m|}^{(|m|,|m|)}(x)\) at \(x=\cos\theta\). At fixed \(m\), the Jacobi parameters are therefore \(a=b=|m|\) and the degrees range from \(0\) to \(B-|m|\). Our Jacobi synthesis uses equispaced grids for real \(a,b>-1\). \Cref{thm:spherical-midpoint} uses the coherent integer Hahn circuit for all orders on one equal-area grid.

\paragraph{Kravchuk and Hermite transforms.} Guan and Katiyar~\cite[Algorithm~1 and Theorem~13]{guan} use the QHT of Jain et al.~\cite{jain} to implement the Kravchuk transform by mixing two oscillator modes. We use the same reduction with the circular-mode QHT of Guan, Katiyar, and Luo~\cite[Theorem~3]{guan2026efficientquantumhermitetransform}. \Cref{thm:imported-qkt} fixes the phases for our real Kravchuk matrix and gives a cubic gate bound in \(B_D\) up to logarithmic factors, with the error measured on the output and workspace jointly.

\paragraph{Representation theory, block encodings, and cosine transforms.} Hahn polynomials appear in discrete harmonic analysis and design theory~\cite{delsarte}. Related spherical-function constructions occur in other parameter regimes~\cite{dunkl}. Hierarchical block encodings have been studied for dense kernel matrices~\cite{hierarchical}; our construction uses exact Hahn connection entries and proves the normalization and arithmetic bounds along the parameter path. Ebrahimi~\cite[Proposition~2]{ebrahimihippo} block-encodes the scaled Legendre generator for HiPPO memory dynamics. Our Legendre specialization maps degree coefficients to samples of the corresponding Legendre expansion (\Cref{cor:legendre-grid}). On Chebyshev nodes, Chebyshev transforms are discrete cosine and sine transforms with efficient quantum circuits~\cite{dct}; the equispaced Chebyshev specializations of Section~\ref{sec:corollaries} are different matrices.

\subsection{Organization}
Section~\ref{sec:su2-cg} constructs the compact \(\mathfrak{su}(2)\) Clebsch--Gordan circuit. Section~\ref{sec:su11-cg} gives the \(\mathfrak{su}(1,1)\) circuit for same-sign discrete-series factors with positive half-integer indices. Sections~\ref{sec:hahn} and~\ref{sec:jacobi} then develop the Hahn transform and the Jacobi transform on equispaced grids. Section~\ref{sec:corollaries} extends fixed-excitation discrete-series coupling to arbitrary positive indices supplied classically. It also gives applications including fast-forwarding the Hahn operator and equal-area spherical harmonic synthesis. The appendices give the shared simulation tools and Hahn conversion bounds (Appendix~\ref{app:hahn-basis-implementation}), the proofs for the Kravchuk and compact Clebsch--Gordan circuits (Appendix~\ref{app:hahn-spin}), the Jacobi approximation and arithmetic bounds (Appendix~\ref{app:jacobi-cutoff}), and finite-gate compilation (Appendix~\ref{app:finite-gate-sets}).

\input{clebsch_gordan}
\input{noncompact_clebsch_gordan}

\section{Quantum Hahn Transform}\label{sec:hahn}
For $a,b>-1$ and $L\ge1$, use the Hahn polynomials and normalization in \Cref{eq:hahn-polynomial,eq:hahn-target-definitions}. The normalized degree-$n$ Hahn function and its corresponding quantum state are
\begin{equation}\label{eq:hahn-function-state}
 \phi_n^{\rm H}(x)=\sqrt{\frac{w_{\rm H}(x)}{h_n}}\,Q_n(x;a,b,L),
 \qquad
 \ket{\mathrm H_n^{(a,b;L)}}=\sum_{x=0}^L\phi_n^{\rm H}(x)\ket x,
 \quad 0\le n\le L.
\end{equation}
For $L=0$ we set $\ket{\mathrm H_0^{(a,b;0)}}=\ket0$. The Hahn transform is the linear map
\[
 U_{\rm H}(a,b;L)\ket n=\ket{\mathrm H_n^{(a,b;L)}}.
\]
The states form an orthonormal basis of $\mathbb C^{L+1}$ by Hahn orthogonality~\cite{dlmf} for $L\ge1$ and by the convention above for $L=0$.

For nonnegative integer parameters, we implement this transform as a fixed-weight restriction of an inverse Clebsch--Gordan transform. For general real parameters, we combine an integer-parameter Hahn transform with basis conversion. This section also gives the direct Kravchuk circuits for exactly specified \(a,b\in\{-\tfrac12,\tfrac12\}\) and extends the transform to the second orthogonality regime \(a,b<-L\).

\input{hahn_verified}

\section{Quantum Jacobi Transform on Equispaced Grid}\label{sec:jacobi}
For $\alpha,\beta>0$, let $D_{\alpha,\beta}$ denote the beta distribution on $[0,1]$. Using the beta function from \Cref{eq:beta-function}, we write
\begin{equation}\label{def:beta-distribution}
 D_{\alpha,\beta}(dt)
 =\frac{t^{\alpha-1}(1-t)^{\beta-1}}{\operatorname{Beta}(\alpha,\beta)}\,dt,
 \qquad 0<t<1.
\end{equation}

The Jacobi weight $w_{\rm J}$ in \Cref{eq:jacobi-weight} is the density of $D_{a+1,b+1}$. Write $L^2([0,1],w_{\rm J}(t)\,dt)$ for the space of measurable functions $f$ on $[0,1]$ with $\int_0^1 |f(t)|^2 w_{\rm J}(t)\,dt<\infty$, identifying functions that agree almost everywhere with respect to $w_{\rm J}(t)\,dt$. The inner product is
\[
 \langle f,g\rangle_{L^2([0,1],w_{\rm J}(t)\,dt)}
 =\int_0^1 \overline{f(t)}\,g(t)\,w_{\rm J}(t)\,dt.
\]

We construct an equispaced grid by choosing how far its first and last sample points lie from $0$ and $1$, respectively. As $a$ approaches $-1$ with $b$ fixed, the Jacobi weight concentrates near $0$. As $b$ approaches $-1$ with $a$ fixed, it concentrates near $1$. The offsets allow us to sample closer to either endpoint while preserving equal spacing. \Cref{app:jacobi-offset-choice} derives the endpoint offsets. We summarize the construction below.

To choose the left offset, write $x=a+1$. Then
\[
 \frac{w_{\rm J}(t)}{t^{x-1}}
 =\frac{(1-t)^b}{\operatorname{Beta}(x,b+1)}
 \longrightarrow \frac{1}{\operatorname{Beta}(x,b+1)}
 \qquad(t\to0).
\]
Thus $t^{x-1}$ gives the leading power of the Jacobi weight near \(0\) as the full Jacobi weight. We use this power to choose the left offset.

For $0<x\le\tfrac12$, consider the trial nodes $t_j^{(r)}=(j+r)/M$, $0\le j<M$. Their spacing is $1/M$, and the first node lies $r/M$ from zero. We choose $r=r_M(x)$ so that these samples capture the total mass of the endpoint power:
\[
 \frac1M\sum_{j=0}^{M-1}
 \left(\frac{j+r_M(x)}{M}\right)^{x-1}
 =\int_0^1 t^{x-1}\,dt=\frac1x.
\]
This condition makes the degree-zero sample vector have unit norm for the probability weight proportional to $t^{x-1}$. At $r=\tfrac12$, the quadrature sum is below the integral because $t^{x-1}$ is strictly convex. As $r$ decreases to zero, the sum increases continuously to infinity. Hence the equation has a unique solution $r_M(x)\in(0,\tfrac12)$.

For $x\ge\tfrac12$, the first-cell mass $M^{-x}$ is at most $M^{-1/2}$, so we can relax exact calibration. The midpoint rule is exact at $x=1$, where the density is constant. We keep the midpoint offset for $x>1$, when the density is bounded at the endpoint. For $\tfrac12<x<1$, we interpolate linearly from $r_M(\tfrac12)$ to $\tfrac12$. This gives
\[
 s_M(x)=
 \begin{cases}
 r_M(x), & 0<x\le\tfrac12,\\
 2(1-x)r_M(\tfrac12)+(2x-1)/2, & \tfrac12<x<1,\\
 \tfrac12, & x\ge1.
 \end{cases}
\]
Use $x=a+1$ to choose the left offset and apply the same rule to $1-t$ with $x=b+1$ at the right endpoint.

For $M\ge N$, define the sampling nodes by
\begin{equation}\label{eq:jacobi-shifted-grid}
 d=M-1+s_M(a+1)+s_M(b+1),\qquad
 t_j=\frac{j+s_M(a+1)}{d},\qquad 0\le j<M.
\end{equation}
The spacing is $1/d$, and the distances from the first and last nodes to their respective endpoints are $s_M(a+1)/d$ and $s_M(b+1)/d$. For $a,b\ge0$, this gives the uniform midpoint grid $t_j=(j+\tfrac12)/M$.

On an equispaced grid with spacing $1/d$, the normalized Jacobi functions $\psi_n$ from \Cref{eq:jacobi-normalized-function} define the sampling matrix
\begin{equation}\label{eq:paper0-target}
 \bigl(U_{\rm J}(a,b;M,N)\bigr)_{j,n}
 =\frac{\psi_n(t_j)}{\sqrt d}
 =\sqrt{\frac{w_{\rm J}(t_j)}{d}}\,p_n(t_j),
 \qquad 0\le j<M,\quad 0\le n<N.
\end{equation}
For every input state $\ket c\in\mathbb C^N$, the normalized Jacobi synthesis target is $U_{\rm J}\ket c/\|U_{\rm J}\ket c\|_2$. The denominator is positive because a nonzero polynomial of degree less than $N$ cannot vanish at all $M$ distinct interior nodes. In particular, writing $v_n=U_{\rm J}\ket n$, the degree-$n$ Jacobi function state is
\begin{equation}\label{eq:jacobi-function-state}
 \ket{\mathrm J_n^{(a,b;M)}}=\frac{v_n}{\|v_n\|_2}.
\end{equation}

For the Legendre specialization $a=b=0$, the degree-zero column is the uniform vector $(1/\sqrt M,\ldots,1/\sqrt M)$. For $M\ge N\ge2$, the degree-one column has entry $\sqrt{3/M}\,[1-(2j+1)/M]$ at midpoint $t_j$ and squared norm $1-1/M^2$.

\Cref{sec:jacobi-algebra} relates the weighted beta averages to the Hahn columns. \Cref{sec:jacobi-implementation} bounds the approximation error after correcting the Hahn weights. \Cref{sec:jacobi-algorithm} gives the circuit for the grid in \Cref{eq:jacobi-shifted-grid} and proves its error and complexity bounds.

\input{jacobi_verified}

\input{corollaries}

\section{Discussion and open problems}\label{sec:discussion}
We gave quantum circuits for the \(\mathfrak{su}(2)\) Clebsch--Gordan transform, the \(\mathfrak{su}(1,1)\) Clebsch--Gordan transform for two same-sign discrete-series factors, the Hahn transform and the Jacobi transform on an equispaced grid. Each circuit acts on arbitrary superpositions of its input labels and its \(\ell_2\) error on the data and ancilla qubits together is at most \(\epsilon\). For the Clebsch--Gordan transforms with integer \(2j_i\) or \(2k_i\) and for nonnegative integer Hahn parameters, the parameters may themselves be held in quantum registers and the gate count is \(\widetilde O(B_D^3\log(1/\epsilon))\). For real parameters \(a,b>-1\) and for the second Hahn regime \(a,b<-L\) and the generalized Jacobi transform through effective parameters, the gate count is \(\widetilde O(B^5)\), where \(B\) is logarithmic in the dimension, the parameter magnitudes, their inverse distances from the boundary of the admissible range and \(1/\epsilon\). The same circuits give classical Jacobi specializations such as the Legendre, Gegenbauer and Chebyshev transforms on equispaced grids, equal-area spherical harmonic synthesis and fast-forwarding of the Hahn operator.

The constructions rest on four new ingredients. First, the Clebsch--Gordan circuit keeps both spins in binary registers and couples them directly: it coherently records components of the total spin, rotates toward the lowest weight and matches the successful lowest-weight blocks in the product and coupled bases. Second, the \(\mathfrak{su}(1,1)\) transform decomposes into exact blocks of fixed total excitation and each block for half-integer indices reduces to a single call of the compact inverse transform. Third, the real-parameter Hahn circuit starts from a nearby integer reference transform and follows a parameter path that halves the distance to \(-1\); a weighted-shift block encoding with an added swap handles the large generator entries near \(-1\). The summed simulation normalizations remain polylogarithmic uniformly over all real \(a,b>-1\). Fourth, a beta--binomial identity relates the leading Hahn columns to weighted Jacobi samples, so endpoint-adjusted grid offsets, a diagonal reweighting and one round of oblivious amplitude amplification turn the Hahn circuit into Jacobi synthesis with explicit error bounds.

The results have several limitations. Real Hahn and Jacobi parameters are supplied classically and their circuits cost \(\widetilde O(B^5)\) gates rather than the \(\widetilde O(B_D^3\log(1/\epsilon))\) gates of the integer case. The Jacobi grid is selected by the algorithm: its size is polynomial in \(N\), \(A+4\), \(1/\delta\) and \(1/\epsilon\), so the output register grows logarithmically in all four and the circuit approximates an \(M\times N\) isometry rather than a square orthogonal transform on a prescribed set of nodes. Our bounds count arbitrary one- and two-qubit gates; Appendix~\ref{app:finite-gate-sets} gives finite-gate implementations with a polylogarithmic increase in gate count, on the grids selected by the original algorithms. Finally, we prove only upper bounds.

\paragraph{Open problems.}

The proof of \Cref{thm:hahn-clebsch-gordan} shows that each block in the Clebsch--Gordan factorization succeeds with probability at least \(2^{-14}\) on every valid input. A larger lower bound could reduce the number of spin-rotation calls during amplification. The integer Hahn and equal-area spherical harmonic circuits in \Cref{thm:hahn-integer,thm:spherical-midpoint} would inherit these savings.

Can real Hahn and Jacobi parameters be held in quantum registers, with complexity polylogarithmic in the same quantities as \Cref{thm:main}? The basis conversion fixes the integer reference and the parameter path classically, so a coherent version would need these choices to be computed reversibly from the parameter registers. A related question is whether the real-parameter gate count can match the cubic integer bound up to logarithmic factors.

For two positive or two negative discrete-series factors, \Cref{cor:su11-general} handles arbitrary classically supplied \(k_1,k_2>0\) at a fixed excitation. An open question is whether one circuit can act on superpositions of \(0\le L\le L_{\max}\) with gate and ancilla-qubit complexity polylogarithmic in \(L_{\max}+2\) and the other parameters of the bound. Coupling a positive and a negative factor preserves the excitation difference \(r_1-r_2\), so each fixed difference leaves infinitely many product labels. The coupled decomposition includes a direct integral of principal-series representations~\cite[Theorem~4.1]{groenevelt2005continuoushahn}. A circuit for this case would need a finite encoding of the continuous spectral parameter and a bound on the resulting approximation error.

The Jacobi sampling matrix becomes exactly orthogonal on Gauss--Jacobi quadrature nodes. A polylogarithmic circuit on those nodes would need coherent access to nodes and weights that have no closed form.

Extending the constructions to further polynomial families requires efficient starting transforms and corresponding conversion and approximation bounds. Racah polynomials, one level above Hahn polynomials in the Askey scheme, express the \(6j\) symbols that recouple three spins. A Racah transform would therefore give a natural quantum recoupling primitive and the Clebsch--Gordan circuit here may serve as its starting transform.

\section*{Statement of AI Usage}
\addcontentsline{toc}{section}{Statement of AI Usage} GPT 5.6 sol, 6 sol
and 6 Astra were used interactively throughout the project. The authors checked all results and proofs, simplified arguments, and refined the presentation. The authors take full responsibility for the presented content of this paper.

\bibliographystyle{unsrturl}
\bibliography{references}

\appendix
\input{rounding_and_simulation}
\input{hahn_spin_appendix}
\input{jacobi_cutoff_appendix}

\input{finite_gate_compilation}

\end{document}

%% file: figure_excitation_blocks.tex
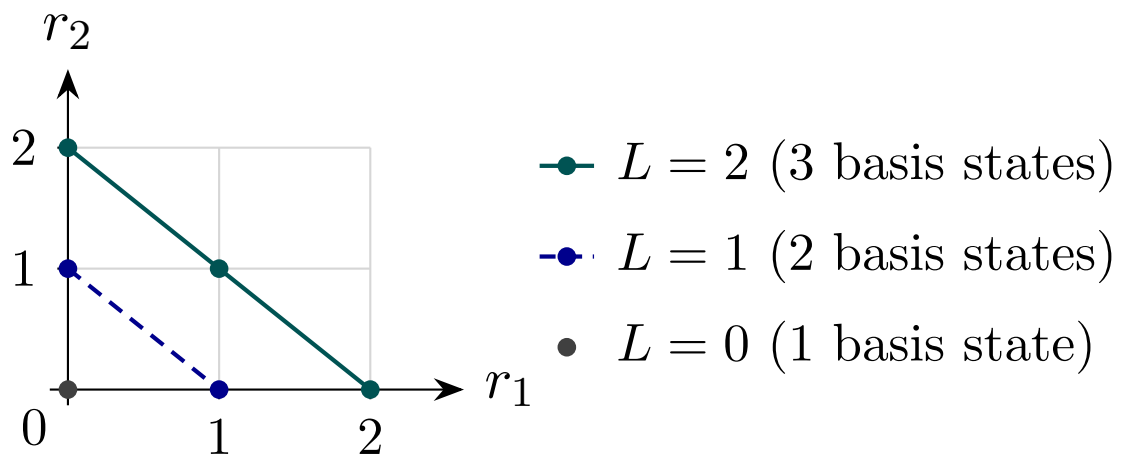
\begin{figure}[!htb]
\centering
\begin{tikzpicture}[
  x=10mm, y=8mm,
  block zero/.style={black!75},
  block one/.style={blue!55!black},
  block two/.style={teal!65!black},
  block label/.style={anchor=west, font=\small, inner sep=0pt}
]
  \foreach \index in {1,2} {
    \draw[black!16] (\index,0) -- (\index,2);
    \draw[black!16] (0,\index) -- (2,\index);
  }
  \draw[-{Stealth[length=2mm]}] (-0.12,0) -- (2.62,0) node[right] {\(r_1\)};
  \draw[-{Stealth[length=2mm]}] (0,-0.13) -- (0,2.65) node[above] {\(r_2\)};
  \node[below left, font=\small] at (0,0) {\(0\)};
  \foreach \index in {1,2} {
    \draw (\index,0) -- (\index,-0.08) node[below, font=\small] {\(\index\)};
    \draw (0,\index) -- (-0.07,\index) node[left, font=\small] {\(\index\)};
  }

  \draw[block one, thick, densely dashed] (0,1) -- (1,0);
  \draw[block two, thick] (0,2) -- (2,0);
  \fill[block zero] (0,0) circle[radius=1.75pt];
  \foreach \first/\second in {0/1,1/0} {
    \fill[block one] (\first,\second) circle[radius=1.75pt];
  }
  \foreach \first/\second in {0/2,1/1,2/0} {
    \fill[block two] (\first,\second) circle[radius=1.75pt];
  }

  \begin{scope}[shift={(3.3,0.35)}]
    \fill[block zero] (0,0) circle[radius=1.75pt];
    \node[block label] at (0.32,0) {\(L=0\) (1 basis state)};
    \draw[block one, thick, densely dashed] (-0.18,0.75) -- (0.18,0.75);
    \fill[block one] (0,0.75) circle[radius=1.75pt];
    \node[block label] at (0.32,0.75) {\(L=1\) (2 basis states)};
    \draw[block two, thick] (-0.18,1.5) -- (0.18,1.5);
    \fill[block two] (0,1.5) circle[radius=1.75pt];
    \node[block label] at (0.32,1.5) {\(L=2\) (3 basis states)};
  \end{scope}
\end{tikzpicture}
\caption{The first three excitation blocks for two positive or two
negative discrete-series factors. The \(L+1\) product basis states
on \(r_1+r_2=L\) span one block of the inverse Clebsch--Gordan transform
in \Cref{lem:su11-excitation-blocks}.}
\label{fig:su11-excitation-blocks}
\end{figure}

%% file: clebsch_gordan.tex
\section{Quantum Clebsch--Gordan Transforms}\label{sec:clebsch-gordan}

\subsection{Quantum \texorpdfstring{\(\mathfrak{su}(2)\)}{su(2)} Clebsch--Gordan transform}\label{sec:su2-cg}

Let \(K_1,K_2\ge0\) be integers and set \(j_i=K_i/2\). The product basis of the two spins consists of \(\ket{x_1,x_2}=\ket{x_1}\otimes\ket{x_2}\) for \(x_i=0,\ldots,K_i\). Write \(m_i=x_i-j_i\). The coupled basis has labels \(\ket{j,m}\), with \(j=j_1+j_2-h\) for \(h=0,\ldots,\min(K_1,K_2)\) and \(m=-j,-j+1,\ldots,j\).

The quantum Clebsch--Gordan transform \(C\) is the unitary change from product to coupled labels. Its inverse in \Cref{eq:cg-transform} preserves the spin-size registers \(K_1,K_2\) and extends linearly to superpositions. We factor \(C^\dagger\) through a common space and use this factorization to approximate it in \Cref{alg:hahn-clebsch-gordan}.

\subsubsection{Algebraic factorization}\label{sec:hahn-spin}
We specialize the Wigner \(3j\)-symbol formula~\cite[Eqs.~34.1.1 and~34.2.4]{dlmf} to the lowest-weight vectors and choose their phases as in \Cref{lem:hahn-spin-basis}. The standard spin raising rule~\cite[Sec.~3]{koornwinder} then gives the remaining coupled basis vectors in the same phase convention. For the factorization, we use spin records and the lowest-weight projection to construct two injective maps that agree on corresponding inputs. Their isometric polar factors give the exact factorization of \(C^\dagger\) in \Cref{lem:hahn-cg-factorization}.

\paragraph{Angular momentum coupling.} For an integer \(K\ge0\), recall the \((K+1)\)-dimensional spin-\(K/2\) irreducible representation of \(\mathrm{SU}(2)\). Let \(J_z\) be the spin component along the \(z\)-axis. Use the eigenbasis \(\ket{x}\) for \(x=0,\ldots,K\), with \(J_z\ket{x}=(x-K/2)\ket{x}\). The raising operator satisfies \(J_+\ket{x}=\sqrt{(K-x)(x+1)}\ket{x+1}\) for \(x<K\) and \(J_+\ket{K}=0\). Write \(J_-=J_+^\dagger\).

For the two spins, the total spin operators \(J_x,J_y,J_z\) are the sums of their respective operators on the two factors. In the product basis, \(J_z\) has eigenvalue \(m_1+m_2\) on \(\ket{x_1,x_2}\). The coupled labels \(\ket{j,m}\) index a joint orthonormal eigenbasis of \(J^2=J_x^2+J_y^2+J_z^2\) and \(J_z\), with eigenvalues \(j(j+1)\) and \(m\), respectively. This gives the restriction \(m_1+m_2=m\) in \Cref{eq:cg-transform}. Write \(J_+^{\rm prod}\) for the total raising operator in the product basis.

\begin{lemma}[Coupled spin basis]\label{lem:hahn-spin-basis}
The coupled basis can be phased so that
\begin{equation}\label{eq:hahn-spin-seed}
 C^\dagger\ket{j,-j}
 =\sum_{x=0}^{h}(-1)^x\sqrt{\pi_h(x)}\ket{x,h-x},
 \qquad
 \pi_h(x)=
 \frac{\binom{K_1-x}{h-x}\binom{K_2-h+x}{x}}
      {\binom{K_1+K_2-h+1}{h}} .
\end{equation}
For every coupled label \(\ket{j,m}\),
\[
 C^\dagger\ket{j,m}
 =\sqrt{\frac{(j-m)!}{(j+m)!(2j)!}}\,
   (J_+^{\rm prod})^{j+m}C^\dagger\ket{j,-j}.
\]
In these phases, the total spin operators act on each coupled sector as those of a single spin of size \(j\).
\end{lemma}
\begin{proof}
The Clebsch--Gordan decomposition gives the stated spin summands and the action of the total spin operators~\cite[Sec.~3]{koornwinder}. Set \(j_i=K_i/2\), \(m_1=x-j_1\), \(m_2=h-x-j_2\), and \(m=-j\) in the \(3j\)-symbol formula for the Clebsch--Gordan coefficient~\cite[Eqs.~34.1.1 and~34.2.4]{dlmf}. The factorials \((h-x-t)!\) and \((x-h+t)!\) force \(t=h-x\). The exterior phases cancel, and the squared magnitude is
\[
 \frac{(K_1-x)!(K_2-h+x)!\,h!(K_1+K_2-2h+1)!}
 {x!(h-x)!(K_1-h)!(K_2-h)!(K_1+K_2-h+1)!}
 =\pi_h(x).
\]
The Condon--Shortley coefficient thus has sign \((-1)^{h-x}\). Multiplying the entire spin-\(j\) summand by \((-1)^h\) gives \Cref{eq:hahn-spin-seed} and leaves the action of the spin operators unchanged. Thus \(C^\dagger\ket{j,m}=(-1)^h C_{\rm CS}^\dagger\ket{j,m}\), where \(C_{\rm CS}\) uses the Condon--Shortley convention.

The single-spin raising rule with \(K=2j\) and \(x=j+r\) gives
\[
 J_+^{\rm prod}C^\dagger\ket{j,r}
 =\sqrt{(j-r)(j+r+1)}\,C^\dagger\ket{j,r+1}
 \qquad (-j\le r<j).
\]
Starting at \(r=-j\) and applying the rule \(j+m\) times gives \(C^\dagger\ket{j,m}\) multiplied by the square root of
\[
 \prod_{r=-j}^{m-1}(j-r)(j+r+1)
 =\frac{(2j)!}{(j-m)!}(j+m)!.
\]
Dividing by this factor's square root gives the formula for \(C^\dagger\ket{j,m}\).
\end{proof}

\paragraph{Exact inverse Clebsch--Gordan factorization.} The lowest-weight vectors give a common reference for the product and coupled bases. In each basis, we coherently record spin components and use the records to rotate toward the lowest weight. Expressing the lowest-weight component in coupled labels and retaining the spin records gives two maps into the same output space.

Let \(V_s,V_t\) be the spin-record isometries in the product and coupled bases from \Cref{sec:hahn-spin-records}. Let \(\Pi\) project onto the coupled labels with \(m=-j\), and let \(I_{\rm rec}\) be the identity on the spin records. The corresponding blocks are
\[
 B_s=(\Pi C\otimes I_{\rm rec})V_s,\qquad
 B_t=(\Pi\otimes I_{\rm rec})V_t .
\]

\begin{lemma}[Lowest-weight success probability]
\label{lem:hahn-lowest-weight-probability}
For every coupled input state \(\ket\psi\),
\[
 \|B_t\ket\psi\|_2^2\ge\frac{1}{15360}>2^{-14}.
\]
\end{lemma}
The proof is in Appendix~\ref{sec:hahn-spin-records}.

\begin{lemma}[Exact inverse Clebsch--Gordan factorization]
\label{lem:hahn-cg-factorization}
The blocks \(B_s,B_t\) are injective and satisfy \(B_s=B_tC\). Their isometric factors \(A_\nu=B_\nu(B_\nu^\dagger B_\nu)^{-1/2}\), \(\nu\in\{s,t\}\), satisfy
\begin{equation}\label{eq:hahn-cg-factorization}
 C^\dagger=A_s^\dagger A_t .
\end{equation}
\end{lemma}
\begin{proof}
The product-side map \(\Pi C\) is the adjoint of \(C^\dagger\Pi\), whose nonzero columns are the lowest-weight vectors in \Cref{lem:hahn-spin-basis}. By \Cref{eq:hahn-spin-record-intertwining}, \((C\otimes I_{\rm rec})V_s=V_tC\), so \(B_s=B_tC\). By \Cref{lem:hahn-lowest-weight-probability}, \(B_t\) is injective. The identity \(B_s=B_tC\) and the unitarity of \(C\) give injectivity of \(B_s\).

By construction \(A_\nu^\dagger A_\nu=I\). Since \(B_s^\dagger B_s=C^\dagger(B_t^\dagger B_t)C\), the inverse square roots obey the same conjugation identity, giving \(A_s=A_tC\). Taking the adjoint and multiplying by \(A_t\) gives \(A_s^\dagger A_t=C^\dagger A_t^\dagger A_t=C^\dagger\).
\end{proof}

\subsubsection{Circuit construction}\label{sec:cg-circuit-construction}
The circuits of \Cref{lem:hahn-cg-product-circuit,lem:hahn-cg-coupled-circuit} approximate the two blocks in \Cref{lem:hahn-cg-factorization}. After the spin-record operations, the product-basis circuit applies the adjoint of the amplified lowest-weight preparation. The coupled-basis circuit selects the lowest weight directly. The two success tests use the same output coordinates, including the spin records.

Fix a cutoff \(D\). Let \(\mathcal H_s\) and \(\mathcal H_t\) denote the direct sums of the product and coupled label spaces over \(K_1+K_2\le D\), respectively. Then \(C\colon\mathcal H_s\to\mathcal H_t\). Use one register layout for both circuits, adding zero padding as needed. Let \(I_s,I_t\) embed the valid product and coupled inputs with zero workspace. Let \(E\) embed the common success space, consisting of coupled labels with \(m=-j\), the spin records, fixed flags, and zero on the remaining workspace. Thus \(P=EE^\dagger\) projects onto the successful outputs, and \(E^\dagger\bar U_\nu I_\nu\) is the block of \(\bar U_\nu\) in the same output coordinates as \(B_\nu\).

For block tolerance \(0<\tau<1/10\), put \(b_\tau=\lceil\log_2((D+2)/\tau)\rceil\).

\begin{lemma}[Product-basis circuit]\label{lem:hahn-cg-product-circuit}
For \(D\ge1\) and \(0<\tau<1/10\), there is a unitary circuit \(\bar U_s\) with
\[
 \bigl\|E^\dagger\bar U_s I_s-B_s\bigr\|\le\tau .
\]
It uses \(\widetilde O(b_\tau^3)\) gates and \(\widetilde O(b_\tau^2)\) ancilla qubits.
\end{lemma}
The proof is in Appendix~\ref{sec:cg-spin-record-precision}.

\begin{lemma}[Coupled-basis circuit]\label{lem:hahn-cg-coupled-circuit}
For \(D\ge1\) and \(0<\tau<1/10\), there is a unitary circuit \(\bar U_t\) with
\[
 \bigl\|E^\dagger\bar U_t I_t-B_t\bigr\|\le\tau .
\]
It uses \(\widetilde O(b_\tau^3)\) gates and \(\widetilde O(b_\tau^2)\) ancilla qubits.
\end{lemma}
The proof is in Appendix~\ref{sec:cg-spin-record-precision}.

\subsubsection{Algorithm and complexity}
The algorithm amplifies the two circuits, then applies the amplified coupled-basis circuit and the adjoint of the amplified product-basis circuit in the order of \Cref{eq:hahn-cg-factorization}.

\begin{algorithm}[H]
\caption{Inverse Clebsch--Gordan transform}\label{alg:hahn-clebsch-gordan}
\small
\algrenewcommand{\algorithmicrequire}{\textbf{Input:}}
\begin{algorithmic}[1]
\Require A cutoff \(D\ge1\), \(0<\epsilon<1/10\), and a normalized
state \(\ket\psi\) on coupled labels \(\ket{K_1,K_2,2j,2m}\) with
\(K_1+K_2\le D\) and the spin ranges in \Cref{sec:clebsch-gordan}.
The workspace \(W\) is initialized to \(\ket0_W\).
\State Set \(p=2^{-14}\) and \(\delta_{\rm amp}=\epsilon/8\).
Choose the least odd integer \(R\) satisfying
\[
 R\ge
 \frac{\operatorname{arcosh}(1/\delta_{\rm amp})}
      {\operatorname{artanh}(\sqrt p)}.
\]
Set \(\tau=(\epsilon^2/(1024R))^2\) and \(\ell=(R-1)/2\).
\State Use \Cref{lem:hahn-cg-product-circuit,lem:hahn-cg-coupled-circuit}
to construct \(\bar U_s,\bar U_t\), each with block error at most
\(\tau\).
\State Set \(\gamma=1/\cosh(\operatorname{arcosh}(1/\delta_{\rm amp})/R)\).
Compute the phases
\[
 \alpha_j=-\beta_{\ell-j+1}
 =2\cot^{-1}\!\left(\tan(2\pi j/R)\sqrt{1-\gamma^2}\right),
 \qquad 1\le j\le \ell ,
\]
to absolute error at most \(\epsilon^2/(256R)\) modulo \(2\pi\).
For each \(\nu\in\{s,t\}\), set \(Q_\nu=I_\nu I_\nu^\dagger\),
start with \(W_{\nu,0}=\bar U_\nu\), and for \(1\le j\le\ell\) set
\begin{equation}\label{eq:hahn-spin-amplification}
 W_{\nu,j}=-\bar U_\nu e^{-i\alpha_jQ_\nu}
 \bar U_\nu^\dagger e^{i\beta_jP}W_{\nu,j-1}.
\end{equation}
Here the phases in the circuit are the computed approximations.
\State Apply \(W_{t,\ell}\) to \(\ket\psi\ket0_W\), followed by
\(W_{s,\ell}^\dagger\). Return \(K_1,K_2\) and the occupation registers
\(x_1,x_2\). The target joint state is \((C^\dagger\ket\psi)\ket0_W\).
\end{algorithmic}
\end{algorithm}

\begin{theorem}[Quantum \(\mathfrak{su}(2)\) Clebsch--Gordan transform]\label{thm:hahn-clebsch-gordan}
Let \(D\ge1\) and \(0<\epsilon<1/10\), and put \(B_D=\log_2((D+2)/\epsilon)\). \Cref{alg:hahn-clebsch-gordan} implements a circuit \(\overline{C^\dagger}\) such that for every input state \(\ket\psi\) on the coupled labels with \(K_1+K_2\le D\),
\[
 \left\|\overline{C^\dagger}(\ket\psi\ket0_W)
           -(C^\dagger\ket\psi)\ket0_W\right\|_2\le\epsilon .
\]
Here \(W\) is the ancilla register. The phases of \(C\) are given in \Cref{lem:hahn-spin-basis}. The circuit uses \(\widetilde O(B_D^3\log(1/\epsilon))\) gates and \(\widetilde O(B_D^2)\) ancilla qubits. Its adjoint implements \(C\) with the same error and complexity.
\end{theorem}

\begin{proof}
\emph{Correctness.} Let \(B_s,B_t\) be the ideal blocks from \Cref{lem:hahn-cg-factorization}. They satisfy
\begin{equation}\label{eq:hahn-spin-matching-blocks}
 B_s=B_t C .
\end{equation}
By \Cref{lem:hahn-lowest-weight-probability}, \(B_t^\dagger B_t\succeq pI\) for \(p=2^{-14}\). Using \(B_s=B_tC\) and the unitarity of \(C\), we obtain
\[
 B_s^\dagger B_s=C^\dagger B_t^\dagger B_tC\succeq pI .
\]

First consider amplification of the ideal blocks using the exact phases of Yoder, Low, and Chuang~\cite[Eqs.~(6)--(11)]{yoderlowchuang}. For a singular pair of \(B_\nu\) with singular value \(\sigma<1\), the prepared right singular vector has amplitude \(\sigma\) on the embedded left singular vector and amplitude \(\sqrt{1-\sigma^2}\) on an orthogonal failure vector. In their span, \(P\) projects onto the left singular vector and the conjugated input projector projects onto the prepared vector. Thus \Cref{eq:hahn-spin-amplification} acts on this span as scalar amplification with success probability \(\sigma^2\). When \(\sigma=1\), the prepared vector lies in the success space and each iterate acts on it by a phase. The choice of \(R\) in \Cref{alg:hahn-clebsch-gordan} gives \(1-\gamma^2\le p\le\sigma^2\). The fixed-point guarantee of~\cite[Eqs.~(1)--(3)]{yoderlowchuang} bounds the failure probability for each pair by \(\delta_{\rm amp}^2=\epsilon^2/64\). The singular-pair subspaces are mutually orthogonal, so the same bound holds on every input state.

To compare the two amplified success outputs, write each projector phase in \Cref{eq:hahn-spin-amplification} as a scalar times a phase about the corresponding reflection. The odd alternating form of~\cite[Theorem~17]{gslw} gives a success block \(F^{(\mathrm{SV})}(B_\nu)\), where \(F\) is an odd complex polynomial of degree at most \(R\) and includes the scalar phase. The same ordered phases give the same polynomial on both sides. If \(B_t=X\Sigma Y^\dagger\), then \Cref{eq:hahn-spin-matching-blocks} gives \(B_s=X\Sigma(C^\dagger Y)^\dagger\). Applying \(F\) to the singular values gives
\[
 F^{(\mathrm{SV})}(B_s)
 =X F(\Sigma)Y^\dagger C
 =F^{(\mathrm{SV})}(B_t)C .
\]

By \Cref{lem:hahn-cg-product-circuit,lem:hahn-cg-coupled-circuit}, the implemented blocks \(\bar B_\nu=E^\dagger\bar U_\nu I_\nu\) satisfy \(\|\bar B_\nu-B_\nu\|\le\tau\). At exact phases, the singular-value transformation perturbation bound of~\cite[Lemma~22]{gslw} gives error at most \(4R\sqrt{\tau}=\epsilon^2/256\). Each of the \(R-1\) projector phase gates has operator-norm error at most its angular error. Telescoping over these gates adds at most \(\epsilon^2/256\). Thus
\[
 \|E^\dagger W_{\nu,\ell}I_\nu-F^{(\mathrm{SV})}(B_\nu)\|
 \le \epsilon^2/128 .
\]

Since the success blocks are contractions, the squared success norm on any unit input changes by at most twice this block error. The implemented failure probability is therefore at most \(\epsilon^2/64+2\epsilon^2/128=\epsilon^2/32\) on either side. On corresponding inputs \(I_t\ket\psi\) and \(I_s C^\dagger\ket\psi\), the ideal success outputs agree. The implemented success components then differ in norm by at most \(2(\epsilon^2/128)\). Adding the norms of the two failure components gives
\[
 \begin{aligned}
 \|W_{s,\ell}^\dagger W_{t,\ell} I_t-I_s C^\dagger\|
 &=\|W_{t,\ell}I_t-W_{s,\ell}I_s C^\dagger\|\\
 &\le \epsilon^2/64+2\epsilon/\sqrt{32}<\epsilon .
 \end{aligned}
\]
The embeddings \(I_t,I_s\) include the zero workspace, so this gives the joint-state error in the theorem. Multiplying the difference on the left by the circuit adjoint and on the right by \(C\) gives the same error bound for the adjoint circuit.

\emph{Complexity.} Each amplified circuit uses one initial call and two calls per iterate. This gives \(R=1+2\ell=O(p^{-1/2}\log(1/\epsilon))\) calls to its base circuit or adjoint on the same wires. For a binary working tolerance \(\epsilon\), the condition on \(R\) is equivalent to testing \(\delta_{\rm amp}^2 T_R((1-p)^{-1/2})^2\ge1\), where \(T_R\) is the Chebyshev polynomial of the first kind. The test is an exact rational comparison because \(T_R\) is odd. Compute the phases classically, evaluating \(\sqrt{1-\gamma^2}\) as \(\tanh(\operatorname{arcosh}(1/\delta_{\rm amp})/R)\). The odd length \(R\) keeps the tangent arguments at least \(\pi/(2R)\) from the poles, so \(O(\log(R/\epsilon))\) working bits suffice for the phase precision in Step~3.

Since \(p=2^{-14}\) is constant and \(\log(1/\tau)=O(\log(1/\epsilon))\), we have \(b_\tau=O(B_D)\). By \Cref{lem:hahn-cg-product-circuit,lem:hahn-cg-coupled-circuit}, each call uses \(\widetilde O(B_D^3)\) gates and \(\widetilde O(B_D^2)\) ancilla qubits. Each projector phase uses reversible label comparisons and zero tests on at most \(\widetilde O(B_D^2)\) bits, with linear gate cost in the number of tested bits. Reusing the same work registers and comparison scratch throughout yields \(\widetilde O(B_D^3\log(1/\epsilon))\) gates and \(\widetilde O(B_D^2)\) ancilla qubits for the composed circuit. The adjoint reverses this circuit with the same gate and ancilla counts.
\end{proof}

%% file: noncompact_clebsch_gordan.tex
\subsection{Quantum \texorpdfstring{\(\mathfrak{su}(1,1)\)}{su(1,1)} Clebsch--Gordan transform}\label{sec:su11-cg}
We consider tensor products of positive discrete-series representations of \(\mathfrak{su}(1,1)\). The total excitation determines the finite space on which the Clebsch--Gordan transform acts.

\subsubsection{Discrete-series representations and finite excitation blocks}\label{sec:su11-excitation-blocks}
For \(k>0\), let \(D_k^+\) be the positive discrete-series representation of \(\mathfrak{su}(1,1)\) on \(\ell^2(\mathbb N_0)\) with orthonormal basis \(\ket{k,r}\), \(r\ge0\). On finite linear combinations of these vectors, the generators satisfy
\[
 [K_0,K_\pm]=\pm K_\pm,\qquad [K_-,K_+]=2K_0.
\]
Their action is~\cite[Eq.~(3.1)]{koelinkvanderjeugt}
\[
\begin{aligned}
 K_0\ket{k,r}&=(k+r)\ket{k,r},\\
 K_+\ket{k,r}&=\sqrt{(r+1)(2k+r)}\ket{k,r+1},\\
 K_-\ket{k,r}&=\sqrt{r(2k+r-1)}\ket{k,r-1}\qquad(r\ge1),
\end{aligned}
\]
with \(K_-\ket{k,0}=0\). Thus \(k\) is the lowest eigenvalue of \(K_0\), and \(r\) counts the excitations above it.

For \(k_1,k_2>0\), put \(\kappa=k_1+k_2\) and let \(K_\mu^{\rm tot}=K_\mu^{(1)}+K_\mu^{(2)}\) for \(\mu\in\{0,+,-\}\), where \(K_\mu^{(i)}\) acts on the \(i\)th factor. The tensor product decomposes as~\cite[Eqs.~(3.2)--(3.3)]{koelinkvanderjeugt}
\[
 D_{k_1}^+\otimes D_{k_2}^+
 \cong\bigoplus_{n=0}^{\infty}D_{\kappa+n}^+ .
\]
In the summand indexed by \(n\), we choose the lowest-weight vector to have positive coefficient on \(\ket{k_1,0}\ket{k_2,n}\), as in \cite[following Eq.~(3.3)]{koelinkvanderjeugt}. The higher vectors in the same summand use the positive raising coefficients above.

Let \(\mathcal N=K_0^{\rm tot}-\kappa I\) be the total excitation operator. For an integer \(L\ge0\), its eigenvalue-\(L\) subspace \(\mathcal H_L\) has product basis
\[
 \ket{k_1,x}\otimes\ket{k_2,L-x},\qquad 0\le x\le L .
\]
The coupled labels at this excitation are
\[
 \ket{\kappa+n,L-n},\qquad 0\le n\le L .
\]
Write \(C_{1,1}^\dagger\) for the inverse Clebsch--Gordan transform, which maps the coupled labels to their expansions in the product basis. The classical Clebsch--Gordan selection rule permits nonzero coefficients only between labels with the same total excitation~\cite[following Eq.~(3.3)]{koelinkvanderjeugt}.

\begin{lemma}[Exact finite excitation blocks]\label{lem:su11-excitation-blocks}
For \(k_1,k_2>0\), the inverse Clebsch--Gordan transform decomposes as
\[
 C_{1,1}^\dagger=\bigoplus_{L=0}^\infty C_{1,1;L}^\dagger ,
 \qquad C_{1,1;L}^\dagger\in U(L+1),
\]
where \(C_{1,1;L}^\dagger\) maps the coupled basis at total excitation \(L\) to the product basis at the same excitation.
\end{lemma}
\begin{proof}
The Clebsch--Gordan decomposition and its expansion in the product basis~\cite[Eqs.~(3.2)--(3.3)]{koelinkvanderjeugt} show that the inverse transform intertwines the two actions of \(K_0^{\rm tot}\). On \(\ket{\kappa+n,L-n}\), the eigenvalue is \((\kappa+n)+(L-n)=\kappa+L\). On \(\ket{k_1,x}\otimes\ket{k_2,L-x}\), it is \((k_1+x)+(k_2+L-x)=\kappa+L\). The transform therefore preserves \(L\) and gives a unitary change of basis between the two orthonormal bases at each excitation.
\end{proof}

The direct sum over \(0\le L\le L_{\max}\) acts exactly on inputs supported on these excitation blocks, including superpositions of different \(L\). The two labels \(L,n\) on the input and \(L,x\) on the output each require \(O(\log(L_{\max}+2))\) qubits in total.

\subsubsection{Equivalence of the coupling operators}\label{sec:su11-coupling-operators}
Set \(a=2k_1-1\) and \(b=2k_2-1\). Genest, Vinet, and Zhedanov give the Casimir eigenvalues in the coupled basis and the tridiagonal action in the product basis~\cite[Eqs.~(2.8) and~(2.13)]{genestvinetzhedanov}. As in their fixed-excitation recurrence~\cite[following Eq.~(2.13)]{genestvinetzhedanov}, we subtract the eigenvalue on \(D_\kappa^+\) and define
\[
 H_{1,1}=K_0^{\rm tot}(K_0^{\rm tot}-I)
          -K_+^{\rm tot}K_-^{\rm tot}-\kappa(\kappa-1)I .
\]

\begin{lemma}[Shifted Casimir on an excitation block]\label{lem:su11-shifted-casimir}
For \(k_1,k_2>0\) and \(L\ge0\), let \(H_{1,1;L}\) be the restriction of \(H_{1,1}\) to \(\mathcal H_L\). In the product basis ordered by \(x\), its matrix is real symmetric and tridiagonal, with entries
\[
\begin{aligned}
 (H_{1,1;L})_{x,x}&=B(x)+D(x) && (0\le x\le L),\\
 (H_{1,1;L})_{x+1,x}&=(H_{1,1;L})_{x,x+1}
     =-\sqrt{B(x)D(x+1)} && (0\le x<L),
\end{aligned}
\]
where \(B(x)=(x+a+1)(L-x)\) and \(D(x)=x(L-x+b+1)\). The coupled vector with label \(n\) is an eigenvector with eigenvalue \(n(n+a+b+1)\) for \(0\le n\le L\).
\end{lemma}
\begin{proof}
The operator \(K_+^{\rm tot}K_-^{\rm tot}\) lowers and then raises the total excitation, so it preserves \(\mathcal H_L\). In the definition of \(H_{1,1;L}\), the terms involving \(K_0^{\rm tot}\) and the scalar shift together give \(L(L+2\kappa-1)I\). The terms \(K_+^{(i)}K_-^{(i)}\) preserve the product label \(x\) and give the diagonal entry
\[
 L(L+2\kappa-1)-x(x+a)-(L-x)(L-x+b)=B(x)+D(x).
\]
The term \(-K_+^{(1)}K_-^{(2)}\) increases \(x\) by one. Its coefficient for \(0\le x<L\) is
\[
 -\sqrt{(x+1)(x+a+1)(L-x)(L-x+b)}=-\sqrt{B(x)D(x+1)}.
\]
The adjoint term decreases \(x\) by one with the transposed coefficient. These four terms account for all entries.

On a vector \(\ket{s,r}\) of \(D_s^+\), the unshifted Casimir has eigenvalue
\[
 (s+r)(s+r-1)-r(2s+r-1)=s(s-1).
\]
The coupled label \(n\) belongs to \(D_{\kappa+n}^+\). Subtracting \(\kappa(\kappa-1)\) gives \(n(n+2\kappa-1)=n(n+a+b+1)\).
\end{proof}

Rasmussen~\cite[Eq.~(22)]{rasmussen1975} related the discrete-series Clebsch--Gordan coefficients of \(\mathfrak{su}(1,1)\) to those of \(\mathfrak{su}(2)\). We derive the reduction in the register and phase conventions of \Cref{sec:su2-cg} by comparing the two coupling operators.

\begin{lemma}[Reduction to compact spin coupling]\label{lem:su11-compact-reduction}
Suppose \(k_1,k_2\in\{\tfrac12,1,\tfrac32,\ldots\}\) and \(L\ge0\). With \(a=2k_1-1\), \(b=2k_2-1\), set
\[
 K_1=L+b,\qquad K_2=L+a,\qquad q=(a+b)/2.
\]
Define the compact product and coupled embeddings by
\[
 E_{\rm p}\ket x=\ket{K_1,K_2,x,L-x},\qquad
 E_{\rm c}\ket n=\ket{K_1,K_2,2(q+n),-2q}
 \qquad (0\le x,n\le L).
\]
Let \(Z\ket x=(-1)^x\ket x\). With \(J_\pm^{\rm prod}\) acting on the two compact spins, the shifted Casimir satisfies
\[
 H_{1,1;L}=Z E_{\rm p}^\dagger J_+^{\rm prod}J_-^{\rm prod}E_{\rm p} Z.
\]
In the phases of \Cref{lem:hahn-spin-basis,sec:su11-excitation-blocks}, the inverse Clebsch--Gordan block satisfies
\[
 C_{1,1;L}^\dagger=Z E_{\rm p}^\dagger C^\dagger E_{\rm c},
\]
where \(C^\dagger\) is the compact inverse transform.
\end{lemma}
\begin{proof}
The product vectors with total spin component \(m=-q\) have occupation sum \(L\). Since \(K_1,K_2\ge L\), they are exactly the vectors in the image of \(E_{\rm p}\). The compact label \(j=q+n\) is allowed for \(0\le n\le L\) because \(K_1/2+K_2/2-j=L-n\) and \(j\ge |m|\).

On this product block the diagonal of \(J_+^{\rm prod}J_-^{\rm prod}\) is
\[
 x(K_1-x+1)+(L-x)(K_2-L+x+1)=D(x)+B(x)
\]
in the notation of \Cref{lem:su11-shifted-casimir}. The cross term raising the first spin and lowering the second has coefficient
\[
 \sqrt{(K_1-x)(x+1)(L-x)(K_2-L+x+1)}
 =\sqrt{B(x)D(x+1)}
 \qquad (0\le x<L).
\]
The adjoint cross term gives the transposed entry. Conjugation by \(Z\) changes the sign of the neighboring entries, giving \(H_{1,1;L}\).

On the compact labels \(j=q+n\) and \(m=-q\), the eigenvalue of \(J_+^{\rm prod}J_-^{\rm prod}\) is \((j+m)(j-m+1)=n(n+a+b+1)\). The eigenvalues are distinct since consecutive ones differ by \(2n+a+b+2>0\). Thus \(ZE_{\rm p}^\dagger C^\dagger E_{\rm c}\ket n\) and \(C_{1,1;L}^\dagger\ket n\) are unit vectors in the same eigenspace.

It remains to match their phases. The compact lowest-weight vector \(\ket{j,-j}\) has positive coefficient on \(\ket{0,L-n}\) in the product basis by \Cref{eq:hahn-spin-seed}, with the spin sizes suppressed. After \(n\) raises, only raises on the second spin can contribute to \(\ket{0,L}\). The corresponding ladder coefficients are positive, and \(Z\) fixes \(\ket0\). On the noncompact side, the lowest-weight vector in \(D_{\kappa+n}^+\) has positive coefficient on \(\ket{k_1,0}\ket{k_2,n}\). After \(L-n\) raises, only raises on the second factor can contribute to \(\ket{k_1,0}\ket{k_2,L}\), again with positive coefficients. Both vectors therefore have positive coefficient at \(x=0\), which proves their equality.
\end{proof}

\subsubsection{Algorithm and complexity}\label{sec:su11-circuit}
We encode the representation indices by \(a=2k_1-1\) and \(b=2k_2-1\). For each \(L,a,b\), the ideal transform preserves these labels and maps the coupled label \(n\) to the product basis,
\[
 V_{1,1}\ket{L,a,b,n}
 =\sum_{x=0}^{L}(C_{1,1;L}^\dagger)_{x,n}\ket{L,a,b,x}.
\]

\begin{algorithm}[H]
\caption{Inverse \texorpdfstring{\(\mathfrak{su}(1,1)\)}{su(1,1)} Clebsch--Gordan transform}\label{alg:su11-clebsch-gordan}
\small
\algrenewcommand{\algorithmicrequire}{\textbf{Input:}}
\begin{algorithmic}[1]
\Require A cutoff \(D\ge1\), \(0<\epsilon<1/10\), and a normalized
state \(\ket\psi\) on labels \(\ket{L,a,b,n}\) with \(L,a,b,n\)
nonnegative integers, \(2L+a+b\le D\), and \(n\le L\).
Initialize the ancillas \(W\) to \(\ket0_W\).
\State Use a signed register for \(2m\) and the same width for \(n\)
and \(x_1\). Reversibly compute
\[
 K_1=L+b,\qquad K_2=L+a,\qquad 2j=a+b+2n,\qquad 2m=-(a+b).
\]
Retain \(L,a,b\). Subtract \((2j-a-b)/2\) from the \(n\) register to
clear it, then uncompute the temporary arithmetic.
\State Apply the compact inverse Clebsch--Gordan circuit of
\Cref{alg:hahn-clebsch-gordan} with cutoff \(D\) and tolerance \(\epsilon\)
to the registers \(K_1,K_2,2j,2m\).
\State Apply a \(Z\) gate to the least significant bit of the
first occupation register \(x_1\).
\State Clear the redundant registers by subtracting \(L+b\) from
\(K_1\), \(L+a\) from \(K_2\), and \(L-x_1\) from \(x_2\) in their
respective widths. Swap \(x_1\) into the cleared \(n\) register and
return \(L,a,b\) and this output register. The target joint state is
\((V_{1,1}\ket\psi)\ket0_W\).
\end{algorithmic}
\end{algorithm}

\begin{theorem}[Quantum positive discrete-series Clebsch--Gordan transform]\label{thm:su11-clebsch-gordan}
Let \(D\ge1\), \(0<\epsilon<1/10\), and \(B_D=\log_2((D+2)/\epsilon)\). \Cref{alg:su11-clebsch-gordan} implements \(\overline V_{1,1}\) such that, for every input state \(\ket\psi\) on its supported labels,
\[
 \left\|\overline V_{1,1}(\ket\psi\ket0_W)
          -(V_{1,1}\ket\psi)\ket0_W\right\|_2\le\epsilon .
\]
It uses \(\widetilde O(B_D^3\log(1/\epsilon))\) gates and \(\widetilde O(B_D^2)\) ancilla qubits.
\end{theorem}
\begin{proof}
Step~1 implements \(E_{\rm c}\) from \Cref{lem:su11-compact-reduction} on the label \(n\) in each block. Recovering \(n\) from the new labels lets us clear it reversibly before the compact circuit. Since \(K_1+K_2=2L+a+b\le D\), \Cref{thm:hahn-clebsch-gordan} applies to the prepared state with \(L,a,b\) retained. Expand the state over these orthogonal labels. If the compact input component at \(L,a,b\) has squared norm \(p_{L,a,b}\), its contribution to the squared error is at most \(\epsilon^2 p_{L,a,b}\). Summing over the labels gives a bound of \(\epsilon^2\) on the squared error before Steps~3 and~4.

With the exact compact transform in Step~2, the occupation labels satisfy \(x_1+x_2=L\). Step~3 gives the phase \((-1)^{x_1}\), and Step~4 erases the redundant labels and writes \(x_1\) in the output register. By \Cref{lem:su11-compact-reduction}, the joint state is then \((V_{1,1}\ket\psi)\ket0_W\). The two steps are exact unitaries on all their registers, so applying them to the implemented compact output preserves the \(\epsilon\) error bound.

The extra arithmetic uses a constant number of additions, subtractions, and shifts on \(O(\log(D+2))\)-bit registers. It adds \(O(\log(D+2))\) gates and temporary qubits, which are absorbed by the bounds in \Cref{thm:hahn-clebsch-gordan}.
\end{proof}

\paragraph{Negative discrete series.} Let \(D_k^-\) be the negative discrete-series representation on the same basis labels \(\ket{k,r}\) as \(D_k^+\). Its generator actions follow from those of \(D_k^+\) by the substitution
\[
 (K_0,K_+,K_-)\longmapsto(-K_0,-K_-,-K_+)
\]
in Groenevelt's convention~\cite[Eqs.~(2.2)--(2.3) and Sec.~3.3]{groenevelt2006wilson}. We use the coupled basis phases inherited from the positive series. The total excitation \(L\) is the eigenvalue of \(-K_0^{\rm tot}-\kappa I\) for the product of the two negative discrete-series representations.

\begin{corollary}[Quantum negative discrete-series Clebsch--Gordan transform]\label{cor:su11-negative-clebsch-gordan}
Let \(V_{1,1}^{-}\) denote the inverse transform for \(D_{k_1}^-\otimes D_{k_2}^-\) in the same register encoding as \(V_{1,1}\), with \(k_1=(a+1)/2\) and \(k_2=(b+1)/2\). For every input state \(\ket\psi\) supported on the labels in \Cref{alg:su11-clebsch-gordan}, the circuit of that algorithm satisfies
\[
 \left\|\overline V_{1,1}(\ket\psi\ket0_W)
          -(V_{1,1}^{-}\ket\psi)\ket0_W\right\|_2\le\epsilon .
\]
It uses \(\widetilde O(B_D^3\log(1/\epsilon))\) gates and \(\widetilde O(B_D^2)\) ancilla qubits, where \(B_D=\log_2((D+2)/\epsilon)\).
\end{corollary}
\begin{proof}
The substitution preserves the Lie brackets and commutes with taking sums of the two local generators. Applying it to both the product and coupled actions therefore gives the decomposition into the summands \(D_{\kappa+n}^-\) with the same intertwiner. A coupled vector of label \((\kappa+n,L-n)\) has total \(K_0\) eigenvalue \(-(\kappa+L)\). Thus it has excitation \(L\) in the negative series, and the inverse Clebsch--Gordan matrix on each excitation block is the same as in the positive series. Consequently \(V_{1,1}^{-}=V_{1,1}\) on the supported register labels, so \Cref{thm:su11-clebsch-gordan} gives the result.
\end{proof}

%% file: hahn_verified.tex
\subsection{Integer Hahn Transform and Algebraic Reductions}
\label{sec:hahn-algebra}
We first reduce the Hahn transform at nonnegative integer parameters to the inverse Clebsch--Gordan transform. We then derive the basis-conversion generators used with the integer-parameter circuit to implement the Hahn transform for general \(a,b>-1\). At the end, we give the four direct Kravchuk reductions solely to lower the gate count at the exact pairs with \(a,b\in\{-\tfrac12,\tfrac12\}\).

\subsubsection{Integer-parameter Hahn transform}
We use the coupled basis of \Cref{sec:hahn-spin} to express the Hahn transform at nonnegative integer parameters.

\begin{lemma}[Hahn transform from the coupled basis]\label{lem:hahn-spin-restriction}
Let \(a,b\) be nonnegative integers and \(L\ge0\). Set \(K_1=L+b\), \(K_2=L+a\), and \(s=(a+b)/2\). Identify \(\ket{x,L-x}\) with \(\ket x\) and set \(Z\ket x=(-1)^x\ket x\). Then for \(0\le n\le L\),
\begin{equation}\label{eq:hahn-spin-restriction}
 U_{\rm H}(a,b;L)\ket n=Z C^\dagger\ket{s+n,-s}.
\end{equation}
\end{lemma}
\begin{proof}
For \(L=0\), \Cref{lem:hahn-spin-basis} gives \(C^\dagger\ket{s,-s}=\ket{0,0}\), and \(U_{\rm H}=[1]\). For \(L\ge1\), apply the last equality of Koornwinder's symmetry formula~\cite[Eq.~(3.13)]{koornwinder} to the spins \(j_1=K_1/2,\ j_2=K_2/2\) and their \(J_z\) eigenvalues \(m_1=x-j_1,\ m_2=L-x-j_2\). It sends \((j_1,j_2;m_1,m_2)\) to
\[
 \left(\tfrac L2,\tfrac{L+a+b}{2};
       x-\tfrac L2,\tfrac{L+b-a}{2}-x\right)
\]
and preserves the total spin \(j=s+n\). Koornwinder's Hahn formula~\cite[Eq.~(4.5)]{koornwinder} then applies with parameters \((b,a)\), cutoff \(L\), degree \(n\), and node \(L-x\). It gives
\[
 \bra{x,L-x}C_{\rm CS}^\dagger\ket{s+n,-s}
 =(-1)^{L-x}\bigl(U_{\rm H}(b,a;L)\bigr)_{L-x,n}.
\]
Reflecting the weights and applying the polynomial reflection in \Cref{lem:hahn-derivative-coefficients} gives \(\bigl(U_{\rm H}(b,a;L)\bigr)_{L-x,n} =(-1)^n\bigl(U_{\rm H}(a,b;L)\bigr)_{x,n}\), since normalization cancels the positive polynomial prefactor. The phase \((-1)^h=(-1)^{L-n}\) from \Cref{lem:hahn-spin-basis} combines with \((-1)^{L-x+n}\) to give \((-1)^x\), which \(Z\) removes.
\end{proof}

\subsubsection{Changing the Hahn parameters}
\label{sec:hahn-connections}\label{sec:hahn-transport}
For nonnegative integers \(a_0,b_0\), let \(U_0=U_{\rm H}(a_0,b_0;L)\) be the reference transform. For real \(a,b>-1\), write \(U=U_{\rm H}(a,b;L)\). The ideal synthesis first applies \(U_0^\dagger U\) to convert the degree coefficients to the reference basis, then applies \(U_0\). We derive the generators used to simulate the basis conversion.

Given the rounded parameters \(a',b'>-1\), the circuit chooses
\[
 a_0=\max\{0,\lfloor a'\rfloor\},\qquad
 b_0=\max\{0,\lfloor b'\rfloor\}.
\]
Each coordinate moves by less than one, so the total length of the two coordinate segments is less than two, independently of the magnitudes of \(a\) and \(b\).

\paragraph{Infinitesimal parameter changes.} Write \(U_{\rm H}=U_{\rm H}(a,b;L)\), and let \(\partial_j\) differentiate its \(j\)th parameter, \(j=1,2\). Define the parameter-connection matrices
\begin{equation}\label{eq:hahn-connection}
 G_j=U_{\rm H}^{\mathsf T}\partial_jU_{\rm H},\qquad
 (G_j)_{m,n}=\sum_{x=0}^L (U_{\rm H})_{x,m}(\partial_jU_{\rm H})_{x,n}.
\end{equation}
Differentiating the orthogonality identity \(U_{\rm H}^{\mathsf T}U_{\rm H}=I\) gives
\[
 0=(\partial_j U_{\rm H})^{\mathsf T}U_{\rm H}
   +U_{\rm H}^{\mathsf T}\partial_j U_{\rm H}
   =G_j^{\mathsf T}+G_j .
\]

To compute the connection entries, set \(s=a+b\) and recall the Hahn node weight \(w_{\rm H}(x)\) and squared polynomial norm \(h_n\) in \Cref{eq:hahn-target-definitions}.
\[
 w_{\rm H}(x)=\frac{(a+1)_x(b+1)_{L-x}}{x!(L-x)!},\qquad
 (U_{\rm H}(a,b;L))_{x,n}=\sqrt{w_{\rm H}(x)/h_n}\,Q_n(x;a,b,L).
\] 
The Hahn squared norm in \cite{dlmf}, with rising factorials expressed as gamma ratios, gives for \(1\le n\le L\)
\begin{equation}\label{eq:hahn-positive-degree-norm}
 h_n=\frac{\Gamma(L+n+s+2)}{\Gamma(n+s+1)}
 \frac{\Gamma(n+b+1)\Gamma(a+1)}{\Gamma(b+1)\Gamma(n+a+1)}
 \frac{\Gamma(n+1)\Gamma(L-n+1)}{(2n+s+1)\Gamma(L+1)^2},
\end{equation} 
For \(n=0\), \(Q_0(x)=1\), so \(h_0=\sum_{x=0}^L w_{\rm H}(x)\). By the binomial expansion~\cite{dlmf}, this sum is the coefficient of \(z^L\) in \((1-z)^{-a-1}(1-z)^{-b-1}=(1-z)^{-s-2}\), which gives
\[
 h_0=\frac{(s+2)_L}{L!}
     =\frac{\Gamma(L+s+2)}{\Gamma(s+2)\Gamma(L+1)}.
\]
All gamma arguments in these formulas are positive for $a,b>-1$. We state the Hahn parameter-derivative expansion and reflection identity in the notation used here. The endpoint coefficient is written in a form without a removable singularity at \(s=-1\).

\begin{lemma}[Hahn parameter-derivative coefficients and reflection formula]
\label{lem:hahn-derivative-coefficients}
Let \(a,b>-1\), \(L\ge1\), and \(s=a+b\). For \(1\le n\le L\), write \(Q_m=Q_m(x;a,b,L)\) for the degree-\(m\) Hahn polynomial. Here \(\partial_2\) differentiates with respect to the second Hahn parameter \(b\), with \(x,a,L\) held fixed. There exist unique coefficients \(c_{m,n}^{(2)}\), \(0\le m\le n\), such that
\[
 \partial_2 Q_n=\sum_{m=0}^{n}c_{m,n}^{(2)}Q_m .
\]
For \(1\le m<n\), the coefficients are
\[
 c_{m,n}^{(2)}=
 \frac{(-1)^{n-m}(2m+s+1)}{(n-m)(n+m+s+1)}
 \frac{\Gamma(n+1)\Gamma(m+s+1)}
      {\Gamma(m+1)\Gamma(n+s+1)}.
\]
For \(m=0\), the coefficient is
\[
 c_{0,n}^{(2)}=
 \frac{(-1)^n\Gamma(s+2)\Gamma(n)}{\Gamma(n+s+2)}.
\]
In particular, \(c_{0,n}^{(2)}=(-1)^n/n\) when \(s=-1\). For \(0\le n,x\le L\),
\[
 Q_n(x;a,b,L)=(-1)^n\frac{(b+1)_n}{(a+1)_n}
 Q_n(L-x;b,a,L).
\]
\end{lemma}
\begin{proof}
First suppose \(s\ne-1\). Following the Hahn parameter-derivative expansion of Koepf and Schmersau~\cite[Corollary~5]{koepf}, we have
\[
 \partial_2 Q_n
 =\sum_{k=0}^{n-1}\frac{1}{s+k+n+1}
 \left(
 Q_n+
 \frac{(-1)^{n-k}(s+1+2k)}{n-k}
 \frac{n!}{(s+1+k)_{n-k}\,k!}Q_k
 \right).
\]
The coefficients in this expansion are unique because \(Q_0,\ldots,Q_n\) have distinct degrees. Compare this with \(\partial_2 Q_n=\sum_{m=0}^{n}c_{m,n}^{(2)}Q_m\).
Thus, for \(0\le m<n\), the coefficient of \(Q_m\) is
\begin{align*}
  c_{m,n}^{(2)}
 &=\frac{1}{s+m+n+1}
 \frac{(-1)^{n-m}(s+1+2m)}{n-m}
 \frac{n!}{(s+1+m)_{n-m}\,m!}\\
 &=\frac{(-1)^{n-m}(2m+s+1)n!}
 {(n-m)(n+m+s+1)m!(s+m+1)_{n-m}}.
\end{align*}
For \(m\ge1\), \(m+s+1>0\), and the identity
\[
 (s+m+1)_{n-m}
 =\frac{\Gamma(n+s+1)}{\Gamma(m+s+1)}
\]
gives the stated formula for \(c_{m,n}^{(2)}\). For \(m=0\), use \((s+1)_n=(s+1)(s+2)_{n-1}\) to cancel \(s+1\). Since \((s+2)_n=(s+2)_{n-1}(n+s+1)\), this yields
\[
 \begin{aligned}
 c_{0,n}^{(2)}
 =\frac{(-1)^n(s+1)n!}{n(n+s+1)(s+1)_n}
 =\frac{(-1)^n\Gamma(n)}{(s+2)_n}
  =\frac{(-1)^n\Gamma(s+2)\Gamma(n)}{\Gamma(n+s+2)}.
 \end{aligned}
\]
The coefficient formulas for \(1\le m<n\) and \(m=0\) are continuous for \(s>-2\), so both are well-defined at \(s=-1\). The Hahn polynomials and their parameter derivatives are continuous for \(a,b>-1\), and \(Q_0,\ldots,Q_L\) form a basis throughout this domain, i.e., \(\partial_2 Q_n=\sum_{m=0}^{n}c_{m,n}^{(2)}Q_m\). Hence the expansion coefficients are continuous in \((a,b)\). Since each formula agrees with its corresponding coefficient for \(s\ne-1\), continuity shows that they also agree at \(s=-1\). In particular, \(c_{0,n}^{(2)}=(-1)^n/n\) there.

Koornwinder's Hahn symmetry and special value~\cite[Eqs.~(35) and (32)]{koornwinderadditions} give
\[
 \begin{aligned}
 Q_n(x;a,b,L)
 =Q_n(L;a,b,L)Q_n(L-x;b,a,L)
 =(-1)^n\frac{(b+1)_n}{(a+1)_n}Q_n(L-x;b,a,L),
 \end{aligned}
\]
as required.
\end{proof}

The next lemma combines the polynomial identities above with the Hahn weights and norms to obtain the matrices used for basis conversion. Dehesa et al.~\cite{dehesaolmosyanez}
derive a related weighted-orthogonality identity for parameter-dependent classical orthonormal polynomials in a continuous variable, including Jacobi and Laguerre polynomials. They differentiate the orthogonality relation with respect to a parameter and expand the polynomial derivatives in the orthonormal basis. The proof below applies the same argument to the finite Hahn weight and the corresponding orthonormal polynomials.

\begin{lemma}[Exact normalized Hahn connections]\label{lem:hahn-connections}
Set \(s=a+b\), and let \(G_1,G_2\) be the parameter-connection matrices from \Cref{eq:hahn-connection}. They are real skew-symmetric, with zero diagonal. For $1\leq m<n$, set $d=n-m$. The exact upper-triangular entry is
\begin{equation}\label{eq:hahn-connection-upper}
 (G_2)_{m,n}=\frac{(-1)^d}{2d}
 \frac{\sqrt{(2m+s+1)(2n+s+1)}}{n+m+s+1}
 \left[\prod_{j=m+1}^{n}
 \frac{j(j+a)(L-j+1)}{(j+s)(j+b)(L+j+s+1)}\right]^{1/2}.
\end{equation}
For \(m=0\) and \(1\le n\le L\),
\begin{equation}\label{eq:hahn-connection-zero}
 (G_2)_{0,n}=\frac{(-1)^n\Gamma(s+2)\Gamma(n)}{2\Gamma(n+s+2)}
 \sqrt{h_0/h_n}.
\end{equation}
In particular, the formula for \(m=0\) has no singularity at $s=-1$. For the diagonal sign matrix \(\Sigma=\diag((-1)^n)_{n=0}^{L}\), the first connection is given by
\begin{equation}\label{eq:hahn-connection-reflection}
 G_1(a,b)=\Sigma G_2(b,a)\Sigma.
\end{equation}
Consequently its upper-triangular entries have positive sign.
\end{lemma}
\begin{proof}
For \(L=0\), \(U_{\rm H}=[1]\) and both connection matrices vanish. For \(L\ge1\), set \(p_n=Q_n/\sqrt{h_n}\) and use the weighted inner product \(\langle f,g\rangle_w=\sum_{x=0}^{L}w_{\rm H}(x)f(x)g(x)\) for real polynomials. For \(0\le m<n\le L\), the derivative of \(h_n^{-1/2}\) contributes a multiple of \(p_n\), which is orthogonal to \(p_m\). The derivative expansion in \Cref{lem:hahn-derivative-coefficients} gives the first identity below. The second follows because \(\partial_2 p_m\) has degree at most \(m<n\) in \(x\).
\[
 \langle p_m,\partial_2 p_n\rangle_w
 =c_{m,n}^{(2)}\sqrt{h_m/h_n},
 \qquad
 \langle \partial_2 p_m,p_n\rangle_w=0.
\]
Differentiating \(\langle p_m,p_n\rangle_w=0\) therefore gives
\[
 \sum_{x=0}^{L}(\partial_2 w_{\rm H}(x))p_m(x)p_n(x)
 =-\langle p_m,\partial_2 p_n\rangle_w.
\]
Using \((U_{\rm H})_{x,n}=\sqrt{w_{\rm H}(x)}\,p_n(x)\) in \Cref{eq:hahn-connection}, the product rule yields
\[
 \begin{aligned}
 (G_2)_{m,n}
 =\langle p_m,\partial_2 p_n\rangle_w
   +\tfrac12\sum_{x=0}^{L}(\partial_2 w_{\rm H}(x))p_m(x)p_n(x)
 =\tfrac12 c_{m,n}^{(2)}\sqrt{h_m/h_n}.
 \end{aligned}
\]
For \(1\le m<n\le L\), applying \(\Gamma(z+1)=z\Gamma(z)\) to the adjacent norm ratios from \Cref{eq:hahn-positive-degree-norm} and multiplying gives
\[
 \frac{h_m}{h_n}
 =\frac{2n+s+1}{2m+s+1}
 \prod_{j=m+1}^{n}
 \frac{(j+s)(j+a)(L-j+1)}
      {j(j+b)(L+j+s+1)}.
\]
Substituting this ratio and \(c_{m,n}^{(2)}\) from \Cref{lem:hahn-derivative-coefficients} gives the interior formula. For \(m=0\), inserting \(c_{0,n}^{(2)}\) from the same lemma gives the first-row formula, including at \(s=-1\).

Let \(R\) be the reflection on the Hahn node register given by \(R\ket x=\ket{L-x}\), and put \(r_n=(b+1)_n/(a+1)_n>0\). The weight formula in \Cref{eq:hahn-target-definitions} gives \(w_{\rm H}(x;a,b)=w_{\rm H}(L-x;b,a)\). By the polynomial reflection in \Cref{lem:hahn-derivative-coefficients},
\[
 \begin{aligned}
 h_n(a,b)
 =r_n^2\sum_{x=0}^{L}w_{\rm H}(L-x;b,a)Q_n(L-x;b,a,L)^2
 =r_n^2 h_n(b,a).
 \end{aligned}
\]
Since \(r_n>0\), it cancels against \(\sqrt{r_n^2}\) in the normalized entries, so
\[
 (U_{\rm H}(a,b;L))_{x,n}=(-1)^n(U_{\rm H}(b,a;L))_{L-x,n}.
\]
This is \(U_{\rm H}(a,b;L)=R\,U_{\rm H}(b,a;L)\Sigma\) in matrix form. Differentiating this identity in \(a\) gives \((\partial_1 U_{\rm H})(a,b;L)=R\,(\partial_2 U_{\rm H})(b,a;L)\Sigma\). Substituting both identities into \Cref{eq:hahn-connection} and using \(R^{\mathsf T}R=I\) gives \(G_1(a,b)=\Sigma G_2(b,a)\Sigma\). For \(m<n\), the factor \((-1)^{m+n}\) from reflection cancels the sign \((-1)^{n-m}\) of \((G_2(b,a))_{m,n}\).
\end{proof}

\paragraph{Schr\"odinger evolution for basis conversion.} Let \((x_1(t),x_2(t))\), \(0\le t\le T\), be a piecewise smooth path in \((-1,\infty)^2\) from \((a_0,b_0)\) to \((a,b)\). Write \(U(t)=U_{\rm H}(x_1(t),x_2(t);L)\), \(W(t)=U(0)^\dagger U(t)\), and \(G(t)=U(t)^\dagger U'(t)\) where the path is differentiable.

\begin{lemma}[Basis conversion from its generator]
\label{lem:hahn-generator-transport}
Let \(H(t)=-iG(t)\) and \(W_{\rm sim}(t)=W(t)^\dagger\). The basis conversion and its adjoint satisfy
\begin{equation}\label{eq:ordering}
 \begin{aligned}
 W'(t)&=W(t)G(t)=iW(t)H(t), & W(0)&=I,\\
 W_{\rm sim}'(t)&=-iH(t)W_{\rm sim}(t), & W_{\rm sim}(0)&=I,\\
 U_{\rm H}(a,b;L)&=U(0)W(T).
 \end{aligned}
\end{equation}
On each time interval where the path is smooth, \(H(t)\) is Hermitian and the differential equations hold. The adjoint evolution \(W_{\rm sim}(t)\) is unitary for \(0\le t\le T\).
\end{lemma}
\begin{proof}
On a smooth interval, the chain rule and \Cref{eq:hahn-connection} give
\[
 G(t)=\sum_{j=1}^2 x_j'(t)G_j(x_1(t),x_2(t)).
\]
The matrices \(G_j\) are real and skew-symmetric, so \(H(t)=-iG(t)\) is Hermitian. Since \(U(t)U(t)^{\mathsf T}=I\), the definition of \(G(t)\) gives \(U'(t)=U(t)G(t)\). Differentiating \(W(t)=U(0)^\dagger U(t)\) gives
\[
 W'(t)=U(0)^\dagger U'(t)=W(t)G(t)=iW(t)H(t).
\]
Taking the adjoint gives the Schr\"odinger equation
\[
 W_{\rm sim}'(t)=G(t)^\dagger W_{\rm sim}(t)
 =-G(t)W_{\rm sim}(t)=-iH(t)W_{\rm sim}(t).
\]
The product \(W_{\rm sim}(t)=U(t)^{\mathsf T}U(0)\) is unitary for every \(t\), including the joins. The initial and terminal values of \(U(t)\) give both initial conditions and \(U_{\rm H}(a,b;L)=U(0)W(T)\).
\end{proof}

The Schr\"odinger evolution in \Cref{lem:hahn-generator-transport} is
\[
 W_{\rm sim}(t)=\mathcal T\exp\!\left(-i\int_0^t H(u)\,du\right),
\]
where \(\mathcal T\) denotes chronological time ordering. We use this evolution in \Cref{thm:hahn-transport-circuit} to approximate the conversion at the end of the parameter path.

\subsubsection{Hahn transforms from the QKT}
\label{sec:qkt-algorithm}\label{sec:primitives}
For \(a,b\in\{-\tfrac12,\tfrac12\}\), the Hahn matrix is one QKT up to index maps and signs. At the polynomial level, these special cases follow from Koornwinder's quadratic transformations between Kravchuk and dual Hahn polynomials~\cite[Example~2.13, Eqs.~(2.38)--(2.41)]{koornwinderquadratic} and Hahn--dual Hahn duality~\cite[Eq.~18.21.1]{dlmf}. Our reductions put these relations in normalized matrix form, with the index maps and signs needed by the circuit.

We use the Kravchuk polynomials with parameter \(p=\tfrac12\) \cite[Table~18.19.1]{dlmf}. Throughout this paper, the Kravchuk transform denotes the normalized transform associated with this choice. Let \(K\ge0\) and \(D=K+1\), and define its real matrix \(M_K\) by
\[
 (M_K)_{j,k}=2^{-K/2}\sqrt{\frac{\binom Kj}{\binom Kk}}
 \sum_{r=0}^k(-1)^r\binom jr\binom{K-j}{k-r},
 \qquad 0\le j,k\le K ,
\]
with out-of-range binomial coefficients equal to zero. For each degree $0\le k\le K$, the normalized Kravchuk function and its corresponding function state are
\begin{equation}\label{eq:kravchuk-function-state}
 \varphi_k^{(K)}(j)=(M_K)_{j,k},\qquad
 \ket{\mathrm K_k^{(K)}}=\sum_{j=0}^{K}\varphi_k^{(K)}(j)\ket j.
\end{equation}
The states are orthonormal, and the ideal QKT maps $\ket k\mapsto\ket{\mathrm K_k^{(K)}}$. This convention fixes all phases required by the special Hahn transforms. Feinsilver and Kocik identify the symmetric tensor representation of a Hadamard matrix with a Krawtchouk matrix~\cite[Proposition~3.1]{feinsilverkocik}; their matrix uses different normalization and basis conventions. In our conventions, \(M_K\) is the matrix of the normalized Hadamard transform restricted to the symmetric subspace:
\[
 (M_K)_{j,k}=\bra{D_j}H^{\otimes K}\ket{D_k},
 \qquad \ket{D_k}=\binom Kk^{-1/2}
 \sum_{\substack{z\in\{0,1\}^K\\ |z|=k}}\ket{z},
\]
where \(|z|\) denotes the number of ones in \(z\). To verify the normalization and signs, for \(z\in\{0,1\}^K\), write
\[
 H^{\otimes K}\ket z
 =2^{-K/2}\sum_{y\in\{0,1\}^K}(-1)^{y\cdot z}\ket y,
\]
where \(y\cdot z=\sum_{i=1}^K y_i z_i\). Fix an output string \(y\) of weight \(j\). Among input strings \(z\) of weight \(k\), exactly \(\binom jr\binom{K-j}{k-r}\) have \(r\) ones in positions where \(y\) has a one. Each has phase \((-1)^r\). Summing over all \(\binom Kj\) output strings of weight \(j\) and including the two Dicke-state normalization factors gives \begingroup
\small
\[
 \begin{aligned}
 \bra{D_j}H^{\otimes K}\ket{D_k}
 =\frac{2^{-K/2}\binom Kj}
 {\sqrt{\binom Kj\binom Kk}}
 \sum_{r=0}^{k}(-1)^r\binom jr\binom{K-j}{k-r}
 =2^{-K/2}\sqrt{\frac{\binom Kj}{\binom Kk}}
 \sum_{r=0}^{k}(-1)^r\binom jr\binom{K-j}{k-r}
 =(M_K)_{j,k}.
 \end{aligned}
\]
\endgroup The Dicke states serve only in the analysis; the algorithms store the label in a binary register of \(\lceil\log_2(K+1)\rceil\) qubits.

For \(L\ge0\) and \(r,s\in\{0,1\}\), put
\[
 a=r-\tfrac12,\qquad b=s-\tfrac12,\qquad K=2L+r+s .
\]
Define the isometries \(P_r,F_{r,s}:\mathbb C^{L+1}\to\mathbb C^{K+1}\) by
\begin{equation}\label{eq:hahn-parity-isometries}
 P_r\ket x=\ket{2x+r},\qquad 0\le x\le L,
\end{equation}
and
\[
 F_{r,s}\ket n=
 \begin{cases}
 \ket L,& (r,s,n)=(0,0,0),\\[3pt]
 \displaystyle\frac{\ket{L-n}+(-1)^r\ket{L+r+s+n}}{\sqrt2},
    &\text{otherwise},
 \end{cases}
 \qquad 0\le n\le L.
\]
The adjoint \(P_r^\dagger\) sends \(\ket{2x+r}\) to \(\ket x\) and sends the labels of the other parity to zero.

\begin{lemma}[Four exact Hahn transforms from the QKT]\label{lem:hahn-anchor}
Let \(\Sigma=\diag\big((-1)^x\big)_{x=0}^{L}\) be the sign matrix on \(\mathbb C^{L+1}\). With \(a,b,K\) and the isometries above, the normalized Hahn matrix satisfies
\begin{equation}\label{eq:anchor}
 U_{\rm H}(a,b;L)=\Sigma P_r^\dagger M_K F_{r,s}.
\end{equation}
The output of \(M_K F_{r,s}\) is supported on labels of parity \(r\).
\end{lemma}
\begin{proof}
For \(L=0\), the definition of \(M_K\) for \(K=0,1,2\) gives \(M_K F_{r,s}\ket0=\ket r\) in all four cases. Both sides of the identity are \([1]\). Assume \(L\ge1\) below.

Let \(k_j(p;K)=K_j(p;\tfrac12,K)\) denote the degree-\(j\) Kravchuk polynomial. The Kravchuk generating function~\cite[Eq.~18.23.3]{dlmf} gives \(\binom Kj k_j(p;K)\) as the coefficient of \(z^j\) in \((1-z)^p(1+z)^{K-p}\). By the symmetry of \(M_K\) in its Dicke representation, the definition of \(M_K\) gives
\[
 (M_K)_{j,p}=2^{-K/2}\sqrt{\binom Kj\binom Kp}\,k_j(p;K).
\]
Replacing \(p\) by \(K-p\) in the generating function is equivalent to replacing \(z\) by \(-z\). Thus
\[
 (M_K)_{j,K-p}=(-1)^j(M_K)_{j,p}.
\]
For \(F_{r,s}\ket n\) with distinct reflected labels, take \(p=L-n\). Its QKT output has entry \((1+(-1)^{r+j})(M_K)_{j,p}/\sqrt2\) at label \(j\), so the output is supported on labels of parity \(r\). For \(F_{0,0}\ket0=\ket L\), reflection at \(p=K/2=L\) again gives even support.

Write \(V=\Sigma P_r^\dagger M_K F_{r,s}\). Since \(F_{r,s}\) is an isometry and \(M_K\) is orthogonal, the parity support makes \(V\) orthogonal. On the supported labels, the QKT entries carry a factor \(\sqrt2\) for reflected pairs and a factor one for the single central label.

In Koornwinder's quadratic transformations \cite[Example~2.13]{koornwinderquadratic}, take the half-degree to be \(x\). For \((r,s)=(0,0)\), use Eq.~(2.38) with size \(L\) and centered argument \(-n\). For \((r,s)=(1,1)\), use Eq.~(2.39) with size \(L+1\) and centered argument \(-n-1\). For \((r,s)=(0,1)\) and \((1,0)\), use Eqs.~(2.40) and~(2.41), respectively, both with size \(L\) and centered argument \(-n-1\). The dual Hahn argument in each case is \(n(n+a+b+1)\). Hahn--dual Hahn duality~\cite[Eq.~18.21.1]{dlmf} then gives
\[
 k_{2x+r}(L-n;K)
 =\frac{(a+1)_x}{(-L-b)_x}\,c_n Q_n(x;a,b,L),
 \qquad
 c_n=
 \begin{cases}
 1,&r=0,\\[2pt]
 (2n+1+s)/K,&r=1 .
 \end{cases}
\]
For \((r,s)=(1,0)\), this uses \((-L-\tfrac12)_{x+1}=(-L-\tfrac12)(-L+\tfrac12)_x\). The denominators have sign \((-1)^x\) for \(0\le x\le L\). This sign is canceled by \(\Sigma\) in \(V\). The row binomial and the absolute ratio of rising factorials depend only on \(x\). The column binomial, the pairing factor, and \(c_n\) depend only on \(n\). Grouping the positive factors by index gives
\[
 V_{x,n}=d_x e_n Q_n(x),
\]
where \(Q_n(x)\), \(w_{\rm H}(x)\), and \(h_n\) are evaluated at the parameters of that case.

Since \(Q_0(x)=1\), orthogonality of column \(n\ge1\) to column zero gives \(\sum_{x=0}^L d_x^2 Q_n(x)=0\). The Hahn weights satisfy the same equations. The polynomials \(Q_1,\ldots,Q_L\) are linearly independent on the \(L+1\) nodes, so these equations have a one-dimensional nullspace. Hence \(d_x^2=c\,w_{\rm H}(x)\) for a constant \(c>0\). The squared norm of column \(n\) is \(c e_n^2 h_n=1\). By positivity,
\[
 d_xe_n=\sqrt{w_{\rm H}(x)/h_n}.
\]
This identifies \(V\) with the Hahn matrix.
\end{proof}

\subsection{Implementation of the circuit factors}\label{sec:hahn-implementation}
We first implement the integer Hahn transform and then the basis conversion for general real parameters. The exact Kravchuk reductions give the faster circuit for the four special pairs \(a,b\in\{-\tfrac12,\tfrac12\}\). For \(L=0\) the Hahn transform is the identity.

\subsubsection{Integer Hahn circuit}
The following circuit uses the fixed-weight identity in \Cref{lem:hahn-spin-restriction} to obtain Hahn synthesis from the inverse Clebsch--Gordan transform.

\begin{algorithm}[H]
\caption{Integer-parameter Hahn transform}\label{alg:hahn-integer}
\small
\algrenewcommand{\algorithmicrequire}{\textbf{Input:}}
\begin{algorithmic}[1]
\Require Cutoff \(D\ge1\), tolerance \(0<\epsilon<1/10\), a state on labels
\(\ket{L,a,b,n}\) with \(L,a,b\) nonnegative integers, \(2L+a+b\le D\),
and \(0\le n\le L\), and zero-initialized ancilla qubits.
\State Compute
\[
 K_1=L+b,\qquad K_2=L+a,\qquad 2j=a+b+2n,\qquad 2m=-a-b .
\]
Clear \(n\) using \(n=(2j-a-b)/2\). Keep the registers \(L,a,b\).
\State Apply the inverse Clebsch--Gordan circuit of
\Cref{thm:hahn-clebsch-gordan} at tolerance \(\epsilon\).
The ideal output occupations are \(\ket{x,L-x}\) because their
sum is \(m+(K_1+K_2)/2=L\).
\State Apply the phase \((-1)^x\). Clear the second occupation
using \(L-x\) and uncompute \(K_1,K_2\) using \(L,a,b\).
Return \(x\) and the parameter registers.
\end{algorithmic}
\end{algorithm}

\begin{corollary}[Integer-parameter Hahn transform]\label{thm:hahn-integer}
Let \(D\ge1\) and \(0<\epsilon<1/10\). On nonnegative integer labels \(L,a,b,n\) with \(2L+a+b\le D\) and \(0\le n\le L\), define
\[
 V_{\rm H}\ket{L,a,b,n}=\ket{L,a,b}\,U_{\rm H}(a,b;L)\ket n .
\]
\Cref{alg:hahn-integer} implements a circuit \(\bar V_{\rm H}\) such that for every input state \(\ket\psi\) supported on these labels,
\[
 \left\|\bar V_{\rm H}(\ket\psi\ket0_W)
             -(V_{\rm H}\ket\psi)\ket0_W\right\|_2\le\epsilon .
\]
The circuit uses \(\widetilde O(B_D^3\log(1/\epsilon))\) gates and \(\widetilde O(B_D^2)\) ancilla qubits, with \(B_D\) as in \Cref{thm:hahn-clebsch-gordan}.
\end{corollary}
\begin{proof}
By \Cref{lem:hahn-spin-restriction}, the ideal operations in \Cref{alg:hahn-integer} give \(V_{\rm H}\). The exact label changes, phase, and cleanup preserve the joint-state error \(\epsilon\) of the inverse Clebsch--Gordan call in \Cref{thm:hahn-clebsch-gordan}. They use \(O(\log(D+2))\) additional gates and temporary qubits, giving the stated complexity bounds.
\end{proof}

For fixed \(L,a,b\), take \(D=\max\{1,2L+a+b\}\), since the two doubled spin sizes sum to \(K_1+K_2=2L+a+b\). The gate and ancilla-qubit bounds are therefore polylogarithmic in \(L+2\), \(a+b+2\), and \(1/\epsilon\). For a superposition of parameter labels, one cutoff \(D\) bounds \(2L+a+b\) throughout the support.

Prakash et al.~\cite[Theorems~7.6 and~7.9]{prakashsu2} derive the integer Hahn circuit from Jacobi analysis in their \(\mathrm{SU}(2)\) Fourier construction and use it to implement the Clebsch--Gordan transform. Our direct Clebsch--Gordan circuit supplies the integer Hahn transform in \Cref{thm:hahn-integer}. See \Cref{sec:related} for the comparison.

\subsubsection{Basis conversion from the integer parameters}
\label{sec:hahn-transport-implementation}
For \(L\ge1\), \(a,b>-1\), and target error \(0<\epsilon<1/10\), set
\begin{equation}\label{eq:hahn-transport-parameters}
 A=\max\{\tfrac12,a,b\},\qquad
 \delta=\min\{\tfrac12,1+a,1+b\},\qquad
 R=\lceil\log_2(L+2)\rceil,\qquad \Lambda=24R .
\end{equation}
In the circuit setup, supply powers of two in place of \(A,\delta\), rounding \(A\) upward and \(\delta\) downward by at most a factor of two. Similarly, replace \(\epsilon\) by a power of two in \((\epsilon/2,\epsilon]\); this changes the bounds below only by constant factors. Use these certified bounds and this rounded \(\epsilon\) in the definitions
\begin{equation}\label{eq:hahn-algorithm-resources}
 B_0=\log_2((L+2)/\epsilon),\qquad
 B=\log_2\!\left(\frac{(L+2)(A+2)}{\delta\epsilon}\right),\qquad
 \rho=\frac{\epsilon\delta}{16\Lambda}.
\end{equation}
Supply \(O(B)\)-bit binary fixed-point approximations \(a',b'\), each with absolute error at most \(\rho\). It suffices to use \(\lceil\log_2(1/\rho)\rceil+1\) fractional bits and enough integer bits for the interval \([-1,A+1]\). Set \(a_0=\max\{0,\lfloor a'\rfloor\}\), \(b_0=\max\{0,\lfloor b'\rfloor\}\), and \(U_0=U_{\rm H}(a_0,b_0;L)\). The approximation determines the integer starting point exactly.

\begin{theorem}[Hahn basis conversion]\label{thm:hahn-transport-circuit}
With the parameters in \Cref{eq:hahn-transport-parameters,eq:hahn-algorithm-resources}, there is a circuit \(\bar W\) such that for every input state \(\ket\psi\in\mathbb C^{L+1}\),
\[
 \left\|\bar W(\ket\psi\ket0_W)
        -\bigl(U_0^\dagger U_{\rm H}(a,b;L)\ket\psi\bigr)\ket0_W\right\|_2
 \le 3\epsilon/4 .
\]
It uses \(\widetilde O(B^5)\) gates and \(\widetilde O(B^2)\) ancilla qubits.
\end{theorem}

By \Cref{lem:hahn-generator-transport}, the adjoint of the basis conversion along the rounded path is generated by the coordinate Hamiltonians \(-i\Delta G_j\), where \(\Delta\) is the change of coordinate \(j\) on its unit-time interval. The proof in Appendix~\ref{app:hahn-transport-circuit-proof} uses the shifts and swap of \Cref{lem:hahn-block} and simulates the evolution by \Cref{thm:time-dependent-simulation}, which uses Low and Wiebe's truncated Dyson expansion~\cite[Lemma~5 and Appendix~B]{lowwiebe}. For a negative coordinate the path successively halves the distance to \(-1\). Summing the normalizations along this path gives \(O(B)\) simulation segments. Inverting the simulation returns the basis conversion.

\paragraph{Relation to \cite{sethibao}.} Sethi and Bao~\cite[Eq.~(29) and Theorem~7]{sethibao} construct a block encoding of the Hahn basis-conversion Hamiltonian using weighted shifts. Their analysis establishes polylogarithmic complexity in $L$ and $1/\epsilon$ for parameters in a fixed compact rectangle contained in $(-\tfrac12,\infty)^2$ and containing $(\tfrac12,\tfrac12)$.

Extending their construction to parameters below $-\tfrac12$ encounters a normalization barrier. Specifically, \Cref{prop:hahn-shift-threshold} shows that when the varied parameter $\theta_j<-\tfrac12$, every exact decomposition of the generator into contractive weighted shifts requires normalization $ \Omega_{a,b}\!\left(L^{-(2\theta_j+1)/4}\right).$ The same lower bound holds for approximate decompositions at the accuracy specified in the proposition. Consequently, extending their exact weighted-shift decomposition and uniform segmentation rule \cite[Eq.~(56) and proof of Theorem~10]{sethibao} to a fixed nonzero parameter change ending in this regime would require polynomially many simulation segments in $L$.

Our construction combines weighted shifts with a swap operation, allowing the resulting block encoding to accommodate the larger matrix entries while retaining logarithmic normalization in $L$ for fixed parameters. This enables polylogarithmic quantum Hahn transforms throughout the parameter range $a,b>-1$.

\subsubsection{Special Hahn transforms from the QKT}
\label{sec:hahn-special-implementation}
The factorization in \Cref{lem:hahn-anchor} gives one circuit construction for all four pairs \(a,b\in\{-\tfrac12,\tfrac12\}\).

\input{direct_qkt_algorithm}

\begin{theorem}[Implementation of the special Hahn transforms]
\label{thm:hahn-special-implementation}
Let $a,b\in\{-\tfrac12,\tfrac12\}$, $L\ge1$, and $0<\eta<1/10$. There is a quantum algorithm implemented by a unitary circuit $\bar U_{\rm H}$ such that for every input state \(\ket\psi\in\mathbb C^{L+1}\),
\[
 \left\|\bar U_{\rm H}(\ket\psi\ket0_{\rm work})
 -(U_{\rm H}(a,b;L)\ket\psi)\ket0_{\rm work}\right\|_2\le\eta .
\]
The total gate and workspace bounds are
\[
 \widetilde O\!\left((\log(L+2)+\log(1/\eta))^3\right)
 \ \text{gates},\qquad
 O\!\left((\log(L+2)+\log(1/\eta))^2\right)
 \ \text{workspace qubits}.
\]
For $L=0$ all four transforms are the identity.
\end{theorem}

\begin{proof}
For $L=0$, use the identity. Otherwise, put $r=a+\tfrac12$, $s=b+\tfrac12$, and $K=2L+r+s$. Take the QKT circuit $\bar M_{K,\eta}$ of \Cref{thm:imported-qkt} on a label register of $w=\lceil\log_2(K+1)\rceil$ qubits, and initialize the workspace to zero. The other factors in \Cref{lem:hahn-anchor} have the following exact circuits.

\begin{enumerate}
\item \emph{Reflected-label preparation.} Implement $F_{r,s}$ as follows.
 \begin{enumerate}
 \item If $r+s>0$, apply $H$ to the zero branch qubit. If $r=s=0$, apply $H$ only when $n\ne0$, and uncompute the test before changing the label. Apply $Z^r$ to the branch qubit.
 \item On branch $0$, complement the label bits and add $L+1$. On branch $1$, add $L+r+s$. Modulo $2^w$, the resulting state is
 \[
  \frac{\ket{L-n}_{\rm lab}\ket0_{\rm br}
    +(-1)^r\ket{L+r+s+n}_{\rm lab}\ket1_{\rm br}}{\sqrt2}
 \]
 when the branch qubit was put in superposition. For the exceptional case $r=s=n=0$, the state is $\ket L_{\rm lab}\ket0_{\rm br}$.
 \item XOR the predicate $\ell>L$ into the branch using the output label $\ell$, then uncompute the comparison. The left labels are at most $L$ and the right labels are greater than $L$ whenever both branches are present. This clears the branch qubit and implements
 \[
  \ket n_{\rm lab}\ket0_{\rm br}\ket0_{\rm arith}
  \longmapsto (F_{r,s}\ket n)_{\rm lab}\ket0_{\rm br}\ket0_{\rm arith}.
 \]
 \end{enumerate}

\item \emph{Parity decoding.} Separate the low bit and XOR $r$ into it. On the full label register, this acts as
\[
 \ket{2x+\nu}_{\rm lab}
 \longmapsto \ket x_{\rm out}\ket{\nu\oplus r}_{\rm par},
 \qquad 0\le x<2^{w-1},\quad \nu\in\{0,1\}.
\]
Keep the parity bit and any high bits beyond the $\lceil\log_2(L+1)\rceil$ output bits in the workspace.

\item \emph{Sign correction.} Apply $Z$ to the least significant output bit to implement $\Sigma$.
\end{enumerate}
Apply the QKT between preparation and decoding. By \Cref{lem:hahn-anchor}, the ideal QKT output has parity $r$ and decodes to $0\le x\le L$, so the retained bits are zero on the ideal output. The exact unitary circuits above preserve the joint-state error bound $\eta$ in \Cref{thm:imported-qkt}. The reduction uses one QKT call and $O(w)$ additional gates and workspace qubits for ripple-carry arithmetic and wire relabeling. The additional circuits can be generated efficiently from $L,r,s$. Thus if the QKT circuit descriptions can be generated classically in time polynomial in their length and the supplied input bit length, the same holds for the Hahn circuit. The cost of the QHT-based QKT in \Cref{thm:imported-qkt} gives the stated total bounds.
\end{proof}

\subsection{Quantum Hahn transform algorithm and guarantees}
\label{sec:hahn-algorithm}
Let \(W(T)\) be the basis conversion along the rounded path from \((a_0,b_0)\) to \((a',b')\), as in \Cref{lem:hahn-generator-transport}. With \(U_0=U(0)\), the exact factorization is
\begin{equation}\label{eq:hahn-factorization}
 U_{\rm H}(a',b';L)=U_0W(T).
\end{equation}

\begin{algorithm}[H]
\caption{Quantum Hahn transform}\label{alg:hahn}
\small
\algrenewcommand{\algorithmicrequire}{\textbf{Input:}}
\begin{algorithmic}[1]
\Require \(L\ge0\), \(a,b>-1\), target error
\(0<\epsilon<1/10\), and \(\ket c=\sum_{n=0}^L c_n\ket n\) with
zero-initialized ancilla qubits.
\State If \(L=0\), return the input. If \(a,b\in\{-\tfrac12,\tfrac12\}\)
are specified exactly, use \Cref{thm:hahn-special-implementation} at
tolerance \(\epsilon/4\) and return its node register.
\State Use the certified bounds and fixed-point approximations \(a',b'\)
specified in \Cref{sec:hahn-transport-implementation}.
Set \(a_0=\max\{0,\lfloor a'\rfloor\}\) and \(b_0=\max\{0,\lfloor b'\rfloor\}\).
\State Apply the basis-conversion circuit of \Cref{thm:hahn-transport-circuit}.
The ideal state at the supplied parameters is \(W(T)\ket c\).
\State Load the fixed labels \(L,a_0,b_0\) into zero-initialized registers.
Apply \Cref{alg:hahn-integer} with cutoff \(D=2L+a_0+b_0\) and error
\(\epsilon/4\). Reverse the loading bit flips and return the node register.
\end{algorithmic}
\end{algorithm}

\begin{theorem}[Quantum Hahn transform]\label{thm:main}
Let \(a,b>-1\), \(L\ge1\), and \(0<\epsilon<1/10\). \Cref{alg:hahn} implements a circuit \(\bar U_{\rm H}\) such that for every input state \(\ket\psi\in\mathbb C^{L+1}\),
\[
 \left\|\bar U_{\rm H}(\ket\psi\ket0_W)
     -(U_{\rm H}(a,b;L)\ket\psi)\ket0_W\right\|_2\le\epsilon .
\]
The circuit uses \(\widetilde O(B^5)\) gates and \(\widetilde O(B^2)\) ancilla qubits, with \(B\) from \Cref{eq:hahn-algorithm-resources}. The constants hidden in both bounds are independent of \(L,a,b,A,\delta,\epsilon\). When \(a,b\in\{-\tfrac12,\tfrac12\}\) are specified exactly, the bounds are \(\widetilde O(B_0^3)\) gates and \(O(B_0^2)\) ancilla qubits.
\end{theorem}
\begin{proof}
For the four exactly specified special pairs, the bounds follow from \Cref{thm:hahn-special-implementation} at tolerance \(\epsilon/4\).

In the general branch, let \(W(T)\) be the rounded basis conversion in \Cref{eq:hahn-factorization}. The proof of \Cref{thm:hahn-transport-circuit} bounds the error of the first call relative to \(W(T)\) by \(\epsilon/2\) and the error from rounding the endpoint by \(\epsilon/4\). The integer Hahn circuit together with the loading and unloading gates is unitary and preserves the first call's error. On the ideal converted state \(W(T)\ket\psi\) with zero workspace, \Cref{thm:hahn-integer} bounds the integer Hahn error by \(\epsilon/4\). The ideal integer Hahn map preserves \(L,a_0,b_0\), so reversing the loading bit flips returns those registers to zero in the ideal output and preserves the error bound. By \Cref{eq:hahn-factorization}, the error relative to \(U_0W(T)=U_{\rm H}(a',b';L)\) is at most \(3\epsilon/4\). Adding the endpoint error gives error at most \(\epsilon\) relative to \(U_{\rm H}(a,b;L)\).

The parameter bounds and precision in \Cref{eq:hahn-transport-parameters,eq:hahn-algorithm-resources} give \(a_0,b_0\le A+1\), so the spin cutoff \(D=2L+a_0+b_0\) is at most \(2(L+2)(A+2)\). Thus \(B_D=\log_2(4(D+2)/\epsilon)=O(B)\) for the call to \Cref{thm:hahn-integer} at tolerance \(\epsilon/4\). The three binary labels \(L,a_0,b_0\) use \(O(\log(D+2))=O(B)\) ancilla qubits in total. Loading and unloading them takes at most one bit flip per bit each way. Since \(\log(1/\epsilon)=O(B)\), \Cref{thm:hahn-integer} gives \(\widetilde O(B^4)\) gates and \(\widetilde O(B^2)\) ancilla qubits for the integer call. Together with the \(\widetilde O(B^5)\) gates and \(\widetilde O(B^2)\) ancilla qubits for basis conversion in \Cref{thm:hahn-transport-circuit}, this gives the claimed total bounds after padding to a common layout.
\end{proof}

For \(L\ge1\) and \(a,b<-L\), write \(a=-L-u\) and \(b=-L-v\), so \(u,v>0\). Define the effective Hahn parameters by
\[
 (a_*,b_*)=(-b-L-1,-a-L-1)=(v-1,u-1).
\]
Both parameters are greater than \(-1\). The normalized Hahn matrix \(U_{\rm H}^{(-)}(a,b;L)\) is defined by \Cref{eq:hahn-target-definitions} with the positive weight and squared norms
\[
 \widehat w_{\rm H}(x)=(-1)^L w_{\rm H}(x;a,b,L),
 \qquad
 \widehat h_n=\sum_{x=0}^L\widehat w_{\rm H}(x)Q_n(x;a,b,L)^2 .
\]
Let \(R_L\ket n=\ket{L-n}\) and \(D_L\ket x=(-1)^x\ket x\).

\begin{corollary}[Quantum Hahn transform in the second orthogonality regime]
\label{cor:hahn-second-regime}
Let \(L\ge1\) and \(a,b<-L\). Then
\begin{equation}\label{eq:hahn-second-regime}
 U_{\rm H}^{(-)}(a,b;L)=D_L\,U_{\rm H}(a_*,b_*;L)\,R_L .
\end{equation}

Given the effective parameters \((a_*,b_*)\) in the input format of \Cref{sec:hahn-transport-implementation}, run \Cref{alg:hahn} at tolerance \(0<\epsilon<1/10\) between the degree reflection \(R_L\) and the node phase \(D_L\). The resulting circuit \(\bar U_{\rm H}^{(-)}\) satisfies, for every input state \(\ket c\in\mathbb C^{L+1}\),
\[
 \left\|\bar U_{\rm H}^{(-)}(\ket c\otimes\ket0_W)
 -\bigl(U_{\rm H}^{(-)}(a,b;L)\ket c\bigr)\otimes\ket0_W\right\|_2
 \le\epsilon ,
\]
where \(\ket0_W\) initializes the ancilla qubits. Put
\[
 A_*=\max\{\tfrac12,a_*,b_*\},\qquad
 \delta_*=\min\{\tfrac12,1+a_*,1+b_*\},\qquad
 B_*=\log_2\!\left(\frac{(L+2)(A_*+2)}{\delta_*\epsilon}\right).
\]
The circuit uses \(\widetilde O(B_*^5)\) gates and \(\widetilde O(B_*^2)\) ancilla qubits with absolute implied constants. When \(u,v\in\{\tfrac12,\tfrac32\}\) are specified exactly, the effective parameters satisfy \(a_*,b_*\in\{-\tfrac12,\tfrac12\}\). In these cases it uses \(\widetilde O(B_0^3)\) gates and \(O(B_0^2)\) ancilla qubits, with \(B_0=\log_2((L+2)/\epsilon)\).
\end{corollary}
\begin{proof}
Apply the Hahn identity recorded by Borodin~\cite[Sec.~3.2, Eq.~(3)]{borodinfinite}, who credits Koornwinder, with \((\alpha,\beta,N)=(a,b,L)\). The transformed parameters are \((-b-L-1,-a-L-1)=(a_*,b_*)\), and the identity gives
\[
 Q_n(x;a,b,L)=r_x Q_{L-n}(x;a_*,b_*,L),\qquad
 r_x=\frac{(v)_x}{(a+1)_x}
     =(-1)^x\frac{(v)_x(u)_{L-x}}{(u)_L}.
\]
Substituting \((a+1)_x=(-1)^x(u)_L/(u)_{L-x}\) and \((b+1)_{L-x}=(-1)^{L-x}(v)_L/(v)_x\) in the weight gives
\[
 \widehat w_{\rm H}(x)
 =\frac{(u)_L(v)_L}{x!(L-x)!(u)_{L-x}(v)_x}>0,\qquad
 \widehat w_{\rm H}(x)r_x^2
 =\frac{(v)_L}{(u)_L}\,w_{\rm H}(x;a_*,b_*,L).
\]
Multiplying the second identity by \(Q_{L-n}(x;a_*,b_*,L)^2\) and summing gives \(\widehat h_n=\frac{(v)_L}{(u)_L}h_{L-n}(a_*,b_*,L)\). The common factor cancels in the normalized matrix entry, yielding
\[
 \bigl(U_{\rm H}^{(-)}(a,b;L)\bigr)_{x,n}
 =(-1)^x\bigl(U_{\rm H}(a_*,b_*;L)\bigr)_{x,L-n}.
\]
This is \Cref{eq:hahn-second-regime}.

The input precision in \Cref{eq:hahn-algorithm-resources} is evaluated at \((a_*,b_*)\). When approximations to \((a,b)\) are supplied, negating, translating, and interchanging the coordinates preserves the absolute error in each corresponding effective parameter. Apply \Cref{thm:main} at \((a_*,b_*)\) to \(R_L\ket c\) with tolerance \(\epsilon\). The node phase \(D_L\) preserves the joint-state error by unitarity and gives the target in \Cref{eq:hahn-second-regime}.

Implement \(R_L\) by reversible ripple-carry subtraction on \(\lceil\log_2(L+1)\rceil\) bits~\cite[Secs.~2 and~4.3]{cuccaroadder}. Implement \(D_L\) by applying \(Z\) to the least significant node bit. The two operations use \(O(\log(L+2))\) additional gates and temporary qubits. Substituting \(A_*,\delta_*\) in \Cref{eq:hahn-algorithm-resources} gives \(B_*\). Rounding the bounds to powers of two changes this by at most a constant, so \Cref{thm:main} supplies the stated bounds. For fixed \(u,v\), \(B_*-B_0=\log_2((A_*+2)/\delta_*)\) is constant. For exactly specified \(u,v\in\{\tfrac12,\tfrac32\}\), the effective pair \((v-1,u-1)\) uses the direct circuit of \Cref{thm:hahn-special-implementation}. Its bounds of \(\widetilde O(B_0^3)\) gates and \(O(B_0^2)\) ancilla qubits absorb the cost of \(R_L\) and \(D_L\).
\end{proof}

For fixed rational offsets $u,v>\tfrac12$, the effective parameters $(v-1,u-1)$ are rational and lie in a fixed compact rectangle in $(-\tfrac12,\infty)^2$ containing $(\tfrac12,\tfrac12)$. The adjoint of Sethi and Bao's Hahn circuit~\cite[Theorem~1]{sethibao} therefore implements the middle factor in \Cref{eq:hahn-second-regime} for these offsets.

For integers \(a,b<-L\), set \((\alpha,\beta)=(-b-L-1,-a-L-1)\). Both parameters are nonnegative, so \Cref{thm:hahn-integer} gives the middle factor in \Cref{eq:hahn-second-regime} with cutoff \(D=2L+\alpha+\beta\). The synthesis circuit for \(U_{\rm H}^{(-)}(a,b;L)\) applies the degree reflection \(R_L\), the integer Hahn circuit at \((\alpha,\beta)\), and then the node phase \(D_L\ket{x}=(-1)^x\ket{x}\).

%% file: direct_qkt_algorithm.tex
We implement the QKT by combining Guan and Katiyar's reduction to the quantum Hermite transform (QHT)~\cite[Algorithm~1]{guan} with the QHT of Guan, Katiyar, and Luo~\cite[Theorem~3]{guan2026efficientquantumhermitetransform}.

\begin{theorem}[Quantum Kravchuk transform]
\label{thm:imported-qkt}
Let \(K\ge1\), \(D=K+1\), and \(0<\eta<1/10\). There is a unitary circuit \(\bar M_{K,\eta}\) such that for every input state \(\ket c\in\mathbb C^D\),
\[
 \left\|\bar M_{K,\eta}(\ket c\ket0_{\rm work})
 -(M_K\ket c)\ket0_{\rm work}\right\|_2\le\eta .
\]
Here \(\ket0_{\rm work}\) initializes the workspace. With \(B_D=\log(D+2)+\log(1/\eta)\), the circuit uses
\[
 \widetilde O(B_D^3)\ \text{gates}\qquad\text{and}\qquad
 O(B_D^2)\ \text{workspace qubits}.
\]
For \(K=0\), the transform is the identity.
\end{theorem}
The proof is in \Cref{sec:qkt-proof}.

%% file: jacobi_verified.tex
\subsection{The beta--binomial Hahn--Jacobi connection}\label{sec:jacobi-algebra}
We relate the Jacobi transform on the equispaced grid in \Cref{eq:jacobi-shifted-grid} to the Hahn transform through beta averages of normalized Jacobi polynomials. The matrix of weighted averages has scaled Hahn columns, and we bound the deviation of their scaling factors from one.

Fix $a,b>-1$ and an integer $L\ge0$, and set $s=a+b$. Draw $Y$ from the beta distribution $D_{a+1,b+1}$ in \Cref{def:beta-distribution}. Given $Y=t$, draw $X\sim\operatorname{Bin}(L,t)$, where $\operatorname{Bin}(L,t)$ denotes the distribution of the number of successes in $L$ independent trials, each with success probability $t$. The two-category case of Griffiths and Span\`o's Dirichlet--multinomial formula~\cite[Eq.~(2.7)]{griffithsspano} gives the beta--binomial marginal probabilities
\begin{equation}\label{eq:jacobi-beta-binomial}
 q_j=\Pr(X=j)=\binom Lj
 \frac{\operatorname{Beta}(j+a+1,L-j+b+1)}
      {\operatorname{Beta}(a+1,b+1)},\qquad 0\le j\le L.
\end{equation}
For $L\ge1$, substituting the gamma representation in \Cref{eq:beta-function} into \Cref{eq:jacobi-beta-binomial} and using $(z)_k=\Gamma(z+k)/\Gamma(z)$ gives
\[
 q_j=\binom Lj\frac{(a+1)_j(b+1)_{L-j}}{(a+b+2)_L}
    =\frac{L!}{(a+b+2)_L}\,w_{\rm H}(j),
\]
where $w_{\rm H}$ is the Hahn weight in \Cref{eq:hahn-target-definitions}. Since $\sum_{j=0}^L q_j=1$ and $h_0=\sum_{j=0}^L w_{\rm H}(j)$ by $Q_0=1$, we have $q_j=w_{\rm H}(j)/h_0$. For $0\le n\le L$, set
\[
 \widehat Q_n(x)=\sqrt{\frac{h_0}{h_n}}\,Q_n(x;a,b,L).
\]
Hahn orthogonality gives orthonormality under the weights $q_j$, and $Q_n(0;a,b,L)=1$ gives $\widehat Q_n(0)>0$. The transform entries in \Cref{eq:hahn-target-definitions} then satisfy
\[
 \sqrt{q_j}\,\widehat Q_n(j)
 =\sqrt{\frac{w_{\rm H}(j)}{h_n}}\,Q_n(j;a,b,L)
 =\bigl(U_{\rm H}(a,b;L)\bigr)_{j,n}.
\]
For $L=0$, set $\widehat Q_0=1$.

Recall that the shifted Jacobi polynomial $p_n$ in \Cref{eq:jacobi-normalized-polynomial} has unit norm under $w_{\rm J}$ and satisfies $p_n(0)>0$. For $0\le n,j\le L$, define its beta average by
\begin{equation}\label{eq:jacobi-beta-average}
 A_n(j)=\int_0^1 p_n(t)\,D_{j+a+1,L-j+b+1}(dt).
\end{equation}
The next lemma follows from Griffiths and Span\`o's posterior averaging and squared-norm formulas~\cite[Eqs.~(3.1)--(3.2)]{griffithsspano2013} with the parameter and normalization substitutions given in Appendix~\ref{app:jacobi-beta-average-proof}.

\begin{lemma}[Multiplier for the Jacobi beta average]\label{lem:jacobi-channel}
Let $a,b>-1$, let $L\ge0$ be an integer, and set $s=a+b$. For $0\le n,j\le L$, the beta average $A_n(j)$ from \Cref{eq:jacobi-beta-average} satisfies
\[
 A_n(j)=\sigma_n\widehat Q_n(j),\qquad
 \sigma_n^2=\frac{n!\binom Ln}{(L+s+2)_n},\qquad \sigma_n>0.
\]
\end{lemma}
The proof, including the positivity of $\sigma_n$ and the cases $n=0$ and $L=0$, is in Appendix~\ref{app:jacobi-beta-average-proof}.

Makur and Zheng's Jacobi--Hahn singular-vector relation~\cite[Theorem~2]{makurzheng} gives an exact factorization with scaled Hahn columns. Their theorem bounds the nonconstant singular values by $0<\sigma_n\le 1$, which by itself gives only a unit upper bound on the error from dropping the scaling. To use the Hahn transform directly, we need a uniform bound on $1-\sigma_n$ that tends to zero as $L$ grows at a fixed degree cutoff. \Cref{lem:jacobi-channel} gives the exact coefficients in our transform normalization. The next corollary uses these coefficients to obtain the required bound.

\begin{corollary}[Finite-matrix factorization and uniform degree bound]
\label{cor:jacobi-channel-matrix}
Let $a,b>-1$, $L\ge1$, and $1\le N\le L+1$, and set $s=a+b$. Define the degree-label padding $P_{L,N}:\mathbb C^N\to\mathbb C^{L+1}$ by $P_{L,N}\ket n=\ket n$ for $0\le n<N$. Define the matrix $K_{L,N}:\mathbb C^N\to\mathbb C^{L+1}$ by
\[
 (K_{L,N})_{j,n}=\sqrt{q_j}\,A_n(j),
 \qquad 0\le j\le L,\quad 0\le n<N.
\]
With $D_{\sigma,N}=\diag(\sigma_0,\ldots,\sigma_{N-1})$, we have
\begin{equation}\label{eq:jacobi-channel-matrix}
 K_{L,N}=U_{\rm H}(a,b;L)P_{L,N}D_{\sigma,N}
\end{equation}
and
\begin{equation}\label{eq:jacobi-channel-uniform}
 \|U_{\rm H}(a,b;L)P_{L,N}-K_{L,N}\|
 =\max_{0\le n<N}(1-\sigma_n)
 \le\frac{(N-1)(N+s)}{L}.
\end{equation}
\end{corollary}
\begin{proof}
By \Cref{lem:jacobi-channel} and the Hahn normalization above, $(K_{L,N})_{j,n}=\sigma_n(U_{\rm H})_{j,n}$. Thus $K_{L,N}=U_{\rm H}P_{L,N}D_{\sigma,N}$. Since $U_{\rm H}P_{L,N}$ is an isometry, the error from dropping $D_{\sigma,N}$ is $\|I_N-D_{\sigma,N}\|$.

For $1\le n<N$, the multiplier formula gives
\[
 \sigma_n^2
 =\prod_{k=0}^{n-1}\frac{L-k}{L+s+2+k}
 =\prod_{k=0}^{n-1}\left(1-\frac{s+2+2k}{L+s+2+k}\right).
\]
Each factor lies in $(0,1]$ because $s>-2$ and $k<L$. Applying $1-\prod_k(1-u_k)\le\sum_k u_k$ for $u_k\in[0,1]$ gives
\[
 0\le 1-\sigma_n
 \le 1-\sigma_n^2
 \le \sum_{k=0}^{n-1}\frac{s+2+2k}{L+s+2+k}
 \le \frac{n(n+s+1)}{L}.
\]
The last step uses $L+s+2+k\ge L$ and $\sum_{k=0}^{n-1}(s+2+2k)=n(n+s+1)$. The bound also holds for $n=0$, since $\sigma_0=1$. The diagonal norm is $\max_{0\le n<N}(1-\sigma_n)$. Its upper bound increases with the integer $n$ and is largest at $n=N-1$, giving $(N-1)(N+s)/L$.
\end{proof}

The scaling bound in \Cref{cor:jacobi-channel-matrix} is used in the approximation proof in \Cref{sec:jacobi-implementation}.

\subsection{Hahn approximation on equispaced grids}
\label{sec:jacobi-implementation}

Let $a,b>-1$, $N\ge1$, and $0<\epsilon<1/10$. Take $A\ge\max\{\tfrac12,a,b\}$ and $0<\delta\le\min\{\tfrac12,1+a,1+b\}$. Put $T=N+2A+4$ and $S=T^2/\delta$. Choose a power of two $M=L+1$ with $\sqrt M\ge2^{16}S/\epsilon$ and use the nodes of \Cref{eq:jacobi-shifted-grid}. The beta-average matrix $K_{L,N}$ in \Cref{cor:jacobi-channel-matrix} has entries $\sqrt{q_j}\,A_n(j)$. The Jacobi target in \Cref{eq:paper0-target} has entries $\sqrt{w_{\rm J}(t_j)/d}\,p_n(t_j)$. With grid spacing $1/d$, define the diagonal matrix $D$ by
\begin{equation}\label{eq:jacobi-diagonal-correction}
 D_{jj}=\sqrt{\frac{w_{\rm J}(t_j)}{d q_j}},
 \qquad 0\le j<M.
\end{equation}
Then $(DK_{L,N})_{j,n}=\sqrt{w_{\rm J}(t_j)/d}\,A_n(j)$. The two matrices $U_{\rm J}$ and $DK_{L,N}$ now use the same weights, so their difference is determined by the error in approximating $p_n(t_j)$ by $A_n(j)$.

\begin{lemma}[Bounds for the diagonal correction]
\label{lem:jacobi-diagonal-average}
For the grid and diagonal matrix $D$ above, the target $U_{\rm J}$ and the beta-average matrix $K_{L,N}$ satisfy
\[
 \|D\|<1.57,\qquad
 \|U_{\rm J}-D K_{L,N}\|\le\frac{20S}{\sqrt M}.
\]
\end{lemma}
The proof is in \Cref{app:jacobi-shifted-approximation}.

\begin{proposition}[Jacobi approximation by a diagonally corrected Hahn transform]
\label{prop:jacobi-shifted-grid}
On the grid chosen above, the diagonally corrected padded Hahn map satisfies
\[
 \|U_{\rm J}-D U_{\rm H}P_{L,N}\|\le\frac{24S}{\sqrt M}.
\]
\end{proposition}

\begin{proof}
Use \Cref{lem:jacobi-diagonal-average} and the multiplier bound in \Cref{cor:jacobi-channel-matrix} to obtain
\[
\begin{aligned}
 \|U_{\rm J}-D U_{\rm H}P_{L,N}\|
 \le \|U_{\rm J}-D K_{L,N}\|
       +\|D\|\,\|K_{L,N}-U_{\rm H}P_{L,N}\|
 \le \frac{20S}{\sqrt M}+\frac{2 T^2}{L}
 \le \frac{24S}{\sqrt M}.
\end{aligned}
\]
Here $T^2/L$ bounds the multiplier error and $1/L\le 2/\sqrt M$.
\end{proof}

\begin{lemma}[Sampling on the grid with endpoint offsets]\label{lem:jacobi-shifted-sampling}
On the grid chosen above, set $u=S/\sqrt M$. There is an isometry $J_M:\mathbb C^M\to L^2([0,1],dt)$ with
\[
 \|J_M U_{\rm J}-F_N\|\le e^{192u}-1<\epsilon/256,
 \qquad
 \|U_{\rm J}^\dagger U_{\rm J}-I_N\|<\epsilon/64.
\]
\end{lemma}
The proof is in \Cref{app:jacobi-shifted-approximation}.

\subsection{Quantum Jacobi transform algorithm and guarantees}
\label{sec:jacobi-algorithm}

Use the certified power-of-two bounds $A\ge\max\{\tfrac12,a,b\}$ and $0<\delta\le\min\{\tfrac12,1+a,1+b\}$ from \Cref{sec:hahn-transport-implementation}, and round $\epsilon$ down to a power of two as there. Write
\begin{equation}\label{eq:jacobi-shifted-complexity}
 B_{\rm J}=\left\lceil\log_2\frac{(N+2)(A+4)}{\delta\epsilon}\right\rceil.
\end{equation}
Set $\theta=\epsilon/256$. With $A,\delta,\epsilon$ fixed, take the least power of two $M$ meeting the grid cutoff in \Cref{sec:jacobi-implementation}. Use this $M$ to set
\begin{equation}\label{eq:jacobi-shifted-input-precision}
 \Lambda=24\lceil\log_2(M+1)\rceil,\qquad
 \xi=2^{-20}\epsilon M^{-10},\qquad
 \rho=\min\left\{\frac{\theta\delta}{16\Lambda},\,\xi\right\}.
\end{equation}
Supply binary fixed-point approximations to $a,b$ with absolute error at most $\rho$ each and clip them to $[-1+\delta,A]$. Use $\lceil\log_2(1/\rho)\rceil+1$ fractional bits and enough integer bits for $[-1,A+1]$.

Let $J_{\rm in}$ pad the degree input and initialize the ancillas to zero, and let $J_{\rm out}$ embed the $M$ sample labels with zero ancillas. Define
\[
 R_{\rm in}=I-2J_{\rm in}J_{\rm in}^\dagger,\qquad
 R_{\rm out}=I-2J_{\rm out}J_{\rm out}^\dagger.
\]

\begin{lemma}[Ideal corrected Hahn block]\label{lem:jacobi-ideal-corrected-block}
Let $B_{\rm ideal}$ apply the exact Hahn transform followed by a flag rotation controlled by the output label $j$, with flag-zero amplitude $D_{jj}/2$ for $D$ in \Cref{eq:jacobi-diagonal-correction}. Then
\[
 J_{\rm out}^\dagger B_{\rm ideal}J_{\rm in}
 =\tfrac12 D U_{\rm H}P_{L,N}.
\]
\end{lemma}
\begin{proof}
Padding and exact Hahn synthesis give the vector $U_{\rm H}P_{L,N}\ket c$. Projecting onto the zero-ancilla output selects flag zero, multiplying entry $j$ by $D_{jj}/2$.
\end{proof}

\begin{lemma}[Computing the offsets and implementing the flag rotation]
\label{lem:jacobi-flag-rotation}
Supply fixed-point approximations to $a,b$ at the precision in \Cref{eq:jacobi-shifted-input-precision}. Replace each approximation by the nearest point in $[-1+\delta,A]$ and write $a',b'$ for the resulting parameters. Then the offsets $s_M(a'+1)$ and $s_M(b'+1)$ can be computed to absolute error at most $\xi$ in $\operatorname{poly}(B_{\rm J})$ classical bit operations.

With these offsets, there is a circuit $\bar V_D$ for the controlled flag rotation $V_D$ in \Cref{lem:jacobi-ideal-corrected-block} such that for every input state $\ket v\in\mathbb C^M$,
\[
 \left\|\bar V_D(\ket v\ket0_{\rm flag}\ket0_{\rm ar})
   -\bigl(V_D(\ket v\ket0_{\rm flag})\bigr)\ket0_{\rm ar}\right\|_2
 \le\theta ,
\]
where $\ket0_{\rm ar}$ initializes the arithmetic ancillas. The circuit uncomputes its arithmetic and uses $O(B_{\rm J}^3)$ gates and $O(B_{\rm J}^2)$ ancilla qubits.
\end{lemma}
The proof is in \Cref{app:jacobi-shifted-arithmetic}.

Let \(\bar U_{\rm H}\) be the Hahn circuit at size \(L=M-1\) and tolerance \(\theta\). For nonnegative integers \(a,b\) supplied in binary, this circuit loads \(L,a,b\) into zero-initialized registers, calls \Cref{alg:hahn-integer} with cutoff \(2L+a+b\), and reverses the loading bit flips. For other inputs, use \Cref{alg:hahn}. With the flag rotation of \Cref{lem:jacobi-flag-rotation}, define
\[
 B=\bar V_D(\bar U_{\rm H}\otimes I_{\rm flag}).
\]

\begin{algorithm}[H]
\caption{Quantum Jacobi transform on an equispaced grid}\label{alg:jacobi}
\small
\algrenewcommand{\algorithmicrequire}{\textbf{Input:}}
\begin{algorithmic}[1]
\Require \(N\ge1\), \(a,b>-1\), certified power-of-two bounds \(A,\delta\),
power-of-two tolerance \(0<\epsilon<1/10\), and
\(\ket c=\sum_{n=0}^{N-1}c_n\ket n\) with zero-initialized ancilla qubits.
\State Choose the least power of two \(M=L+1\) with
\(\sqrt M\ge 2^{16}(N+2A+4)^2/(\delta\epsilon)\).
Supply \(a,b\) to the precision in \Cref{eq:jacobi-shifted-input-precision}.
Replace each approximation by the nearest point in \([-1+\delta,A]\).
Compute the offsets to error \(\xi\) by \Cref{lem:jacobi-flag-rotation}.
\State Pad the input to \(P_{L,N}\ket c\) on the \(M\) data labels.
\State Apply \(B\) to the padded input with zero ancillas.
The ideal zero-ancilla component is
\(\tfrac12 D U_{\rm H}P_{L,N}\ket c\) by \Cref{lem:jacobi-ideal-corrected-block}.
\State Apply \(R_{\rm out}\), \(B^\dagger\), \(R_{\rm in}\), and \(-B\) in that
order to complete one round of oblivious amplitude amplification.
Return the data register with node labels \(t_j\) in \Cref{eq:jacobi-shifted-grid}.
\end{algorithmic}
\end{algorithm}

\begin{theorem}[Quantum Jacobi transform on an equispaced grid]
\label{thm:jacobi-complete}
Let $a,b>-1$, $N\ge1$, and $0<\epsilon<1/10$. \Cref{alg:jacobi} selects a grid and implements a circuit $\bar U_{\rm J}$ such that, for every input state $\ket c\in\mathbb C^N$,
\[
 \left\|\bar U_{\rm J}(\ket c\otimes\ket0_W)
 -\frac{U_{\rm J}\ket c}{\|U_{\rm J}\ket c\|_2}\otimes\ket0_W
 \right\|_2\le\epsilon,
\]
where $U_{\rm J}$ is the target in \Cref{eq:paper0-target} on the selected grid and $\ket0_W$ is the all-zero ancilla state. The circuit includes the input padding and uses $\widetilde O(B_{\rm J}^5)$ gates and $\widetilde O(B_{\rm J}^2)$ ancilla qubits, where $B_{\rm J}=\left\lceil\log_2\frac{(N+2)(A+4)}{\delta\epsilon}\right\rceil$. The constants hidden in both bounds are independent of $N,a,b,A,\delta,\epsilon$. When \(a,b\in\{-\tfrac12,\tfrac12\}\) are specified exactly, the circuit uses \(\widetilde O(B_{\rm J}^3)\) gates and \(O(B_{\rm J}^2)\) ancilla qubits. When $a,b$ are supplied as nonnegative integers in binary, the circuit uses $\widetilde O(B_{\rm J}^3\log(1/\epsilon))$ gates and $\widetilde O(B_{\rm J}^2)$ ancilla qubits.
\end{theorem}

\begin{proof}
Let $B$ be the circuit applied in Step~3 and set $A_0=2J_{\rm out}^\dagger B J_{\rm in}$. By \Cref{lem:jacobi-ideal-corrected-block}, its ideal counterpart is $D U_{\rm H}P_{L,N}$. The integer Hahn call has joint-state error at most $\theta$ by \Cref{thm:hahn-integer}. Its ideal output preserves the labels $L,a,b$, so reversing the load returns these registers to zero in the ideal output. This reversal preserves the error by unitarity. The other Hahn calls have error at most $\theta$ by \Cref{thm:main}. Applying the implemented flag rotation preserves the Hahn output error. On the ideal Hahn output with clean ancillas, the rotation adds at most $\theta$ by \Cref{lem:jacobi-flag-rotation}. Projecting onto the zero-ancilla output cannot increase the total error. Thus $\|A_0-D U_{\rm H}P_{L,N}\|\le4\theta$. By \Cref{prop:jacobi-shifted-grid},
\[
 \|A_0-U_{\rm J}\|\le4\theta+24S/\sqrt M\le\epsilon/32.
\]
The sampling estimate in \Cref{lem:jacobi-shifted-sampling} also gives $\|U_{\rm J}^\dagger U_{\rm J}-I_N\|\le\epsilon/64$. In particular $\|A_0\|+\|U_{\rm J}\|<3$, so $\|I_N-A_0^\dagger A_0\|\le7\epsilon/64$.

Steps~3 and~4 together perform one round of oblivious amplitude amplification at normalization two \cite[Eq.~(B16)]{lowwiebe}. Expanding its two reflections on initialized inputs gives
\[
 -B R_{\rm in}B^\dagger R_{\rm out}B J_{\rm in}
 =J_{\rm out}A_0+B J_{\rm in}(I_N-A_0^\dagger A_0).
\]
The inverse here reverses the implemented $B$. The identity bounds the error on the data and ancilla qubits together by
\begin{equation}\label{eq:jacobi-amplified-output-error}
 \left\|\bar U_{\rm J}(\ket c\otimes\ket0_W)
   -(U_{\rm J}\ket c)\otimes\ket0_W\right\|_2
 \le \|A_0-U_{\rm J}\|+\|I_N-A_0^\dagger A_0\|
 \le 9\epsilon/64 .
\end{equation} 
Since $J_M$ and $F_N$ are isometries, \Cref{lem:jacobi-shifted-sampling} and the reverse triangle inequality give
\[
 \bigl|1-\|U_{\rm J}\ket c\|_2\bigr|
 \le \|(J_M U_{\rm J}-F_N)\ket c\|_{L^2}
 \le \epsilon/256 .
\]
This is the additional error from normalizing the target, so the total error is at most $\epsilon$.

The cutoff gives $M=O(S^2/\epsilon^2)$, so $\log_2 M=O(B_{\rm J})$. At tolerance $\theta$, the bit bound in \Cref{thm:main} is $\log_2((L+2)(A+2)/(\delta\theta))=O(B_{\rm J})$. Since $M\ge N$ and $\theta\le\epsilon$, the $O(B_{\rm J})$-bit Jacobi parameter words also fit within this Hahn input bit bound. There are two forward calls to $B$ and one inverse call. Padding, layout, and the two reflections cost $O(\log M+|W|)$ gates with reusable scratch. The flag rotation costs $O(B_{\rm J}^3)$ gates and $O(B_{\rm J}^2)$ ancilla qubits by \Cref{lem:jacobi-flag-rotation}. These costs fit the general Hahn bounds. For exactly specified \(a,b\in\{-\tfrac12,\tfrac12\}\), we can take \(A=\delta=\tfrac12\), and \Cref{alg:hahn} uses the direct circuit of \Cref{thm:hahn-special-implementation}. Its bit bound \(\log(L+2)+\log(1/\theta)\) is \(O(B_{\rm J})\), so the Hahn calls, flag rotations, and reflections together use \(\widetilde O(B_{\rm J}^3)\) gates and \(O(B_{\rm J}^2)\) ancilla qubits.

For nonnegative integer parameters supplied in binary, the spin cutoff is $2L+a+b$. Since $a+b\le2A$, $\log_2 M=O(B_{\rm J})$, and $\theta=\epsilon/256$, the bit bound of \Cref{thm:hahn-integer} is
\[
 \log_2\!\left(\frac{2L+a+b+2}{\theta}\right)=O(B_{\rm J}).
\]
Loading and clearing $L,a,b$ costs $O(\log_2(2L+a+b+2))$ gates and ancilla qubits. The two forward calls and one inverse call use the same workspace registers. The integer Hahn bounds together with the costs of the rotations and reflections give $\widetilde O(B_{\rm J}^3\log(1/\epsilon))$ gates and $\widetilde O(B_{\rm J}^2)$ ancilla qubits.
\end{proof}

We use Guo, Shen, and Wang's generalized Jacobi functions~\cite[Eqs.~(2.4)--(2.6)]{guoshenwang} to extend our Jacobi transform on equispaced nodes to all real parameters. For example, at indices $(-k,-\ell)$ with integers $k,\ell\ge1$, their polynomial of degree $m+k+\ell$ is $(1-x)^k(1+x)^\ell P_m^{(k,\ell)}(x)$. For general real indices the family can include nonpolynomial functions.

Let $a,b\in\mathbb R$. For each $c\in\{a,b\}$ define the endpoint exponent $\widehat c$ and the effective Jacobi parameter $c_*$ by
\begin{equation}\label{eq:jacobi-generalized-parameters}
 \widehat c=
 \begin{cases}
  0, & c>-1,\\
  -c, & c\le-1,
 \end{cases}
 \qquad
 c_*=c+2\widehat c,
 \qquad
 n_0=\lfloor\widehat a\rfloor+\lfloor\widehat b\rfloor .
\end{equation}
Write $\omega_{\alpha,\beta}(x)=(1-x)^\alpha(1+x)^\beta$ on $(-1,1)$. For $m\ge0$, the generalized Jacobi function of index $n_0+m$ is
\[
 J_{n_0+m}^{(a,b),{\rm gen}}(x)
 =\omega_{\widehat a,\widehat b}(x)P_m^{(a_*,b_*)}(x).
\]

The corresponding normalized function on $0<t<1$ is
\begin{equation}\label{eq:jacobi-generalized-normalized-function}
 \psi_{n_0+m}^{(a,b),{\rm gen}}(t)
 =\frac{\sqrt{2\omega_{a,b}(1-2t)}\,J_{n_0+m}^{(a,b),{\rm gen}}(1-2t)}
        {\|\sqrt{\omega_{a,b}}\,J_{n_0+m}^{(a,b),{\rm gen}}\|_{L^2((-1,1),dx)}}.
\end{equation}
The denominator is finite and positive because $\omega_{a,b}\omega_{\widehat a,\widehat b}^2=\omega_{a_*,b_*}$ and $a_*,b_*>-1$. For $M\ge N\ge1$, use the nodes $t_j^*$ and the quantity $d_*$ in \Cref{eq:jacobi-shifted-grid} at the effective parameters $(a_*,b_*)$. Define the synthesis matrix by
\[
 \bigl(U_{\rm J}^{\rm gen}(a,b;M,N)\bigr)_{j,m}
 =\frac{\psi_{n_0+m}^{(a,b),{\rm gen}}(t_j^*)}{\sqrt{d_*}},
 \qquad 0\le j<M,\quad 0\le m<N.
\]

\begin{corollary}[Generalized Jacobi transform on an equispaced grid]
\label{cor:jacobi-generalized-midpoints}
Let $a,b\in\mathbb R$ and $M\ge N\ge1$. Then
\begin{equation}\label{eq:jacobi-generalized-midpoints}
 U_{\rm J}^{\rm gen}(a,b;M,N)=U_{\rm J}(a_*,b_*;M,N).
\end{equation} 

Given certified bounds for the effective parameters \((a_*,b_*)\) and binary fixed-point approximations with absolute error at most \(\rho\) per parameter, with \(\rho\) as in \Cref{eq:jacobi-shifted-input-precision}, \Cref{alg:jacobi} selects a grid of size \(M\) and implements a circuit \(\bar U_{\rm J}\) at tolerance \(0<\epsilon<1/10\). For every input state \(\ket c\in\mathbb C^N\),
\[
 \left\|\bar U_{\rm J}(\ket c\otimes\ket0_W)
 -\frac{U_{\rm J}^{\rm gen}\ket c}
        {\|U_{\rm J}^{\rm gen}\ket c\|_2}\otimes\ket0_W\right\|_2
 \le\epsilon ,
\]
where \(U_{\rm J}^{\rm gen}=U_{\rm J}^{\rm gen}(a,b;M,N)\) and \(\ket0_W\) is the all-zero ancilla state. Write \(B_{\rm J}\) as in \Cref{eq:jacobi-shifted-complexity} at the effective parameters. The algorithm uses \(\widetilde O(B_{\rm J}^5)\) gates and \(\widetilde O(B_{\rm J}^2)\) ancilla qubits. When the effective parameters \(a_*,b_*\in\{-\tfrac12,\tfrac12\}\) are specified exactly, it uses \(\widetilde O(B_{\rm J}^3)\) gates and \(O(B_{\rm J}^2)\) ancilla qubits. When \(a_*,b_*\) are supplied as nonnegative integers in binary, the circuit uses \(\widetilde O(B_{\rm J}^3\log(1/\epsilon))\) gates and \(\widetilde O(B_{\rm J}^2)\) ancilla qubits.

If the input register stores the index \(n=n_0+m\), supply the integer \(n_0\) as a classical input. The circuit subtracts \(n_0\) reversibly to map \(\ket n\) to \(\ket m\) before padding. This step uses \(O(\log(N+n_0+1))\) additional gates and ancilla qubits.
\end{corollary}
\begin{proof}
In the shifted coordinate $t=(1-x)/2$, put $\rho_{a,b}(t)=t^a(1-t)^b$ and $q(t)=t^{\widehat a}(1-t)^{\widehat b}$. Since $c_*=c+2\widehat c>-1$ for $c=a,b$, we have
\[
 \rho_{a,b}(t)q(t)^2=\rho_{a_*,b_*}(t),\qquad 0<t<1 .
\]
Let $Z_*=\operatorname{Beta}(a_*+1,b_*+1)$ and $w_*(t)=\rho_{a_*,b_*}(t)/Z_*$. Write $p_m^*$ for the polynomial in \Cref{eq:jacobi-normalized-polynomial} at $(a_*,b_*)$. Under $x=1-2t$, the endpoint factor in $J_{n_0+m}^{(a,b),{\rm gen}}$ becomes $2^{\widehat a+\widehat b}q(t)$. Thus $g_{n_0+m}(t)=q(t)p_m^*(t)/\sqrt{Z_*}$ is a positive constant multiple of the shifted generalized function. It has the required normalization under the unnormalized weight $\rho_{a,b}$, since
\[
 \int_0^1 g_{n_0+m}(t)g_{n_0+r}(t)\rho_{a,b}(t)\,dt
 =\int_0^1 p_m^*(t)p_r^*(t)w_*(t)\,dt=\delta_{m,r}.
\]
This is the shifted form of the generalized orthogonality relation~\cite[Eq.~(2.9)]{guoshenwang}. By $x=1-2t$ and the normalization of $g_{n_0+m}$, the function in \Cref{eq:jacobi-generalized-normalized-function} satisfies
\[
 \psi_{n_0+m}^{(a,b),{\rm gen}}(t)
 =\sqrt{\rho_{a,b}(t)}\,g_{n_0+m}(t)
 =\sqrt{w_*(t)}\,p_m^*(t).
\]
For \(0\le j<M\) and \(0\le m<N\), the corresponding matrix entries satisfy
\[
 \begin{aligned}
 \bigl(U_{\rm J}^{\rm gen}(a,b;M,N)\bigr)_{j,m}
 =\frac{\psi_{n_0+m}^{(a,b),{\rm gen}}(t_j^*)}{\sqrt{d_*}}
 =\sqrt{\frac{w_*(t_j^*)}{d_*}}\,p_m^*(t_j^*)
 =\bigl(U_{\rm J}(a_*,b_*;M,N)\bigr)_{j,m},
 \end{aligned}
\]
where the last equality uses \Cref{eq:paper0-target} at \((a_*,b_*)\). The matrix identity gives the circuit error and complexity bounds by \Cref{thm:jacobi-complete} at \((a_*,b_*)\), including the integer branch. The optional degree relabeling uses $O(B_{\rm J})$ gates and ancilla qubits because $n_0\le2A$, where $A$ bounds the effective parameters. For $(a,b)=(-k,-\ell)$ with integers $k,\ell\ge1$, we have $(a_*,b_*)=(k,\ell)$ and $n_0=k+\ell$, so the integer branch applies.
\end{proof}

For integer indices \(a,b\) with at least one negative, the adjoint of the Jacobi circuit of Prakash et al.~\cite[Theorem~7.2]{prakashsu2} also gives generalized Jacobi synthesis in their polar encoding. The reduction above gives effective parameters \((|a|,|b|)\) and associates the generalized index \(n_0+m\) with input label \(m\), where \(n_0=\max\{0,-a\}+\max\{0,-b\}\). Their degree cutoff \(D\) requires \(2m+|a|+|b|\le D\).

For \(a,b>-1\), recall the standard continuum Jacobi synthesis map \(F_N:\mathbb C^N\to L^2([0,1],dt)\) in the shifted coordinate \(t\). For \(\ket c=\sum_{n=0}^{N-1}c_n\ket n\), it is given by
\[
 (F_N\ket c)(t)
 =\sum_{n=0}^{N-1}c_n\psi_n(t)
 =\sqrt{w_{\rm J}(t)}\sum_{n=0}^{N-1}c_n p_n(t),
\]
where \(\psi_n\) is the normalized Jacobi function in \Cref{eq:jacobi-normalized-function}.
\begin{corollary}[Continuum Jacobi synthesis]\label{cor:jacobi-continuum} 
Under the hypotheses of \Cref{thm:jacobi-complete}, let \(J_M\) be the weighted-cell isometry of \Cref{lem:jacobi-shifted-sampling} for the grid selected by \Cref{alg:jacobi}. For every input state \(\ket c\in\mathbb C^N\), the circuit of \Cref{alg:jacobi} satisfies
\[
 \left\|(J_M\otimes I_W)\bar U_{\rm J}(\ket c\otimes\ket0_W)
 -(F_N\ket c)\otimes\ket0_W\right\|\le\epsilon ,
\]
where the norm is that of \(L^2([0,1],dt)\otimes\mathcal H_W\) and \(\mathcal H_W\) is the ancilla space.
\end{corollary}
\begin{proof}
Applying \(J_M\otimes I_W\) preserves the circuit error of at most \(9\epsilon/64\) in \Cref{eq:jacobi-amplified-output-error}. By \Cref{lem:jacobi-shifted-sampling}, the embedded target differs from \((F_N\ket c)\otimes\ket0_W\) by at most \(\epsilon/256\). The triangle inequality gives \(9\epsilon/64+\epsilon/256\le\epsilon\).
\end{proof}

%% file: corollaries.tex
\section{Applications and Special Cases}\label{sec:corollaries}
We first apply \Cref{cor:hahn-second-regime} to the hypergeometric distribution. The finite duality is an exact inverse relation, and fast-forwarding conjugates a diagonal phase by Hahn transforms. The Jacobi specializations use the equispaced grid in \Cref{eq:jacobi-shifted-grid}. Finally, we combine a padded Hahn transform with a Fourier transform to synthesize spherical harmonics on an equal-area grid.

Suppose a population contains $A_1$ marked and $A_2$ unmarked objects. Choose an $L$-element subset uniformly and let $X$ be its number of marked objects. The possible counts range from $\max(0,L-A_2)$ to $\min(L,A_1)$. Thus when $A_1,A_2\ge L$, the support is the full Hahn node set $\{0,\ldots,L\}$.

\begin{corollary}[Hahn transform for the hypergeometric distribution]
\label{cor:hahn-hypergeometric}
Let $A_1,A_2,L$ be integers with $1\le L\le\min(A_1,A_2)$, and let $p_x=\binom{A_1}{x}\binom{A_2}{L-x}/\binom{A_1+A_2}{L}$. The normalized Hahn transform for these probabilities is
\[
 U_{\rm H}^{(-)}(-A_1-1,-A_2-1;L)
 =D_L\,U_{\rm H}(A_2-L,A_1-L;L)\,R_L .
\]
Its degree-zero column is $\sum_{x=0}^L\sqrt{p_x}\ket x$. For \(0<\epsilon<1/10\), its circuit has the joint-state error guarantee of \Cref{cor:hahn-second-regime} and uses \(\widetilde O(B_{\rm hyp}^3\log(1/\epsilon))\) gates and \(\widetilde O(B_{\rm hyp}^2)\) ancilla qubits, where \(B_{\rm hyp}=\log_2((A_1+A_2+2)/\epsilon)\).
\end{corollary}
\begin{proof}
Use $(\ell_1,\ell_2,N)=(A_1,A_2,L)$ in the hypergeometric weight and Hahn polynomials of Iliev and Xu~\cite[Sec.~2.2, Eqs.~(2.6) and (2.9)]{ilievxuhypergeometric}. This gives the Hahn parameters $a=-A_1-1$ and $b=-A_2-1$. Since $(-A)_k/k!=(-1)^k\binom Ak$ for $0\le k\le A$, the positive weight in \Cref{cor:hahn-second-regime} is
\[
 \widehat w_{\rm H}(x)
 =(-1)^L\frac{(-A_1)_x(-A_2)_{L-x}}{x!(L-x)!}
 =\binom{A_1}{x}\binom{A_2}{L-x}.
\]
Vandermonde's identity gives $\sum_x\widehat w_{\rm H}(x)= \binom{A_1+A_2}{L}$. Dividing by this sum gives $p_x$ and rescales every squared polynomial norm by the same factor, so the normalized transform entries are unchanged. Since $Q_0=1$, the degree-zero entries are $\sqrt{p_x}$. Applying \Cref{cor:hahn-second-regime} with \((u,v)=(A_1-L+1,A_2-L+1)\) gives the factorization. The effective parameters are nonnegative integers, so \Cref{thm:hahn-integer} applies with \(D=A_1+A_2\). The exact degree reversal and node phase cost \(O(\log(L+2))\) additional gates and ancilla qubits.
\end{proof}

For example, when $A_1=A_2=L$, the degree-zero state is
\[
 D_L U_{\rm H}(0,0;L)\ket L
 =\frac{1}{\sqrt{\binom{2L}{L}}}\sum_{x=0}^L\binom Lx\ket x .
\]
Measuring this state gives the intersection size of a fixed $L$-element set with a uniformly random $L$-element subset of a $2L$-element population. The same hypergeometric Hahn polynomials form an eigenbasis for the two-color Bernoulli--Laplace models of Khare and Zhou~\cite[Theorem~4.19]{kharezhou}.

\begin{corollary}[Quantum dual Hahn transform]\label{cor:dual-hahn}
Let $L\ge1$, and suppose either $a,b>-1$ or $a,b<-L$. The output label $n$ represents the quadratic node $\lambda_n=n(n+a+b+1)$, for $0\le n\le L$. Define the dual node weights and squared polynomial norms by
\[
 (\widetilde w(\lambda_n),\widetilde h_x)=
 \begin{cases}
   (1/h_n,\,1/w_{\rm H}(x)), & a,b>-1,\\
   (1/\widehat h_n,\,1/\widehat w_{\rm H}(x)), & a,b<-L,
 \end{cases}
 \qquad 0\le n,x\le L,
\]
using \Cref{eq:hahn-target-definitions,cor:hahn-second-regime}. Let $R_x(\lambda;a,b,L)$ be the degree-$x$ dual Hahn polynomial. The matrix with entries
\[
 \sqrt{\frac{\widetilde w(\lambda_n)}{\widetilde h_x}}\,
 R_x(\lambda_n;a,b,L)
\]
in row $n$ and column $x$ is the transpose of the corresponding Hahn transform. For $a=-L-u$ and $b=-L-v$ with $u,v>0$,
\[
 U_{\rm dH}^{(-)}(a,b;L)
 =\bigl(U_{\rm H}^{(-)}(a,b;L)\bigr)^{\mathsf T}
 =R_L\,U_{\rm dH}(v-1,u-1;L)\,D_L .
\]
For $0<\epsilon<1/10$, taking the adjoint of the Hahn circuit gives the same joint-state error bound, gate count, and workspace as \Cref{thm:main} in the first regime and \Cref{cor:hahn-second-regime} in the second. For $L=0$ the transform is $[1]$.
\end{corollary}
\begin{proof}
The node spacing is $\lambda_{n+1}-\lambda_n=2n+a+b+2$ for $0\le n<L$. It is positive when $a,b>-1$ and at most $2L+a+b<0$ when $a,b<-L$. Thus the labels $0,\ldots,L$ index distinct nodes in increasing and decreasing order, respectively.

Write $U$ for the Hahn transform in either regime. By Hahn--dual Hahn duality, $Q_n(x;a,b,L)=R_x(\lambda_n;a,b,L)$~\cite[Eq.~18.21.1]{dlmf}. Substituting the weights and norms above in the normalized Hahn entries gives $U_{x,n}=\sqrt{\widetilde w(\lambda_n)/\widetilde h_x}\, R_x(\lambda_n;a,b,L)$. Row orthogonality of $U$ therefore gives
\[
 \sum_{n=0}^L \widetilde w(\lambda_n)
 R_x(\lambda_n;a,b,L)R_y(\lambda_n;a,b,L)
 =\delta_{x,y}\,\widetilde h_x .
\]
This verifies the dual orthogonality and identifies the normalized dual transform with $U^{\mathsf T}$. Transposing the factorization in \Cref{cor:hahn-second-regime} gives the stated order of the factors because the degree reversal $R_L$ and the parity phase $D_L$ are self-adjoint.

Let $\bar U$ be the compiled Hahn circuit and $\ket\psi$ a unit logical node-register state. Set $\ket\phi=U^\dagger\ket\psi$. By unitarity of $\bar U$ and the forward error guarantee,
\[
 \bigl\|\bar U^\dagger(\ket\psi\otimes\ket0_W)
               -\ket\phi\otimes\ket0_W\bigr\|_2
 =\bigl\|\ket\psi\otimes\ket0_W
               -\bar U(\ket\phi\otimes\ket0_W)\bigr\|_2
 \le\epsilon .
\]
\end{proof}

Hahn polynomials also occur in eigenvectors of exactly solvable spin chains~\cite{stoilova}.

\paragraph{Hahn spectral operator.} Let \(H_{\rm H}=H_{\rm H}(a,b;L)\) be the Hahn spectral operator, which is a real symmetric tridiagonal operator with entries
\begin{equation}\label{eq:hahn-operator}
\begin{gathered}
 (H_{\rm H})_{x,x}=B(x)+D(x),\qquad
 (H_{\rm H})_{x,x+1}=-\sqrt{B(x)D(x+1)},\\
 B(x)=(x+a+1)(L-x),\qquad D(x)=x(L-x+b+1),
\end{gathered}
\end{equation}
where the diagonal formula applies for \(0\le x\le L\), the upper off-diagonal formula for \(0\le x<L\), and the lower off-diagonal entries follow by symmetry. The Hahn difference equation
and Hahn orthogonality~\cite{dlmf}
give the following spectral relation in our normalization. It supplies the diagonal phases for fast-forwarding \(H_{\rm H}\).
\begin{lemma}[Hahn spectral relation]\label{lem:hahn-spectral}
For \(a,b>-1\), \(L\ge0\), and \(0\le n\le L\),
\[
 H_{\rm H}U_{\rm H}(a,b;L)\ket{n}
 =n(n+a+b+1)U_{\rm H}(a,b;L)\ket{n} .
\]
\end{lemma}
\begin{proof}
For fixed \(a,b\) and \(L\ge1\), write \(Q_n(x)=Q_n(x;a,b,L)\) for the degree-\(n\) Hahn polynomial. Recall that, for \(0\le x\le L\),
\[
 \begin{aligned}
 \phi_n^{\rm H}(x)&=\sqrt{\frac{w_{\rm H}(x)}{h_n}}\,Q_n(x)
 =\bra{x}U_{\rm H}(a,b;L)\ket{n},
 \quad \hbox{with}\quad
 w_{\rm H}(x)&=\frac{(a+1)_x(b+1)_{L-x}}{x!(L-x)!}.
 \end{aligned}
\]
The Hahn difference equation~\cite[Eq.18.22.10]{dlmf}, expressed using \(B(x)\) and \(D(x)\) from \Cref{eq:hahn-operator}, is
\[
 (B(x)+D(x))Q_n(x)-B(x)Q_n(x+1)-D(x)Q_n(x-1)
 =n(n+a+b+1)Q_n(x).
\]
This holds for \(0\le x\le L\). Also, the term with \(Q_n(-1)\) is absent because \(D(0)=0\), and the term with \(Q_n(L+1)\) is absent because \(B(L)=0\). From the weights, for \(0\le x<L\) we have
\[
 \frac{w_{\rm H}(x+1)}{w_{\rm H}(x)}
 =\frac{(x+a+1)(L-x)}{(x+1)(L-x+b)}
 =\frac{B(x)}{D(x+1)}.
\]
Thus the coefficients of the neighboring normalized values satisfy
\[
 \begin{aligned}
 B(x)\sqrt{\frac{w_{\rm H}(x)}{w_{\rm H}(x+1)}}
 &=\sqrt{B(x)D(x+1)} &&(0\le x<L),\\
 D(x)\sqrt{\frac{w_{\rm H}(x)}{w_{\rm H}(x-1)}}
 &=\sqrt{B(x-1)D(x)} &&(1\le x\le L).
 \end{aligned}
\]
Multiplying the difference equation by \(\sqrt{w_{\rm H}(x)/h_n}\) and using these identities gives, for \(0\le x\le L\),
\[
 \begin{aligned}
 (B(x)+D(x))\phi_n^{\rm H}(x)
 &-\sqrt{B(x)D(x+1)}\,\phi_n^{\rm H}(x+1)\\
 &-\sqrt{B(x-1)D(x)}\,\phi_n^{\rm H}(x-1)
 =n(n+a+b+1)\phi_n^{\rm H}(x).
 \end{aligned}
\]
The \(\phi_n^{\rm H}(x+1)\) term is omitted at \(x=L\), and the \(\phi_n^{\rm H}(x-1)\) term is omitted at \(x=0\). The left-hand side is the \(x\)th entry of \(H_{\rm H}U_{\rm H}(a,b;L)\ket{n}\), proving the claim. For \(L=0\), both sides of the claimed identity are zero.
\end{proof}

\begin{corollary}[Fast-forwarding the finite Hahn operator]
\label{cor:hahn-fast-forward}
Let \(a,b>-1\), \(L\ge0\), \(0<\epsilon<1/10\), and \(t\in\mathbb R\). Let \(H_{\rm H}\) be the finite Hahn operator in \Cref{eq:hahn-operator}. For \(L\ge1\), supply the classical inputs to \Cref{alg:hahn} and a binary approximation to \(t\). Two Hahn circuits and a reversible diagonal phase circuit give a unitary circuit \(\bar V_t\) such that for every input state \(\ket\psi\in\mathbb C^{L+1}\),
\[
 \bigl\|\bar V_t(\ket\psi\ket0_W)
       -(e^{-itH_{\rm H}}\ket\psi)\ket0_W\bigr\|_2\le\epsilon ,
\]
where \(\ket0_W\) initializes the workspace. The phase arithmetic has cost polynomial in
\[
 B_{\rm ph}=\log_2\!\left(
 \frac{(1+|t|)(L+2)(L+|a|+|b|+2)}{\epsilon}\right)
\]
and the supplied parameter precision. For the phase calculation, \(O(B_{\rm ph})\) fractional bits suffice for each of \(a,b,t\).
\end{corollary}
\begin{proof}
For $L=0$, the operator $H_{\rm H}$ is zero and the identity circuit implements the evolution exactly. For $L\ge1$, the Hahn transform $U_{\rm H}=U_{\rm H}(a,b;L)$ diagonalizes $H_{\rm H}$ by Lemma~\ref{lem:hahn-spectral}, so
\[
 e^{-itH_{\rm H}}
 =U_{\rm H}\,\diag(e^{-itn(n+a+b+1)})\,U_{\rm H}^{\dagger}.
\]
Let \(a',b',t'\) be the binary approximations to \(a,b,t\). For the phase calculation, choose their precision so that
\[
 |a'-a|+|b'-b|\le\frac{\epsilon}{12(1+|t|)(L+1)},\qquad
 |t'-t|\le\frac{\epsilon}{12(L+1)(L+|a|+|b|+2)}.
\]
Taking \(\lceil B_{\rm ph}\rceil+5\) fractional bits suffices for these two inequalities. Write \(\lambda_n=n(n+a+b+1)\) and \(\lambda_n'=n(n+a'+b'+1)\). The input precision gives \(|t'|\le1+|t|\). Since \(|\lambda_n|\le L(L+|a|+|b|+1)\), for every \(0\le n\le L\) we have
\[
 |t'\lambda_n'-t\lambda_n|
 \le |t'-t|\,|\lambda_n|+|t'|n\bigl(|a'-a|+|b'-b|\bigr)
 \le\epsilon/6.
\]
Thus the diagonal phases for the supplied parameters differ from the target phases by at most \(\epsilon/6\).

Apply the inverse Hahn circuit. Reversibly compute a \(p\)-bit approximation modulo one to \(t'\lambda_n'/(2\pi)\), and write it as \(r_n=\sum_{j=1}^p b_j2^{-j}\). Apply \(\operatorname{diag}(1,e^{-2\pi i2^{-j}})\) to bit \(b_j\), so that the combined phase on degree \(n\) is \(e^{-2\pi i r_n}\). Uncompute the angle and apply the forward Hahn circuit. Choose \(p\) and the arithmetic precision so that the angle computation contributes at most \(\epsilon/6\) to the phase error. The phase gates cost \(O(p)\). Since \(|t'\lambda_n'|=O((1+|t|)(L+2)(L+|a|+|b|+2))\), \(O(B_{\rm ph})\) bits of precision for \(1/(2\pi)\) suffice. The reversible arithmetic has polynomial cost in \(B_{\rm ph}\) and the supplied bit lengths.

The two phase errors give at most \(\epsilon/3\) for the diagonal step. Use \Cref{cor:dual-hahn,thm:main} for the inverse and forward Hahn calls at error at most \(\epsilon/3\) each. The three ideal stages preserve the zero workspace, so the triangle inequality gives the stated bound.
\end{proof}

\begin{corollary}[Gegenbauer and Chebyshev specializations]
On the equispaced grid in \Cref{eq:jacobi-shifted-grid}, the circuit of \Cref{thm:jacobi-complete} implements normalized synthesis for the following families at the indicated parameters.
\[
\begin{array}{c|c}
\textbf{family} & \boldsymbol{(a,b)}\\ \hline
\text{Legendre} & (0,0)\\
\text{Gegenbauer} & (\lambda-\tfrac12,\lambda-\tfrac12),
\quad\lambda>-\tfrac12,\ \lambda\ne0\\
\text{Chebyshev first kind } T_n & (-\tfrac12,-\tfrac12)\\
\text{Chebyshev second kind } U_n & (\tfrac12,\tfrac12)\\
\text{Chebyshev third kind } V_n & (-\tfrac12,\tfrac12)\\
\text{Chebyshev fourth kind } W_n & (\tfrac12,-\tfrac12)
\end{array}
\]
All functions are normalized with the specified positive weight. The convention $p_n(0)>0$ fixes the Jacobi column signs. For conventional Gegenbauer polynomials when $-\tfrac12<\lambda<0$, the nonconstant polynomial columns require an additional minus sign; this is one efficiently computable degree-dependent phase. When this conventional phase is requested, the input must also specify the sign of $\lambda$.

For Gegenbauer synthesis, the circuit uses \(\widetilde O(B_{\rm J}^5)\) gates and \(\widetilde O(B_{\rm J}^2)\) ancilla qubits, with \(B_{\rm J}\) from \Cref{eq:jacobi-shifted-complexity} evaluated at
\[
 A=\max\{\tfrac12,\lambda-\tfrac12\},
 \qquad
 \delta=\min\{\tfrac12,\lambda+\tfrac12\}.
\]
For each of the four Chebyshev kinds, with the parameter pair specified exactly, \Cref{thm:jacobi-complete} gives \(\widetilde O(B_N^3)\) gates and \(O(B_N^2)\) ancilla qubits, where \(B_N=\log_2((N+2)/\epsilon)\).
\end{corollary}
\begin{proof}
These are the classical Jacobi specializations~\cite[Eqs.~18.7.1 and~18.7.3--18.7.6]{dlmf}. For each Chebyshev kind, the polynomial is a positive multiple of the corresponding Jacobi polynomial, so normalization preserves the column signs. At these parameter pairs we can take \(A=\delta=\tfrac12\), giving \(B_{\rm J}=\Theta(B_N)\). For Gegenbauer,
\[
C_n^\lambda(x)=\frac{(2\lambda)_n}{(\lambda+1/2)_n}
P_n^{(\lambda-1/2,\lambda-1/2)}(x).
\]
The denominator is positive; the numerator is positive for $\lambda>0$ and is negative for all $n\ge1$ when $-1/2<\lambda<0$. Normalization removes the absolute scale and leaves exactly the stated sign. Testing whether the degree label is nonzero, applying the phase, and uncomputing the test uses $O(\log(N+2))$ gates and temporary qubits. Substituting $a=b=\lambda-\tfrac12$ into \Cref{thm:jacobi-complete} gives the stated bound. Power-of-two certificates within a factor of two of the displayed $A$ and $\delta$ give the same asymptotic bound. The limiting $\lambda=0$ family is represented separately by Chebyshev first kind.
\end{proof}

On the standard Chebyshev cosine nodes, suitable weighted Chebyshev transforms are discrete cosine transforms, for which polylogarithmic quantum circuits are known~\cite{dct}. On the equispaced grid in \Cref{eq:jacobi-shifted-grid}, let \(r=r_M(\tfrac12)\). The left and right offsets for the first through fourth kinds are \((r,r)\), \((\tfrac12,\tfrac12)\), \((r,\tfrac12)\), and \((\tfrac12,r)\), respectively. The second pair gives the ordinary midpoint grid in \(t\).

\begin{corollary}[An explicit Legendre grid]\label{cor:legendre-grid}
Let $N\ge1$ and $0<\epsilon<1/10$. Choose the least power of two $M\ge4N^2/\sqrt{\epsilon}$ and set $L=M-1$. Let $V=U_{\rm J}(0,0;M,N)$ be the Legendre midpoint matrix in \Cref{eq:paper0-target}. Padding the degree input and applying the integer Hahn circuit of \Cref{thm:hahn-integer} at size $L$ and tolerance $\epsilon/2$ gives a circuit $\bar U_{\rm J}$ such that for every input state $\ket c\in\mathbb C^N$,
\[
 \left\|\bar U_{\rm J}(\ket c\otimes\ket0_W)
 -\frac{V\ket c}{\|V\ket c\|_2}\otimes\ket0_W\right\|_2\le\epsilon ,
\]
where $\ket0_W$ initializes the ancilla qubits. The grid has $M=O(N^2/\sqrt{\epsilon})$ points. The circuit uses $\widetilde O(B_N^3\log(1/\epsilon))$ gates and $\widetilde O(B_N^2)$ ancilla qubits, where $B_N=\log_2((N+2)/\epsilon)$.
\end{corollary}
\begin{proof}
The Legendre polynomial is \(P_n=P_n^{(0,0)}\)~\cite[Eq.~18.7.9]{dlmf}. Write $t_j=(j+\tfrac12)/M$, $p_n(t)=\sqrt{2n+1}P_n(1-2t)$, and $A=U_{\rm H}(0,0;L)P_{L,N}$. Since $w_{\rm J}=1$ and $d=M$, $V_{j,n}=p_n(t_j)/\sqrt M$ by \Cref{eq:paper0-target}. We first bound $\|A-V\|$ for $M\ge4N^2$.

\emph{Triangular relation.} The Hahn weights in \Cref{eq:hahn-target-definitions} are one at $a=b=0$. Since $j=Mt_j-\tfrac12$, the first $n+1$ columns of each matrix span the evaluations on the $M$ midpoints of all polynomials of degree at most $n$. Thus $V=AR$ with $R$ upper triangular. Its diagonal entries are ratios of leading coefficients. The $k=n$ term of \Cref{eq:hahn-polynomial} gives the Hahn leading sign $(-1)^n$, which agrees with the leading sign of $p_n$. Hence the diagonal of $R$ is positive. With $G=V^\dagger V$, the orthonormality of $A$ gives $G=R^\dagger R$.

\emph{Midpoint Gram bound.} For $q_{mn}=p_m p_n$, we have $G_{mn}=M^{-1}\sum_{j=0}^{M-1}q_{mn}(t_j)$ and $\int_0^1q_{mn}(t)\,dt=\delta_{mn}$. The midpoint Euler--Maclaurin formula gives
\[
 G_{mn}-\delta_{mn}
 =\sum_{k=1}^{N-1}\frac{B_{2k}(1/2)}{(2k)!M^{2k}}
    \left[q_{mn}^{(2k-1)}(1)-q_{mn}^{(2k-1)}(0)\right].
\]
Indeed, the geometric sum of $e^{z t_j}/M$ is $\frac{e^z-1}{z}\frac{(z/M)e^{z/(2M)}}{e^{z/M}-1}$. Expanding the even second factor by the Bernoulli generating function and comparing powers of $z$ gives the identity for polynomials \cite[Eq.~24.2.3]{dlmf}. The terms with $k\ge N$ vanish because $\deg q_{mn}\le2N-2$.

The Legendre supremum bound~\cite[Eq.~18.14.1]{dlmf} gives $\|q_{mn}\|_\infty\le\sqrt{(2m+1)(2n+1)}$. Iterating Markov's inequality on $[0,1]$~\cite{markovbook} multiplies this bound by at most $(8N^2)^s$ for the $s$th derivative. The Bernoulli Fourier expansion~\cite[Eq.~24.8.1]{dlmf} gives $|B_{2k}(1/2)|/(2k)!\le4/(2\pi)^{2k}$. The matrix with entries $\sqrt{(2m+1)(2n+1)}$ has Frobenius norm $\sum_{n=0}^{N-1}(2n+1)=N^2$. Taking Frobenius norms in the midpoint expansion and bounding both endpoints therefore gives
\[
 \|G-I_N\|_F
 \le\sum_{k\ge1}\left(\frac{4N^2}{\pi M}\right)^{2k}
 \le\frac{16}{\pi^2-1}\frac{N^4}{M^2}
 <\frac{2N^4}{M^2}.
\]

\emph{Transform and circuit error.} Since $M\ge4N^2$, the Gram estimate places the eigenvalues of $G$ in $[1/2,3/2]$. For each diagonal entry $r$ of $R$, use $r-1\ge\log r$, and note that $\log\det G=2\sum_r\log r$. This gives
\[
 \|R-I_N\|_F^2
 =\operatorname{tr}G-2\operatorname{tr}R+N
 \le\operatorname{tr}G-\log\det G-N
 \le\|G-I_N\|_F^2 .
\]
The last inequality applies $x-1-\log x\le(x-1)^2$ to the eigenvalues $x$ of $G$. For $x\ge1/2$, the difference between the right and left sides has derivative $(x-1)(2x-1)/x$ and attains its minimum zero at $x=1$. Since $A$ is an isometry, we obtain
\[
 \|A-V\|=\|I_N-R\|\le\|G-I_N\|_F\le 2N^4/M^2 .
\]
For $N=1$ the two constant columns coincide.

At the selected $M$, the last bound is at most $\epsilon/8$. For every input state $\ket c$, the reverse triangle inequality gives $\bigl|1-\|V\ket c\|_2\bigr|\le\epsilon/8$, using $\|A\ket c\|_2=1$. Thus $V\ket c$ is nonzero and normalization changes it by at most $\epsilon/8$.

To implement $A$, pad the input and load $\ket{L,0,0}$ into zero-initialized registers. Apply the integer Hahn circuit of \Cref{thm:hahn-integer} at tolerance $\epsilon/2$, then reverse the loading. The ideal map preserves the fixed labels, so reversing the loading clears the label registers on the ideal output and preserves the $\epsilon/2$ joint-state error. Loading and clearing the labels take $O(\log M)$ gates and ancilla qubits. Adding the circuit error to the approximation and normalization errors gives total error at most $3\epsilon/4$. Finally $M<8N^2/\sqrt{\epsilon}$, so with $D=2L$ the bit bound of \Cref{thm:hahn-integer} at tolerance $\epsilon/2$ is $O(B_N)$.
\end{proof}

Aguirre and Sanz~\cite[Corollary~5]{aguirresanz2026legendre} prepare a weighted Legendre state for a specified degree \(m\) on an equispaced grid of \(2^q\) points that includes both endpoints. For \(2^q\ge8(m+1)^{3/2}+1\), their circuit uses \(O(q(m+1)^{3/2})\) gates and \(O(q)\) ancilla qubits. \Cref{cor:legendre-grid} gives coherent Legendre synthesis for arbitrary superpositions of degrees below \(N\) on an equispaced midpoint grid. It achieves error at most \(\epsilon\) using \(\widetilde O(B_N^3\log(1/\epsilon))\) gates and \(\widetilde O(B_N^2)\) ancilla qubits, where \(B_N=\log_2((N+2)/\epsilon)\).

\paragraph{Spherical harmonic synthesis on an equal-area grid.} Harrow et al.~\cite[Secs.~1.1 and~5.6]{harrowspherical} give a quantum spherical harmonic transform on a weighted equiangular grid. Prakash et al.~\cite[Algorithm~7 and Theorem~7.13]{prakashsu2} give a transform on spheres of arbitrary dimension using the polar encoding of samples. On the two-dimensional sphere, we use the padded Hahn construction of \Cref{sec:jacobi} to approximate the samples directly. We first bound the error on one grid for all orders up to the bandlimit.

Let \(B\ge0\) be an integer. For \(0\le j<M\) and \(0\le k<K\), set
\[
 t_j=\frac{j+1/2}{M},\qquad
 \cos\theta_j=1-2t_j,\qquad \varphi_k=\frac{2\pi k}{K}.
\]
The points are equispaced in \(\cos\theta\) and \(\varphi\). Since \(t=(1-\cos\theta)/2\) gives \(d\Omega=2\,dt\,d\varphi\), each cell has area \(4\pi/(MK)\). Define the sampling matrix by
\begin{equation}\label{eq:spherical-midpoint-target}
 S_{B,M,K}\ket{\ell,m}
 =\sqrt{\frac{4\pi}{MK}}\sum_{j=0}^{M-1}\sum_{k=0}^{K-1}
 Y_{\ell,m}(\theta_j,\varphi_k)\ket{j,k},
 \qquad |m|\le\ell\le B .
\end{equation}

Write \(r=|m|\) and let \(\psi_n^{(r,r)}\) denote the function in \Cref{eq:jacobi-normalized-function} at \(a=b=r\). The associated Legendre formula~\cite[Eq.~18.11.1]{dlmf} and the spherical harmonic convention in~\cite[Eqs.~(18)--(20)]{harrowspherical} give
\begin{equation}\label{eq:spherical-jacobi}
 Y_{\ell,m}(\theta,\varphi)
 =\frac{(-1)^{\max(m,0)}}{\sqrt{4\pi}}\,
 \psi_{\ell-r}^{(r,r)}(t)e^{im\varphi}.
\end{equation}
Indeed, the latitude factor is proportional to \([t(1-t)]^{r/2}P_{\ell-r}^{(r,r)}(1-2t)\). The sign is \((-1)^r\) for \(m\ge0\) and \(1\) for \(m<0\). The factor \(1/\sqrt{4\pi}\) follows from \(d\Omega=2\,dt\,d\varphi\) and the unit norm of \(\psi_{\ell-r}^{(r,r)}\) in \(L^2([0,1],dt)\).

\begin{lemma}[A common midpoint grid for all orders]
\label{lem:spherical-midpoint}
Let \(0\le r\le B\) be an integer, \(N=B-r+1\), and \(M=L+1\ge B+1\). Then
\[
 \bigl\|U_{\rm H}(r,r;L)P_{L,N}-U_{\rm J}(r,r;M,N)\bigr\|
 \le (2+\sqrt3)\sqrt{\frac{B(B+1)}{M}} .
\]
\end{lemma}
\begin{proof}
For \(B=0\), we have \(r=0\) and \(N=1\). Both matrices have a single column with entries \(1/\sqrt M\), so the error is zero. For \(B\ge1\), fix a unit vector \(\ket c=\sum_{n<N}c_n\ket n\) and write \(f(t)=\sum_{n<N}c_n\psi_n^{(r,r)}(t)\) and \(h(t)=t(1-t)\). We compare the Hahn output and the midpoint values with \(f\) under the same binomial sampling rule.

\emph{Variation of the latitude function.} Substituting \(x=1-2t\), degree \(n+r\), and order \(r\) into the associated Legendre equation~\cite[Eq.~14.2.2]{dlmf} gives, for \(\psi=\psi_n^{(r,r)}\),
\[
 -(h\psi')'+\frac{r^2}{4h}\psi=(n+r)(n+r+1)\psi .
\]
Multiply by \(c_n\), sum over \(n\), and integrate against \(\overline f\). The boundary term \(h\overline f f'\) vanishes at both endpoints since \(f\) is a polynomial times \(h^{r/2}\). Integration by parts and orthonormality give
\[
 \int_0^1\left(h(t)|f'(t)|^2+\frac{r^2|f(t)|^2}{4h(t)}\right)dt
 =\sum_{n<N}(n+r)(n+r+1)|c_n|^2\le B(B+1).
\]

\emph{Midpoint error.} Take \(T\) uniform on \([0,1]\), draw \(J\mid T=t\sim\operatorname{Bin}(L,t)\), and set \(Z=t_J\). The beta integral gives \(\Pr(J=j)=1/M\) and \(T\mid J=j\sim D_{j+1,M-j}\). Using \(\mathbb E[J\mid T]=LT\) and \(\mathbb E[T\mid J]=(J+1)/(M+1)\), we get
\[
 \mathbb E[T-Z\mid T]=\frac{T-1/2}{M},\qquad
 \mathbb E[Z-T\mid Z]=\frac{Z-1/2}{M+1}.
\]
The fundamental theorem of calculus and Cauchy--Schwarz bound \(|f(T)-f(Z)|^2\) by \(|T-Z|\) times the integral of \(|f'|^2\) between \(T\) and \(Z\). Taking expectations and interchanging the nonnegative integrals gives
\[
 \mathbb E|f(T)-f(Z)|^2
 \le\int_0^1 |f'(s)|^2
 \mathbb E\!\left[(T-Z)
  \bigl(\mathbf 1_{\{T>s\}}-\mathbf 1_{\{Z>s\}}\bigr)\right]ds .
\]
For \(q=\Pr(Z\le s)\), the two conditional means evaluate the expectation in the integrand as
\[
 \frac1M\int_s^1(t-1/2)\,dt+
 \frac1{M(M+1)}\sum_{j=Mq}^{M-1}(t_j-1/2)
 =\frac{h(s)}{2M}+\frac{h(q)}{2(M+1)}
 \le\frac{3h(s)}{2M}.
\]
Indeed, \(q\) is a nearest multiple of \(1/M\) to \(s\). If \(q>s\), then \(q\le2s\), and if \(q<s\), then \(1-q\le2(1-s)\). Hence \(h(q)\le2h(s)\), and \(\mathbb E|f(T)-f(Z)|^2\le 3B(B+1)/(2M)\).

\emph{Hahn approximation.} Write \(\mathbb E_j\) for expectation conditional on \(J=j\). Let \(w=w_{\rm J}\) at \(a=b=r\) and put
\[
 v_j(t)=\frac{\sqrt{w(t)}}{\sqrt{\mathbb E_j w(T)}},
 \qquad u_j=\sqrt M\,\bra j U_{\rm H}(r,r;L)P_{L,N}\ket c .
\]
The density of \(T\mid J=j\) is \(M\binom Lj t^j(1-t)^{L-j}\). Multiplying it by \(w(t)\) gives total mass \(Mq_j\), where \(q_j\) is the beta--binomial weight in \Cref{eq:jacobi-beta-binomial} at \(a=b=r\). The normalized density is that of \(D_{j+r+1,L-j+r+1}\). Thus \Cref{eq:jacobi-beta-average} gives
\[
 \mathbb E_j[v_j(T)f(T)]
 =\sqrt{Mq_j}\sum_{n<N}c_n A_n(j)
 =\sqrt M\,\bra j K_{L,N}\ket c .
\]
Since \(\mathbb E_j v_j(T)^2=1\) and \(U_{\rm H}P_{L,N}\) is an isometry, both \(u_Jv_J(T)\) and \(f(T)\) have mean square one. Averaging over \(J\) and using \Cref{cor:jacobi-channel-matrix} gives
\[
 \mathbb E[\overline{u_J}v_J(T)f(T)]
 =\bra c P_{L,N}^\dagger U_{\rm H}^\dagger K_{L,N}\ket c
 =\sum_{n<N}\sigma_n|c_n|^2 .
\]
By \Cref{lem:jacobi-channel}, \(\sigma_n^2=\prod_{i=0}^{n-1}\frac{M-1-i}{M+2r+1+i}\). Applying \(1-\prod_i(1-x_i)\le\sum_i x_i\) for \(0\le x_i\le1\) gives
\[
 1-\sigma_n\le 1-\sigma_n^2
 \le\sum_{i=0}^{n-1}\frac{2r+2+2i}{M+2r+1+i}
 \le\frac{n(n+2r+1)}M\le\frac{B(B+1)}M .
\]
It follows that \(\mathbb E|u_Jv_J(T)-f(T)|^2\le 2B(B+1)/M\).

Finally, for \(\tau_j=\mathbb E_j v_j(T)\in[0,1]\) and \(z=f(t_j)\),
\[
 \mathbb E_j|u_jv_j(T)-z|^2
 =\tau_j|u_j-z|^2+(1-\tau_j)(|u_j|^2+|z|^2)
 \ge\tfrac12|u_j-z|^2 .
\]
Averaging over \(j\) and applying the triangle inequality in \(L^2\) gives
\[
 \bigl\|(U_{\rm H}P_{L,N}-U_{\rm J})\ket c\bigr\|_2
 =\bigl(\mathbb E|u_J-f(Z)|^2\bigr)^{1/2}
 \le\sqrt2\left(\sqrt{\frac{2B(B+1)}M}
             +\sqrt{\frac{3B(B+1)}{2M}}\right).
\]
This proves the bound for every input state.
\end{proof}

The azimuthal order \(m\) specifies the integer Hahn parameters \(a=b=|m|\). The circuit of \Cref{thm:hahn-integer} acts on these parameters in superposition, using one common spin cutoff.

\begin{theorem}[Quantum spherical harmonic transform on an equal-area grid]
\label{thm:spherical-midpoint}
Let \(B\ge0\) be an integer and \(0<\epsilon<1/10\). For \(B=0\), set \(M=K=1\). For \(B\ge1\), take \(M\) and \(K\) to be the smallest powers of two satisfying \(M\ge256B(B+1)/\epsilon^2\) and \(K\ge2B+1\), respectively. There is a quantum circuit \(\bar S\) such that, for every input state \(\ket c=\sum_{\ell=0}^B\sum_{m=-\ell}^{\ell}c_{\ell m}\ket{\ell,m}\),
\[
 \left\|\bar S(\ket c\otimes\ket0_W)
 -\frac{S_{B,M,K}\ket c}{\|S_{B,M,K}\ket c\|_2}
       \otimes\ket0_W\right\|_2\le\epsilon ,
\]
where \(S_{B,M,K}\) is defined in \Cref{eq:spherical-midpoint-target} and \(\ket0_W\) initializes the ancilla qubits. With \(B_{\rm sph}=\log_2((B+2)/\epsilon)\), the circuit uses \(\widetilde O(B_{\rm sph}^3\log(1/\epsilon))\) gates and \(\widetilde O(B_{\rm sph}^2)\) ancilla qubits.
\end{theorem}
\begin{proof}
For \(B=0\), the grid has \(M=K=1\). Since \(Y_{0,0}=1/\sqrt{4\pi}\), \Cref{eq:spherical-midpoint-target} gives \(S_{0,1,1}\ket{0,0}=\ket{0,0}\). The identity circuit implements this map exactly.

For \(B\ge1\), set \(L=M-1\). Reversibly replace \(\ell\) by \(n=\ell-|m|\), pad the degree register to \(M\) labels, and apply the phase \((-1)^{\max(m,0)}\). Compute \(s=m\bmod K\) into a \(K\)-label register. Since \(K>2B\), the signed order is \(s\) for \(s\le B\) and \(s-K\) otherwise on the admissible labels. Use this inverse relabeling to clear the signed-order register. Load the fixed label \(L\) and two copies of \(r=\min(s,K-s)=|m|\) into the parameter registers. Apply the circuit of \Cref{thm:hahn-integer} with cutoff \(D=2L+2B\) and error \(\epsilon/2\). The ideal Hahn transform preserves these labels and acts as \(U_{\rm H}(r,r;L)\) on the degree register. Reverse the loading of \(L\) and both copies of \(r\) using the retained \(s\). Apply the Fourier transform to the residue register
\[
 \ket s\longmapsto
 \frac1{\sqrt K}\sum_{k=0}^{K-1}e^{im\varphi_k}\ket k .
\]

Let \(V\) denote this construction with the exact Hahn transform. Writing \(N=B-r+1\) and \(F_K\) for the above Fourier transform, \Cref{eq:spherical-jacobi} gives
\[
 S_{B,M,K}\ket{\ell,m}
 =(-1)^{\max(m,0)}
 \bigl(U_{\rm J}(r,r;M,N)\ket n\bigr)\otimes F_K\ket{m\bmod K}.
\]
The circuit for \(V\) replaces \(U_{\rm J}\) by \(U_{\rm H}P_{L,N}\). Since \(K>2B\), distinct orders have orthogonal Fourier states. Thus the operator norm of the error is the maximum over the orders, and \Cref{lem:spherical-midpoint} gives
\[
 \|V-S_{B,M,K}\|
 \le (2+\sqrt3)\sqrt{B(B+1)/M}\le\epsilon/4 .
\]
The joint-state guarantee of \Cref{thm:hahn-integer} holds on superpositions of the parameter and degree labels. It extends with the order register retained because the error bound is an operator norm on the initialized input space. Uncomputing the parameters and applying the Fourier transform preserve the \(\epsilon/2\) bound relative to \(V\). The error relative to the unnormalized samples is therefore at most \(3\epsilon/4\). Since \(V\) is an isometry, \(\bigl|\|S_{B,M,K}\ket c\|_2-1\bigr|\le\epsilon/4\). Thus the sample vector is nonzero, and normalizing it changes the vector by at most \(\epsilon/4\), giving the stated bound.

Since \(D=2L+2B\) and \(\log(MK)=O(B_{\rm sph})\), the bit bound \(\log_2((D+2)/(\epsilon/2))\) in \Cref{thm:hahn-integer} is \(O(B_{\rm sph})\). The reversible arithmetic and the Fourier transform add \(O(\log^2(MK))\) gates and \(O(\log(MK))\) ancilla qubits. The stated bounds follow.
\end{proof}

\paragraph{Discrete-series Clebsch--Gordan transforms for arbitrary positive indices.} Koelink and Van der Jeugt express the positive discrete-series coupling coefficients in terms of Hahn polynomials~\cite[formula following Eq.~(3.8)]{koelinkvanderjeugt}. This gives a circuit at a fixed excitation using the Hahn transform.

\begin{corollary}[Discrete-series Clebsch--Gordan transforms for arbitrary positive indices]\label{cor:su11-general}
Let \(L\ge0\) be a fixed integer, \(k_1,k_2>0\) be classical parameters, and \(0<\epsilon<1/10\). Put \(a=2k_1-1\) and \(b=2k_2-1\). In the bases of \Cref{lem:su11-excitation-blocks},
\[
 C_{1,1;L}^{\dagger}(k_1,k_2)=U_{\rm H}(a,b;L).
\]
For \(L\ge1\), supply the certified Hahn parameter bounds at \(a,b\) and approximate each \(k_i\) to absolute error at most \(\rho/2\), where \(\rho\) is the Hahn input precision in \Cref{eq:hahn-algorithm-resources}. Then \Cref{alg:hahn} implements \(\bar U_{\rm H}\) such that for every input state \(\ket\psi\in\mathbb C^{L+1}\),
\[
 \left\|\bar U_{\rm H}(\ket\psi\ket0_W)
       -(C_{1,1;L}^\dagger(k_1,k_2)\ket\psi)\ket0_W\right\|_2
 \le\epsilon .
\]
With
\[
 B_{1,1}=\log_2\!\left(
 \frac{(L+2)(1+k_1+k_2)}{\epsilon\min\{1,k_1,k_2\}}
 \right),
\]
the circuit uses \(\widetilde O(B_{1,1}^5)\) gates and \(\widetilde O(B_{1,1}^2)\) ancilla qubits with absolute implied constants. The same circuit and bounds apply to two negative discrete-series factors with the inherited phases of \Cref{cor:su11-negative-clebsch-gordan}. For \(L=0\), both transforms are the identity on the single label.
\end{corollary}
\begin{proof}
For \(L\ge1\), the shifted Casimir in \Cref{lem:su11-shifted-casimir} and the Hahn operator in \Cref{eq:hahn-operator} have identical entries. By \Cref{lem:su11-shifted-casimir,lem:hahn-spectral}, column \(n\) of each transform is an eigenvector with eigenvalue \(n(n+a+b+1)\). These eigenvalues are simple since the consecutive gaps are \(2n+a+b+2=2(n+k_1+k_2)>0\). The normalized Hahn column has positive coefficient at \(x=0\) because \(Q_n(0;a,b,L)=1\). The discrete-series coefficient at \(x=0\) stays positive because only raises on the second factor contribute there from the positive \(x=0\) coefficient of the lowest-weight vector. The normalized columns therefore coincide, proving the identity. For \(L=0\), it follows from the positive phase convention on the only coupled vector.

An approximation \(k_i'\) at error \(\rho/2\) gives the corresponding Hahn parameter \(2k_i'-1\) at error at most \(\rho\). Apply \Cref{thm:main} with these approximations. The certified values of \(A,\delta\) from \Cref{eq:hahn-transport-parameters} satisfy \(A+2=\Theta(1+k_1+k_2)\) and \(\delta=\Theta(\min\{1,k_1,k_2\})\). Thus the Hahn bit bound is \(B=B_{1,1}+O(1)\), including the rounding of \(\epsilon\) in \Cref{sec:hahn-transport-implementation}. The simultaneous generator substitution used in \Cref{cor:su11-negative-clebsch-gordan} preserves the coupling matrix for all \(k_1,k_2>0\), so the bounds also apply in the negative series.
\end{proof}

%% file: rounding_and_simulation.tex
\section{Circuit bounds for Hahn basis conversion}
\label{app:hahn-basis-implementation}
This appendix proves \Cref{thm:hahn-transport-circuit}. We first give the reversible arithmetic and time-dependent simulation tools. We then bound the entries of the Hahn generators and their parameter derivatives, and use these bounds to construct the Hamiltonian oracle and prove the theorem. Finally, \Cref{prop:hahn-shift-threshold} shows that when the varied parameter is below $-\tfrac12$, decompositions into contractive weighted shifts require normalization that grows as a positive power of $L$.

\subsection{Arithmetic, block encodings, and simulation}
\subsubsection{Arithmetic and state preparation}\label{app:shared-arithmetic}
These routines evaluate matrix entries, compute rotation angles, and prepare reference states.

\paragraph{Elementary-function cost.} Fixed-point schoolbook arithmetic on \(O(w)\)-bit words uses \(O(w^2)\) Boolean gates per operation, including a constant-factor increase in precision and \(O(\log(w+2))\) guard bits. After binary range reduction, logarithms use
\[
 \log y=2\sum_{k\ge0}\frac{((y-1)/(y+1))^{2k+1}}{2k+1},
 \qquad 1\le y<2,
\]
whose term ratio is at most \(1/9\), so \(O(w)\) terms suffice. Sine and cosine use Taylor series after reduction modulo \(2\pi\). Either adjacent quotient near a multiple of \(2\pi\) gives the same value by periodicity. Compute \(\pi\) to the working precision using \(16\arctan(1/5)-4\arctan(1/239)\). For exponentials, divide the argument by a power of two, evaluate its Taylor series, and repeatedly square. Each routine costs \(O(w^3)\) Boolean gates with \(O(w)\) guard bits: logarithm arguments are at least \(2^{-O(w)}\), and exponential outputs and trigonometric arguments are at most \(2^{O(w)}\).

\begin{lemma}[Positive-argument log-gamma arithmetic]
\label{lem:positive-log-gamma-arithmetic}
Given a positive fixed-point input \(z\) in a binary word of at most \(w_0\) bits and an integer \(p\ge1\), one can compute \(\log\Gamma(z)\) to absolute error \(2^{-p}\). For \(w=w_0+p+1\), the reversible computation uses \(O(w^3)\) Boolean gates and \(O(w^2)\) work bits. It preserves the input and returns the workspace to zero.
\end{lemma}
\begin{proof}
Put \(s=8w\) and shift to \(y=z+m\) with \(m=\max\{0,\lceil 8s-z\rceil\}\le8s\). The shift is computed exactly from the dyadic input. The positive-real Stirling expansion gives
\[
 \begin{aligned}
 \log\Gamma(z)&=(y-\tfrac12)\log y-y+\tfrac12\log(2\pi)\\
 &\quad+\sum_{k=1}^{s-1}c_k(8s/y)^{2k-1}
      -\log\!\prod_{\ell=0}^{m-1}(z+\ell)+R_s,
 \end{aligned}
\]
where \(c_k=B_{2k}/[2k(2k-1)(8s)^{2k-1}]\). The first omitted term bounds \(|R_s|\) \cite[Eq.~5.11.1 and Sec.~5.11(ii)]{dlmf}. Substituting \(|B_{2s}|\le4(2s)!/(2\pi)^{2s}\) and \(y\ge8s\) gives \(|R_s|\le32s\,24^{-2s}\). The same Bernoulli bound gives \(|c_k|\le1\) for \(k<s\). Precompute the scaled \(c_k\) to the working precision and generate the powers of \(8s/y\in[0,1]\) by multiplication with the rounded ratio clipped to \([0,1]\).

For the shift product \(\Pi=\prod_{\ell=0}^{m-1}(z+\ell)\), multiply normalized mantissas, tracking the integer exponent so that the rounded product is \(\widetilde\Pi=2^e\mu\), \(1\le\mu<2\). Each exact factor has exponent \(O(w)\), so \(|e|=O(w^2)\). Normalization uses exact binary shifts. With \(q=p+\lceil\log_2(32(8s+1))\rceil+2\) fractional mantissa bits, each rounded multiplication or factor introduces relative error at most \(2^{-q}\). There are at most \(2m\) such errors, so
\[
 \left|\frac{\widetilde\Pi}{\Pi}-1\right|
 \le (1+2^{-q})^{2m}-1\le 4m2^{-q},\qquad
 |\log\widetilde\Pi-\log\Pi|\le 8m2^{-q}.
\]
Compute the correction as \(e\log 2+\log\mu\), using \(O(\log(w+2))\) extra bits for the multiplication by \(e\). The empty product is one, and inactive factors are set to one in a loop of fixed length \(8s\).

The Stirling sum needs \(O(w)\) operations, and the shift needs \(O(w)\) multiplications and two logarithms. The contracting powers and the sum incur only polynomial amplification of rounding errors. Since \(2^{-w_0}\le z\le2^{w_0}\) and \(y\le2^{w_0}+8s\), the term \((y-\tfrac12)\log y\) uses \(O(w)\) integer bits and \(p+w_0+O(\log(w+2))\) fractional bits suffice to control its absolute error. Using these guards and the elementary-function routines above keeps the total error below \(2^{-p}\) in \(O(w^3)\) gates. All recurrences have \(O(w)\) steps on \(O(w)\)-bit words. Save the successive word values, reuse the scratch space for each word operation, copy the result, and reverse the computation. The saved values and reusable scratch together occupy \(O(w^2)\) bits. The scaled constants are generated classically in polynomial time.
\end{proof}

\begin{lemma}[Angle from a success amplitude]
\label{lem:success-amplitude-angle}
Let \(z\in[0,1]\) and suppose an \(O(p)\)-bit approximation to \(z\) has absolute error \(O(2^{-2p})\). A reversible computation of \(\arccos z\) to error \(O(2^{-p})\) uses \(O(p^3)\) Boolean gates and \(O(p^2)\) work bits. It preserves the input and clears its workspace.
\end{lemma}
\begin{proof}
Clip the approximate input to \([0,1]\). For \(z,z'\in[0,1]\), the cosine difference formula and \(\sin x\ge 2x/\pi\) on \([0,\pi/2]\) give
\[
 |\arccos z-\arccos z'|\le\frac{\pi}{\sqrt 2}\sqrt{|z-z'|}.
\]
Thus input error contributes \(O(2^{-p})\), including near \(z=1\). For the clipped input, the half-angle identities give
\[
 y=\sqrt{\frac{1-z}{1+z}},\qquad t=\frac{y}{1+\sqrt{1+y^2}},
 \qquad \arccos z=4\arctan t,\qquad 0\le t\le\sqrt 2-1 .
\]
Evaluate the first quotient to \(O(2^{-2p})\) error and clip it to \([0,1]\). The square root is \(1/2\)-H\"older there with constant one. The second root has argument in \([1,2]\), and both denominators are at least one. Restoring square root on an \(O(p)\)-bit scaled integer uses \(O(p)\) comparison and subtraction steps on \(O(p)\)-bit words. These operations give \(t\) to error \(O(2^{-p})\). Clip to \([0,1/2]\) and sum \(O(p)\) terms of the arctangent series, whose tail after \(J\) terms is at most \((1/2)^{2J+1}/(1-1/4)\). With \(O(\log(p+2))\) guard bits, rounding in the series contributes \(O(2^{-p})\). The computation saves \(O(p)\) intermediate words, reuses arithmetic scratch space, copies the answer, and reverses the computation. This gives the stated gate and workspace bounds.
\end{proof}

\begin{lemma}[Uniform state on a fixed interval]
\label{lem:uniform-fixed-interval}
Let $M\ge1$ be fixed and $q=\lceil\log_2M\rceil$. A unitary prepares $M^{-1/2}\sum_{y=0}^{M-1}\ket y$ on $q$ qubits with the flag and work registers returned to zero. It uses $O(q)$ Boolean and Clifford gates and at most three applications of one precomputed rotation or its inverse. Approximating each rotation to operator-norm error $\rho$ gives error at most $3\rho$ for the preparation unitary and its inverse. Controlled versions have the same error bound and constant-factor gate overhead.
\end{lemma}
\begin{proof}
If $M=2^q$, apply Hadamards to the label register. Otherwise set $p_M=M/2^q>1/2$, and let $A$ apply the Hadamards and rotate a flag from $\ket0$ to have amplitude $1/(2\sqrt{p_M})$ on $\ket1$. For the projector $\Pi$ onto $y<M$ and flag value $1$, this gives
\[
 \Pi A\ket{0^{q+1}}
 =\frac{1}{2\sqrt M}\sum_{y=0}^{M-1}\ket y\ket1.
\]
Apply Lin and Wiebe's amplitude amplification \cite[Prop.~11.6 and Cor.~11.8]{linwiebenotes} with initial state $A\ket{0^{q+1}}$ and good projector $\Pi$. The initial good amplitude $1/2$ becomes $\sin(3\arcsin(1/2))=1$ after one iteration. Flip the flag to return it to zero.

The two reflections use a reversible comparison and a zero test with $O(q)$ gates. Preparing and reflecting about $A\ket{0^{q+1}}$ uses $A$ twice and $A^\dagger$ once, giving three rotation calls and total error at most $3\rho$. Inversion and adding a control preserve the operator-norm error. Control each reflection with its stated sign to implement the controlled preparation.
\end{proof}

\subsubsection{Block encoding by weighted shifts and a swap}
We use the time-indexed block-encoding interface of Lin and Wiebe~\cite[Definition~14.7]{linwiebenotes}.

\begin{definition}[Time-indexed Hamiltonian oracle (HAM-T)]
\label{def:hahn-time-oracles}
An exact block encoding of $A$ with normalization $\lambda>0$ is a unitary whose block on the all-zero auxiliary state equals $A/\lambda$~\cite[Definition~43]{gslw}. Fix a segment $[s,s+\tau]$ and sample times $t_\ell=s+\ell\tau/2^{n_t}$ for $0\le\ell<2^{n_t}$. A unitary $\mathrm{HAM\text{-}T}$ on clock, auxiliary, and system registers is a time-indexed block encoding with normalization $\lambda>0$ if
\[
 \begin{aligned}
 &\bigl(I_{\rm clk}\otimes\bra{0^{n_{\rm aux}}}\otimes I_{\rm sys}\bigr)
  \,\mathrm{HAM\text{-}T}\,
  \bigl(I_{\rm clk}\otimes\ket{0^{n_{\rm aux}}}\otimes I_{\rm sys}\bigr)
 =\frac{1}{\lambda}\sum_{\ell=0}^{2^{n_t}-1}
   \ket{\ell}\bra{\ell}\otimes H(t_\ell).
 \end{aligned}
\]
Here $I_{\rm clk}$ and $I_{\rm sys}$ are the identities on the clock and system registers, and $n_{\rm aux}$ is the number of auxiliary qubits.
\end{definition}

We use a reference state to supply the transition amplitudes, following Lemieux et al.~\cite[Algorithm~2 and Theorem~5.4]{lemieuxsampling}.

\begin{lemma}[Time-indexed block encoding by weighted shifts and a swap]
\label{lem:shift-swap}
Let $L\ge0$, $R=\lceil\log_2(L+2)\rceil$, $\mu>0$ and $\kappa\in\{0,1\}$. At each clock label $\ell$, let $H_\ell$ be a zero-diagonal Hermitian matrix with purely imaginary entries, supported on $0,\ldots,L$ in the $R$-qubit system register. Suppose that, for $m\ne n$ in this range,
\begin{equation}\label{eq:shift-swap-envelope}
 |(H_\ell)_{m,n}|
 \le \mu\left(\frac1{|m-n|}
          +\frac{\kappa}{\sqrt{(m+1)(n+1)}}\right).
\end{equation}
For any $\lambda\ge(2+\kappa)\mu R$, the circuit in Figure~\ref{fig:hahn-clock-circuit} is a clock-preserving HAM-T oracle with block $H_\ell/\lambda$ at label $\ell$. It uses $O(R^2)$ elementary gates and $O(R)$ auxiliary qubits in addition to the coherent flag rotation and its arithmetic. Entries outside a reversible symmetric mask may be set to zero by including the mask in that arithmetic.

Suppose the joint preparation is approximated to operator-norm error $\epsilon_{\rm P}$, and the flagged computation returns its workspace to zero with flag unitary error at most $\epsilon_{\rm A}$ at every label. The resulting circuit has full-unitary error at most $2\epsilon_{\rm P}+\epsilon_{\rm A}$ relative to an exact HAM-T oracle on the same registers.
\end{lemma}

\begin{proof}
\emph{Branch and reference preparation.} Use $\mathcal B=\{+,-\}$ for $\kappa=0$ and $\mathcal B=\{+,-,0\}$ for $\kappa=1$. For the reference register define
\begin{equation}\label{eq:hahn-reference-state}
 \begin{aligned}
 N&=2^R,\qquad f(h)=2^{-\lfloor\log_2 h\rfloor}\quad(1\le h<N),\\
 \ket q&=\sum_{y=0}^{N-2}\sqrt{q_y}\ket y,\qquad
 q_y=f(y+1)/R.
 \end{aligned}
\end{equation}
To prepare $\ket q$, start with a uniform superposition of $j\in\{0,\ldots,R-1\}$. Set bit $j$ of $h$ to one and apply Hadamards to the $j$ lower bits. The squared amplitude of each $h$ is $2^{-j}/R=f(h)/R$, with $j=\lfloor\log_2 h\rfloor$. Erase $j$ using the leading bit of $h$, then set $y=h-1$. As $2^j\le h$, $f(h)\ge1/h$. Independently, prepare a uniform superposition over $\mathcal B$. The joint preparation is
\begin{equation}\label{eq:hahn-prep-action}
 \mathrm{PREP}\ket0_{\rm br}\ket0_{\rm ref}
 =\frac{1}{\sqrt{|\mathcal B|}}\sum_{c\in\mathcal B}\ket c_{\rm br}
      \otimes\ket q_{\rm ref}.
\end{equation}
These preparations are independent of the clock and system.

\begin{figure}[tb]
\centering
\begin{tikzpicture}[x=1.15cm,y=0.52cm,thick,every node/.style={font=\small}]
 \node[anchor=east] at (0,0) {Clock $\ket\ell$};
 \node[anchor=east] at (0,-1) {Flag $\ket0$};
 \node[anchor=east] at (0,-2) {Branch $\ket0$};
 \node[anchor=east] at (0,-3) {Reference $\ket0$};
 \node[anchor=east] at (0,-4) {System $\ket n$};
 \foreach \row in {0,1,2,3,4}
  {\draw (0,-\row) -- (7.2,-\row);}
 \draw[fill=white] (0.35,-3.4) rectangle (1.8,-1.6);
 \node at (1.075,-2.5) {$\mathrm{PREP}$};
 \draw (3,0) -- (3,-0.6);
 \fill (3,0) circle (1.7pt);
 \draw[fill=white] (2.5,-4.4) rectangle (3.5,-0.6);
 \node at (3,-2.5) {$O_A$};
 \draw (4.65,-2) -- (4.65,-2.6);
 \fill (4.65,-2) circle (1.7pt);
 \draw[fill=white] (4.15,-4.4) rectangle (5.15,-2.6);
 \node at (4.65,-3.5) {$O_c$};
 \draw[fill=white] (5.55,-3.4) rectangle (6.95,-1.6);
 \node at (6.25,-2.5) {$\mathrm{PREP}^{\dagger}$};
\end{tikzpicture}
\caption{The HAM-T circuit for weighted shifts and a swap. The clock controls the amplitude oracle
$O_A$ and the branch controls the permutation $O_c$. The arithmetic
working register inside $O_A$ is uncomputed before $O_c$.}
\label{fig:hahn-clock-circuit}
\end{figure}
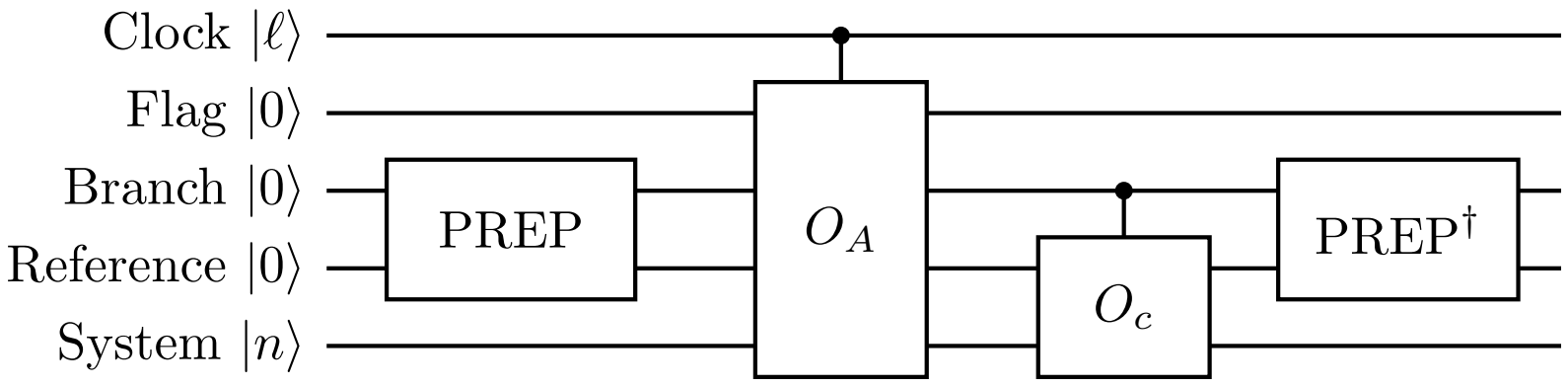

\emph{Transition amplitudes.} At a fixed clock label, write $H=H_\ell$. Branches $+$, $-$ and $0$ act on reference and system labels $(y,n)$ by $(y,n+y+1)$, $(y,n-y-1)$ and $(n,y)$, with the shifts taken modulo $2^R$. Allow a transition only if its system labels are distinct members of $0,\ldots,L$, it satisfies the mask if one is used, and the shift, if used, is nonwrapping. For such a pair let $d=|m-n|$. Exactly one shift takes $n$ to $m$ with reference label $d-1$ before and after. The swap uses reference label $m$ before and $n$ after, both in the support since $L\le2^R-2$. Averaging their overlaps over the branch state gives
\begin{equation}\label{eq:hahn-reference-overlap}
 B_{m,n}=\frac{f(d)+\kappa\sqrt{f(m+1)f(n+1)}}{(2+\kappa)R}.
\end{equation}
As $f(h)\ge1/h$, the entry bound and the choice of $\lambda$ give $|H_{m,n}|\le\lambda B_{m,n}$.

\emph{Hamiltonian block.} Use the amplitude oracle followed by a permutation as in Lin and Wiebe~\cite[Eq.~(9.68) and Example~9.18]{linwiebenotes}. Compute the proposed output $m$ from the branch and labels $(y,n)$, and set the flag amplitude to $z=z_{m,n}=H_{m,n}/(\lambda B_{m,n})$ on an allowed transition and to zero on other transitions. The flag unitary is
\[
 F(z)=\begin{pmatrix}z&-\sqrt{1-|z|^2}\\
      \sqrt{1-|z|^2}&\overline z\end{pmatrix}.
\]
Uncompute the arithmetic before the selected permutation $O_c$. If branch $c$ sends $(y,n)$ to $(y',m)$, the resulting selection acts as
\begin{equation}\label{eq:hahn-select-action}
 \mathrm{SELECT}\ket{\ell}\ket0\ket c\ket y\ket n
 =\ket{\ell}\bigl(z\ket0+\sqrt{1-|z|^2}\ket1\bigr)
   \ket c\ket{y'}\ket m .
\end{equation}
Unused branch labels act by the identity. In the zero-auxiliary block, each allowed transition contributes $\sqrt{q_yq_{y'}}\,z_{m,n}/|\mathcal B|$ after unpreparing the reference and branch registers. Summing the contributions gives $B_{m,n}z_{m,n}=H_{m,n}/\lambda$. The diagonal and excluded entries have zero flag amplitude. The clock is preserved, so these blocks give a HAM-T oracle as in \Cref{def:hahn-time-oracles}.

\emph{Oracle error and cost.} For $|z|,|z'|\le1$, subtracting the diagonal and off-diagonal parts of $F(z)$ gives
\[
 \|F(z')-F(z)\|\le |z'-z|+\sqrt{2|z'-z|}.
\]
In particular, a signed amplitude accurate to $O(2^{-2p})$ gives a flag unitary accurate to $O(2^{-p})$ before accounting for angle rounding. The clean arithmetic subspace is invariant under the implemented flag computation. Define the ideal flag unitary there by the exact $F(z)$ at each label, and on the orthogonal complement by the implemented flag computation. The flag error is bounded by the maximum of the labelwise errors, since the clean subspace is a direct sum over the labels. Adding the errors of preparation and its adjoint gives $2\epsilon_{\rm P}+\epsilon_{\rm A}$.

Use \Cref{lem:uniform-fixed-interval} for the branch label and the leading-bit position. Scanning the $R$ positions to set the leading bit, control the lower Hadamards, and erase the position uses $O(R)$ gates per position with reusable scratch space. The selected shifts and swap use $O(R)$ gates, as do the label tests and the proposed-output calculation. The total overhead is $O(R^2)$ gates and $O(R)$ auxiliary qubits.
\end{proof}

\subsubsection{Time-dependent Hamiltonian simulation}
\label{app:hahn-dyson-proof}

We simulate short time segments by truncating the Dyson series \cite{kieferova}. We use Low and Wiebe's segment circuits \cite[Corollary~4 and Appendix~B]{lowwiebe} with an oracle normalization and clock size for each segment.

\begin{theorem}[Time-dependent simulation with approximate oracles]
\label{thm:time-dependent-simulation}
Partition \([0,T]\) into \(r\ge1\) successive segments \(I_j\) of durations \(\tau_j>0\). Suppose \(H(t)\) is Hermitian and continuously differentiable on each segment, with one-sided values at the endpoints. For each \(j\), let \(\lambda_j>0\) and \(D_j\ge0\) satisfy
\[
 \sup_{t\in I_j}\|H(t)\|\le\lambda_j,\qquad
 \tau_j\lambda_j\le\tfrac12,\qquad
 \frac{1}{\tau_j}\int_{I_j}\|H'(t)\|\,dt\le D_j.
\]
For a segment tolerance \(0<\nu<1/10\), set \(\epsilon_{\rm Dy}=\nu/4\) and choose the common order \(K\) and grids \(M_j=2^{n_{t,j}}\) by
\begin{equation}\label{eq:hahn-dyson-parameters}
 K=\left\lceil -1+\frac{2\ln(2/\epsilon_{\rm Dy})}
                         {1+\ln\ln(2/\epsilon_{\rm Dy})}\right\rceil,\qquad
 M_j\ge\max\left\{K^2,\,
       \frac{16\tau_j^2(D_j+\lambda_j^2)}{\epsilon_{\rm Dy}}\right\}.
\end{equation}
On \(I_j=[s_j,s_j+\tau_j]\), use the samples \(H_{j,0}=\lim_{t\downarrow s_j}H(t)\) and \(H_{j,m}=H(s_j+m\tau_j/M_j)\) for \(1\le m<M_j\). Suppose the supplied oracle is within operator-norm error \(\epsilon_{\rm be}\) of an exact HAM-T for these samples with normalization \(\lambda_j\) as in \Cref{def:hahn-time-oracles}. Assume access to controlled calls to each supplied HAM-T oracle and to its adjoint. Let \(n_t=\max_j n_{t,j}\), and let \(n_{\rm aux}\) be the maximum number of oracle auxiliary qubits, excluding the clock. There is a unitary circuit \(\bar{\mathcal S}\) such that for every system input \(\ket\psi\),
\begin{equation}\label{eq:time-dependent-simulation-error}
 \biggl\|\bar{\mathcal S}(\ket0\otimes\ket\psi)
 -\ket0\otimes\mathcal T\exp\!\left(-i\int_0^T H(t)\,dt\right)\ket\psi\biggr\|_2
 \le r\nu+Q_{\rm tot}\epsilon_{\rm be},
\end{equation}
where \(\ket0\) initializes the auxiliary register. The circuit uses at most \(Q_{\rm tot}=3rK\) oracle calls, including controlled calls and adjoints, \(O(Q_{\rm tot}(n_{\rm aux}+n_t+\log(K+1)))\) other gates, and \(O(n_{\rm aux}+n_t+\log(K+1))\) auxiliary qubits.
\end{theorem}

\begin{proof}
\emph{One segment.} Fix \(I_j\), and let \(V_j\) be its ideal evolution. Apply Low and Wiebe's Dyson bound~\cite[Lemma~5]{lowwiebe} to the restriction of \(H\) to \(I_j\), with its one-sided limits at the endpoints. At the stated order and grid size it gives a truncated discrete sum \(A_j\) with \(\|A_j-V_j\|\le\epsilon_{\rm Dy}\), since \(\tau_j\lambda_j\le\tfrac12<\ln 2\). Write \(\ket{\chi_j}=M_j^{-1/2}\sum_{m=0}^{M_j-1}\ket m\) for the uniform clock state. The zero-auxiliary block of the exact HAM-T oracle on this clock is
\[
 \mathsf H_j=\sum_{m=0}^{M_j-1}\ket m\!\bra m\otimes H_{j,m}/\lambda_j .
\]
We use the comparator construction of Low and Wiebe~\cite[Appendix~B, Eqs.~(B8)--(B10)]{lowwiebe} with the inequality oriented to advance the clock. Given clock label \(u\), prepare a second register in \(\ket{\chi_j}\), and set a flag if its label \(v\) satisfies \(v\le u\). Swap the registers and reverse the uniform preparation on the register now holding \(u\). The zero block on that register and the flag is
\[
 G_{>,j}=\frac{1}{M_j}\sum_{0\le u<v<M_j}\ket v\!\bra u,
\]
with one factor \(M_j^{-1/2}\) from each uniform preparation or its inverse. The comparator uses \(O(n_{t,j})\) gates and auxiliary qubits.

For order \(k\ge1\), prepare the live clock in \(\ket{\chi_j}\) and apply the HAM-T oracle. Then apply the clock transition and the HAM-T oracle another \(k-1\) times, and reverse the initial clock preparation. In the zero block, the clock labels strictly increase and the earliest sample acts first. The resulting system block is
\[
 C_{j,k}
 =\bra{\chi_j}\bigl(\mathsf H_j(G_{>,j}\otimes I_{\rm sys})\bigr)^{k-1}
          \mathsf H_j\ket{\chi_j}
 =\frac{1}{(M_j\lambda_j)^k}
   \sum_{0\le m_1<\cdots<m_k<M_j} H_{j,m_k}\cdots H_{j,m_1}.
\]
Use the identity for \(C_{j,0}\).

To realize the product of these blocks with reusable auxiliary registers, use separate auxiliary registers for the comparator and the oracle, and initialize a counter of \(\lceil\log_2(K+1)\rceil\) bits to zero. Enable stage \(\ell\) on the order register when \(k\ge\ell\), for \(\ell=1,\ldots,K\). Each enabled stage uses one oracle call, preceded by a comparator call if \(\ell\ge2\). At the end of the stage, increment the counter if either auxiliary register is nonzero. The controlled increment leaves both registers in place, and each call leaves the other call's auxiliary register untouched. There are at most \(K\) increments and no wraparound, so projecting the final counter onto zero selects exactly the sequence of zero projections after the enabled stages. This justifies the block product without intermediate measurements. The order controls, tests, and increments use \(O(n_{\rm aux}+n_{t,j}+\log(K+1))\) gates per stage and that many auxiliary qubits in total.

Writing \(z_j=\lambda_j\tau_j\), we have \(A_j=\sum_{k=0}^K(-i)^k z_j^k C_{j,k}\). The order-controlled circuit above selects \(C_{j,k}\) on label \(k\) using at most \(K\) oracle calls.

Put \(\beta_j=\sum_{k=0}^K z_j^k\le2\), and prepare the order register by
\[
 P_j\ket0=\frac{1}{\sqrt{\beta_j}}\sum_{k=0}^K z_j^{k/2}\ket k.
\]
Apply the phase \(\ket k\mapsto(-i)^k\ket k\), run the order-controlled product circuit, and apply \(P_j^\dagger\). The resulting zero-auxiliary block is
\[
 \sum_{k=0}^K
 \frac{z_j^{k/2}}{\sqrt{\beta_j}}\,(-i)^k C_{j,k}\,
 \frac{z_j^{k/2}}{\sqrt{\beta_j}}
 =\frac{A_j}{\beta_j}.
\]
The phase uses \(S^\dagger\) on the least significant order bit, with \(S=\operatorname{diag}(1,i)\), and \(Z\) on the next bit if present.

Append a flag rotation with zero-to-zero amplitude \(\beta_j/2\). Let \(W_j\) be the resulting unitary and let \(J=\ket0\otimes I_{\rm sys}\) initialize all auxiliary qubits, including the flag. Then
\[
 J^\dagger W_jJ=\frac{\beta_j}{2}\frac{A_j}{\beta_j}=\frac{A_j}{2}.
\]
With \(R=I-2JJ^\dagger\), one round of oblivious amplitude amplification~\cite[Appendix~B, Eq.~(B16)]{lowwiebe} gives \(\mathcal S_j=-W_j R W_j^\dagger R W_j\) using at most \(3K\) calls. Expanding the reflections gives
\[
 \mathcal S_jJ=W_jJ+W_j R W_j^\dagger J A_j
 =JA_j+W_jJ(I-A_j^\dagger A_j).
\]
For \(e_j=\|A_j-V_j\|\), unitarity of \(V_j\) gives \(\|I-A_j^\dagger A_j\|\le 2e_j+e_j^2\). Thus the error on the full output satisfies
\[
 \|\mathcal S_jJ-JV_j\|
 \le e_j+\|I-A_j^\dagger A_j\|
 \le 3e_j+e_j^2\le4\epsilon_{\rm Dy}=\nu.
\]
To implement \(P_j\), use one rotation per occupied binary prefix of the order labels, with squared amplitudes proportional to the sums of \(z_j^k\) under its two child prefixes. There are \(O(K+1)\) such rotations. Each prefix control uses \(O(\log(K+1))\) gates with reusable scratch, so \(P_j\) and \(P_j^\dagger\) fit the per-segment gate and workspace bounds.

\emph{Composition.} Pad the auxiliary layouts to a common size and use one register throughout. Telescoping around the initialized ideal intermediate states gives \(\|\mathcal S_r\cdots\mathcal S_1J-JV_r\cdots V_1\| \le\sum_j\|\mathcal S_jJ-JV_j\|\le r\nu\). Replacing the oracle calls adds at most \(Q_{\rm tot}\epsilon_{\rm be}\) by a second telescope in operator norm, since controls and adjoints preserve the oracle error. The gate counts add, and the workspace is bounded by the maximum across segments.
\end{proof}

\subsection{Entry and derivative bounds for the Hahn Hamiltonian}
\label{app:hahn-connection-bounds}
The Hahn oracle in \Cref{lem:hahn-block} uses the bound
\begin{equation}\label{eq:hahn-proposal-bound}
 \begin{aligned}
 E_{mn}
 &=\frac{1}{n-m}\sqrt{\frac{n+1}{m+1}}\\
 &=\frac{1}{n-m}
   +\frac{1}{\sqrt{m+1}(\sqrt{n+1}+\sqrt{m+1})}
 \le \frac{1}{n-m}+\frac{1}{\sqrt{(m+1)(n+1)}},
 \qquad 0\le m<n\le L.
 \end{aligned}
\end{equation}
Thus \(|H_{mn}|\le\mu E_{mn}\) supplies the entry bound in \Cref{lem:shift-swap} with \(\kappa=1\). Below, let \(L\ge1\), \(a,b>-1\), and set \(s=a+b\), \(u=a+1\), and \(v=b+1\). The reflection identity \Cref{eq:hahn-connection-reflection} transfers the bounds from \(G_2(a,b)\) to \(G_1(b,a)\).

\begin{lemma}[First-row entries]\label{lem:hahn-first-row}
The first row of \(G_2\) satisfies
\[
 |(G_2)_{0,1}|=\frac{1}{2(s+2)}
       \sqrt{\frac{L(s+3)u}{(L+s+2)v}}
\]
and, for \(2\le n\le L\),
\[
 \left|\frac{(G_2)_{0,n}}{(G_2)_{1,n}}\right|
 =\frac{n-1}{n}\frac{n+s+2}{n+s+1}
       \sqrt{\frac{Lu}{(L+s+2)(s+3)v}}.
\]
\end{lemma}
\begin{proof}
The proof of \Cref{lem:hahn-connections} gives \((G_2)_{m,n}=\tfrac12 c_{m,n}^{(2)}\sqrt{h_m/h_n}\) for \(m<n\). By \Cref{lem:hahn-derivative-coefficients},
\[
 |c^{(2)}_{0,1}|=\frac{1}{s+2},\qquad
 \left|\frac{c^{(2)}_{0,n}}{c^{(2)}_{1,n}}\right|
 =\frac{(n-1)(n+s+2)}{n(n+s+1)(s+3)}\quad(2\le n\le L).
\]
The norm \(h_0=(s+2)_L/L!\) and \Cref{eq:hahn-positive-degree-norm} give \(h_0/h_1=L(s+3)u/((L+s+2)v)\). Substituting into the entry and the ratio gives the two formulas.
\end{proof}

\begin{lemma}[Scaled Hahn connection entries]\label{lem:hahn-scaled-entry}
Let \(v_0=\min\{1,v\}\). For \(0\le m<n\le L\),
\[
 |(G_2)_{m,n}|\le
 4\left(\frac{1}{\sqrt{v_0}}+\frac{\sqrt{u/v}}{u+v}\right)E_{mn},
 \qquad v_0 |(G_2)_{m,n}|\le 8E_{mn}.
\]
\end{lemma}
\begin{proof}
Put \(t=u+v\) and \(z=(s+1)/2\).

\emph{Rows \(m\ge1\).} In \Cref{eq:hahn-connection-upper}, the factors containing \(L\) are at most one. Since \(k+b\ge k-1\) and \(k+a\le k+s+1\), the remaining product is bounded by
\[
 \prod_{k=m+1}^n\frac{k}{k-1}\frac{k+s+1}{k+s}
 =\frac{n}{m}\frac{n+s+1}{m+s+1}.
\]
Squaring the entry formula and substituting this bound gives
\[
 |(G_2)_{m,n}|^2\le
 \frac{n}{m(n-m)^2}\frac{m+z}{m+2z}
       \frac{(n+z)(n+2z)}{(m+n+2z)^2}
 \le \frac{n}{m(n-m)^2}\left(1+\frac1t\right).
\]
For the second inequality, the last fraction is at most one, and \((m+z)/(m+2z)=\tfrac12(1+m/(m+t-1))\le1+1/t\). Using \(n/m\le2(n+1)/(m+1)\) and \(1+1/t\le2/v_0\) gives \(|(G_2)_{m,n}|\le2E_{mn}/\sqrt{v_0}\).

\emph{Row \(m=0\).} For \(n\ge2\), multiply the bound \(|(G_2)_{1,n}|\le\sqrt{n(1+1/t)}/(n-1)\) by the ratio in \Cref{lem:hahn-first-row}. Since \((1+1/t)u/(s+3)=u/t\le1\), this gives \(|(G_2)_{0,n}|\le2/\sqrt{nv}\le2E_{0n}/\sqrt{v_0}\). For \(n=1\), use the first formula in \Cref{lem:hahn-first-row} with \(\sqrt{t+1}\le1+\sqrt t\) and \(u\le t\) to get
\[
 |(G_2)_{0,1}|\le\frac{1}{2\sqrt v}+\frac{\sqrt{u/v}}{2t}.
\]
These estimates prove the first bound. Multiplying it by \(v_0\) and using \(\sqrt{v_0}\le1\) and \(v_0\sqrt{u/v}\le\sqrt{uv}\le t/2\) gives the second bound.
\end{proof}

\begin{lemma}[Parameter derivatives of the Hahn entries]\label{lem:hahn-derivative}
Let \(0<\delta\le\tfrac12\) and \(a,b\ge-1+\delta\). For \(\nu,j\in\{1,2\}\) and \(0\le m<n\le L\),
\begin{equation}\label{eq:hahn-connection-derivative-bound}
 \bigl|\partial_j\log|(G_\nu)_{m,n}|\bigr|
 \le D_{\delta,L}:=8+\delta^{-1}+3\ln(L+1).
\end{equation}
Consequently, \(|\partial_j(G_\nu)_{m,n}|\le D_{\delta,L}|(G_\nu)_{m,n}|\).
\end{lemma}
\begin{proof}
The entries above the diagonal are nonzero by \Cref{lem:hahn-connections}. By reflection it suffices to treat \(G_2\).

\emph{Rows \(m\ge1\).} Differentiate the logarithm of the magnitude in \Cref{eq:hahn-connection-upper}. The prefactor contributes at most \(2\). The product contributes three sums with coefficients of magnitude \(1/2\). For \(\partial_1\) their denominators are \(k+a\), \(k+s\), and \(L+k+s+1\). For \(\partial_2\) replace \(k+a\) by \(k+b\). Using \(k+a,k+b>k-1\), \(2+s\ge2\delta\), \(k+s>k-2\) for \(k\ge3\), and \(L+k+s+1>k\) gives
\[
 \begin{aligned}
 \sum_{k=2}^{L}\frac1{k+a},\quad\sum_{k=2}^{L}\frac1{k+b}
   &\le 2(1+\ln L),\\
 \sum_{k=2}^{L}\frac1{k+s}
   &\le \frac1{2\delta}+3(1+\ln L),\\
 \sum_{k=2}^{L}\frac1{L+k+s+1}
   &\le 1+\ln L .
 \end{aligned}
\]
Either logarithmic derivative is therefore bounded by \(2+(4\delta)^{-1}+3(1+\ln L)\).

\emph{Row \(m=0\).} For \(n\ge2\), use the ratio in \Cref{lem:hahn-first-row}. The factor \((n+s+2)/(n+s+1)\) contributes at most \(1\) to the logarithmic derivative. The square root contributes at most \(1+(2\delta)^{-1}\), since \(u,v\ge\delta\) and \(L+s+2,s+3\ge1\). Adding these terms to the bound for \((G_2)_{1,n}\) gives at most \(7+3/(4\delta)+3\ln L\). For \(n=1\), differentiating the first formula in \Cref{lem:hahn-first-row} gives at most \(1+\delta^{-1}\). Both bounds are at most \(D_{\delta,L}\).
\end{proof}

\subsection{Hahn oracle along a parameter interval}
\label{app:hahn-proposal-proof}

\begin{lemma}[Time-indexed Hahn oracle]\label{lem:hahn-block}
Use \(L,A,\delta,R,B\) from \Cref{eq:hahn-transport-parameters,eq:hahn-algorithm-resources}. Let \(\gamma:[0,1]\to[-1+\delta/2,A+1]^2\) be affine with \(O(B)\)-bit binary fixed-point endpoints, changing only coordinate \(j\in\{1,2\}\) by \(\Delta\). Set \(H_\gamma(x)=-i\Delta G_j(\gamma(x))\). Suppose \(c>0\) and \(|(H_\gamma(x))_{m,n}|\le8cE_{mn}\) for all \(x\in[0,1]\) and \(0\le m<n\le L\), with \(E_{mn}\) from \Cref{eq:hahn-proposal-bound}. Choose a power of two \(\lambda\ge\max\{1,24Rc\}\) with \(\log_2\lambda=O(B)\).

Use a clock grid as in \Cref{def:hahn-time-oracles} on a subinterval of \([0,1]\), with \(O(B)\) clock qubits and a start time and step in \(O(B)\)-bit binary fixed-point form. For \(0<\epsilon_{\rm be}<1\) with \(\log_2(1/\epsilon_{\rm be})=O(B)\), there is a circuit \(\bar O_\gamma\) satisfying
\[
 \|\bar O_\gamma-O_\gamma\|\le\epsilon_{\rm be},
\]
where \(O_\gamma\) is an exact HAM-T oracle on the same registers for the sampled Hamiltonian \(H_\gamma\) with normalization \(\lambda\). The circuit uses \(\widetilde O(B^3)\) gates and \(\widetilde O(B^2)\) ancilla qubits.
\end{lemma}
\begin{proof}
The bound in \Cref{eq:hahn-proposal-bound} gives the envelope of \Cref{lem:shift-swap} with \((\mu,\kappa)=(8c,1)\) and normalization \(\lambda\). For each allowed transition its reference overlap satisfies \(\lambda B_{m,n}\ge |(H_\gamma(x))_{m,n}|\) and \(\lambda B_{m,n}\ge 1/(3RL)\). For the latter, use \(\lambda\ge1\) and the shift contribution \(f(|m-n|)\ge 1/|m-n|\). Mask the diagonal and all degrees outside \(0,\ldots,L\).

From the clock label, compute the sample time \(x\) from the start time and step, then evaluate \(\gamma(x)\) by a multiply and an addition in coordinate \(j\). These binary fixed-point computations use \(O(B)\)-bit words. Compute the scaled magnitude \(h=|\Delta|\,|(G_j(\gamma(x)))_{m,n}|\). In the interior formula of \Cref{lem:hahn-connections}, use \(\prod_{k=m+1}^n(k+\xi)=\Gamma(n+1+\xi)/\Gamma(m+1+\xi)\) and \(\prod_{k=m+1}^n(L-k+1)=\Gamma(L-m+1)/\Gamma(L-n+1)\). At \(m=0\), insert the norm from \Cref{eq:hahn-positive-degree-norm} and \(h_0=\Gamma(L+a+b+2)/(\Gamma(a+b+2)\Gamma(L+1))\) into the first-row formula. Reflection and skew symmetry reduce all entries to these cases. Use \Cref{lem:positive-log-gamma-arithmetic} and the elementary functions of Appendix~\ref{app:shared-arithmetic}. The positive arguments lie between \(\delta/2\) and \(O(L+A+3)\) throughout the rectangle. Sum the logarithms before exponentiating, rounding scaled magnitudes below the absolute tolerance to zero.

Compute \(h\) and \(d_0=\lambda B_{m,n}\) to absolute error at most a sufficiently small constant times \(\epsilon_{\rm be}^2/(RL)\). With \(h\le d_0\) and \(d_0\ge1/(3RL)\), the approximate ratio after clipping to \([0,1]\) has error \(O(\epsilon_{\rm be}^2)\). The imaginary phase is known from \(-i\Delta\) and \Cref{lem:hahn-connections}. The flag error bound in \Cref{lem:shift-swap} and the angle computation of \Cref{lem:success-amplitude-angle} give the required oracle error. Since \(h\le d_0\le\lambda\), the bound on \(\log_2\lambda\) controls the integer bits. The required absolute precision uses \(O(B)\) fractional bits since \(\log_2(RL)=O(B)\) and \(\log_2(1/\epsilon_{\rm be})=O(B)\). The log-gamma and rotation computations on \(O(B)\)-bit words dominate the gate and ancilla counts.
\end{proof}

\subsection{Proof of the Hahn basis-conversion theorem}
\label{app:hahn-transport-circuit-proof}
\begin{proof}[Proof of \Cref{thm:hahn-transport-circuit}]
\emph{Endpoint approximation.} On the rectangle \([-1+\delta/2,A+1]^2\), the scaled bound in \Cref{lem:hahn-scaled-entry} and \Cref{lem:shift-swap} give \(\|G_j\|\le 2\Lambda/\delta\). Since \(\partial_j U_{\rm H}=U_{\rm H}G_j\), this also bounds the parameter derivatives of the transform. Both parameter pairs lie in the rectangle. Integrating along the two coordinate segments joining them gives
\[
 \|U_{\rm H}(a,b;L)-U_{\rm H}(a',b';L)\|
 \le \frac{2\Lambda}{\delta}\bigl(|a-a'|+|b-b'|\bigr)
 \le \frac{4\Lambda\rho}{\delta}=\frac{\epsilon}{4}.
\]

\emph{Path and segment count.} Change \(a_0\) to \(a'\), then \(b_0\) to \(b'\), omitting zero changes. A nonnegative endpoint uses one piece of length less than one with \(c_i=1\). For a negative endpoint, let \(v\) be one plus the moving coordinate and \(u\) one plus the other coordinate, using reflection for the first coordinate. Starting at \(v=1\), halve \(v\) until the next halving would pass the endpoint, then move directly to it. On piece \(i\), the minimum \(v_i\) satisfies \(v_i\le v\le2v_i\) and \(|\Delta|\le v_i\). Set
\[
 c_i=\sqrt{v_i}+\frac{\sqrt{uv_i}}{u+v_i}.
\]
By \Cref{lem:hahn-scaled-entry}, on every piece
\begin{equation}\label{eq:hahn-path-envelope}
 |H_{mn}|\le8c_i E_{mn}\qquad(m<n).
\end{equation}
For the negative pieces, this uses \(|\Delta|/\sqrt v\le\sqrt{v_i}\) and \(|\Delta|\sqrt{u/v}/(u+v)\le\sqrt{uv_i}/(u+v_i)\).

There are \(P=O(1+\log(1/\delta))\) pieces, since the rounded coordinates are at least \(-1+\delta/2\). The supplied endpoints have \(O(B)\)-bit fixed-point representations, and each halving adds at most one fractional bit. Thus the path endpoints and piece lengths have \(O(B)\)-bit representations. The \(\sqrt{v_i}\) sum is bounded by a geometric series, with the final shorter piece contributing at most one. For the other term, \(\sqrt{uv_i}/(u+v_i)\le\min\{\sqrt{v_i/u},\sqrt{u/v_i}\}\). Summing away from \(v_i=u\) on either side gives geometric series of ratio \(1/\sqrt2\), and the final piece adds at most \(1/2\). Thus \(\sum_i c_i=O(1)\). Choose a power of two \(\lambda_i\) within a constant factor above \(\max\{1,24Rc_i\}\), using dyadic upper bounds for the square roots. By \Cref{lem:hahn-block}, \(\lambda_i\) is a normalization on piece \(i\). Split that unit-time piece into \(2\lambda_i\) equal segments. The total count is
\[
 r=2\sum_i\lambda_i=O\!\left(P+R\sum_i c_i\right)=O(B).
\]

\emph{Simulation and inversion.} Use the identity if the rounded path is empty. Otherwise, on each segment of piece \(i\), use normalization \(\lambda_i\) and duration \(1/(2\lambda_i)\). If the affine path \(\gamma\) changes coordinate \(j\) by \(\Delta\), then \(H_\gamma(x)=-i\Delta G_j(\gamma(x))\) gives
\[
 H_\gamma'(x)=-i\Delta^2\,\partial_jG_j(\gamma(x)).
\]
By \Cref{lem:hahn-derivative} and \(|\Delta|\le1\),
\[
 |(H_\gamma'(x))_{m,n}|
 \le D_{\delta/2,L}|\Delta|\,|(H_\gamma(x))_{m,n}|
 \le D_{\delta/2,L}\lambda_i .
\]
The last inequality follows from the oracle normalization \(\|H_\gamma(x)\|\le\lambda_i\). Since \(H_\gamma'(x)\) is supported on the \(L+1\) degree labels, its Frobenius norm bounds its operator norm by \(D_i=(L+1)D_{\delta/2,L}\lambda_i\). Set \(\nu=\epsilon/(8r)\). For each segment, choose the smallest power of two \(M_j\) satisfying the grid bound in \Cref{eq:hahn-dyson-parameters}. Apply \Cref{thm:time-dependent-simulation} to the full rounded path with this choice and \(\epsilon_{\rm be}=\epsilon/(8Q_{\rm tot})\), using the oracles of \Cref{lem:hahn-block}. With exact non-oracle rotations, the simulation error is at most \(r\nu+Q_{\rm tot}\epsilon_{\rm be}=\epsilon/4\). Since \(r=O(B)\) and \(\log(D_i+\lambda_i^2+2)=O(B)\), the order and clock lengths are \(O(B)\), so \(Q_{\rm tot}=O(B^2)\) and the oracle error needs \(O(B)\) bits of precision. On a segment of piece \(i\), the clock start time is an integer multiple of \(1/(2\lambda_i)\) and the step is \(1/(2\lambda_i M_j)\). Both have \(O(B)\)-bit binary fixed-point representations, since \(\lambda_i,M_j\) are powers of two with \(\log_2\lambda_i,\log_2 M_j=O(B)\).

For every segment the normalized duration is \(1/2\). The order weights are \(2^{-k}\) and their sum is \(\beta=2-2^{-K}\). Store each prefix weight exactly as an integer after multiplying by \(2^K\). To obtain an order-preparation amplitude, take the square root of the ratio of a child prefix weight to its nonzero parent weight. The flag rotation has zero-to-zero amplitude \(\beta/2\). Let \(N_{\rm rot}=O(rK)\) count the applications of these rotations across the simulation, including inverse applications. Set \(\zeta=\epsilon/(4(N_{\rm rot}+1))\). Compute each amplitude to error \(O(\zeta^2)\) and use \Cref{lem:success-amplitude-angle} to compute its angle to sufficient precision for rotation error at most \(\zeta\) in operator norm. This covers the flag amplitude near one. The angles use \(O(\log(2+rK/\epsilon))=O(B)\) bits and are computed classically in time polynomial in \(B\). Adding a control or taking an adjoint preserves the error of a rotation. Telescoping over the rotation applications adds at most \(N_{\rm rot}\zeta\le\epsilon/4\), so the implemented simulation has error at most \(\epsilon/2\).

By \Cref{lem:hahn-generator-transport}, the forward evolution is \(V=U_{\rm H}(a',b';L)^\dagger U_0\). Apply the forward error bound to \(V^\dagger\ket\psi\) with zero ancillas, then apply the adjoint circuit to both vectors in the bound. Unitarity preserves their distance, so the adjoint circuit approximates \(V^\dagger\) with error at most \(\epsilon/2\). Adding the endpoint error \(\epsilon/4\) gives a total error of at most \(3\epsilon/4\). The oracle calls cost \(\widetilde O(B^5)\) gates and dominate the other gates. The shared simulation bound and \Cref{lem:hahn-block} give \(\widetilde O(B^2)\) auxiliary qubits.
\end{proof}

\subsection{Limits of weighted-shift block encodings}
\begin{proposition}[Threshold for weighted-shift normalization]
\label{prop:hahn-shift-threshold}
Fix \(a,b>-1\), set \(\theta_1=a\) and \(\theta_2=b\), and let \(n_L=\lfloor\sqrt L\rfloor\). For \(j\in\{1,2\}\), as \(L\to\infty\),
\[
 n_L|(G_j)_{0,n_L}|=\Theta_{a,b}\!\left(L^{-(2\theta_j+1)/4}\right).
\]
There is a constant \(C_{a,b}\), independent of \(L\), such that
\[
 |(G_j)_{m,n}|\le \frac{C_{a,b}}{n-m}
 \qquad (j\in\{1,2\},\ 0\le m<n\le L)
\]
for every \(L\ge1\) if and only if \(a,b\ge-\tfrac12\).

For \(j\in\{1,2\}\) with \(\theta_j<-\tfrac12\), suppose
\[
 \widetilde G_j=\sum_{k=1}^K\lambda_kV_k,
 \qquad \|G_j-\widetilde G_j\|\le\eta,
\]
where each \(V_k\) is a contraction on the degree register with at most one nonzero entry in each row. There is a constant \(c_{a,b}>0\) such that for all sufficiently large \(L\),
\[
 \sum_{k=1}^K|\lambda_k|
 \ge c_{a,b}L^{-(2\theta_j+1)/4}-L^{1/4}\eta .
\]
In particular, if \(\eta\le(c_{a,b}/2)L^{-(\theta_j+1)/2}\), then
\[
 \sum_{k=1}^K|\lambda_k|
 \ge \tfrac12 c_{a,b}L^{-(2\theta_j+1)/4}.
\]
\end{proposition}
\begin{proof}
Set \(s=a+b\). Substituting the squared norms in \Cref{eq:hahn-positive-degree-norm} and \(h_0=\Gamma(L+s+2)/(\Gamma(s+2)\Gamma(L+1))\) into the first-row formula \Cref{eq:hahn-connection-zero} gives
\[
\begin{aligned}
 n^2|(G_2)_{0,n}|^2
 &=\frac{\Gamma(s+2)\Gamma(b+1)}{4\Gamma(a+1)}
   \frac{2n+s+1}{(n+s+1)^2}\\
 &\quad{}\times
   \frac{\Gamma(n+1)\Gamma(n+a+1)}{\Gamma(n+s+1)\Gamma(n+b+1)}
   P_{L,n},
 \qquad
 P_{L,n}=\prod_{r=1}^{n}\frac{L-r+1}{L+r+s+1}.
\end{aligned}
\]
For \(1\le n\le L\), the gamma arguments are positive even at \(s=-1\). The gamma-ratio expansion~\cite[Eq.~5.11.13]{dlmf} gives
\[
 n^2|(G_2)_{0,n}|^2
 =\frac{\Gamma(s+2)\Gamma(b+1)}{2\Gamma(a+1)}
  n^{-2b-1} P_{L,n}\bigl(1+O_{a,b}(n^{-1})\bigr).
\]
For \(1\le n\le\sqrt L\), Taylor expansion of the logarithms in \(P_{L,n}\) gives
\[
 \log P_{L,n}
 =-\frac{1}{L}\sum_{r=1}^n(2r+s)+O_{a,b}\!\left(\frac{n^3}{L^2}\right)
 =-\frac{n(n+s+1)}{L}+O_{a,b}\!\left(\frac{n^3}{L^2}\right).
\]
At \(n=n_L\), this gives \(P_{L,n_L}=e^{-1}(1+O_{a,b}(L^{-1/2}))\). Taking the square root proves the asserted first-row estimate for \(G_2\). The reflection identity in \Cref{eq:hahn-connection-reflection} gives the estimate for \(G_1\). If either parameter is below \(-\tfrac12\), the corresponding first-row estimate diverges after multiplication by \(n_L\).

Conversely, suppose \(a,b\ge-\tfrac12\) and let \(\bar A=\max\{\tfrac12,a,b\}+\tfrac12\). For \(m\ge1\), the factors containing \(L\) in \Cref{eq:hahn-connection-upper} are at most one. Set \(f_k=k(k+a)/((k+s)(k+b))\). If \(b\ge0\), then \(f_k\le1\). If \(b<0\), the logarithmic derivatives in \(a,b\) are respectively
\[
 \frac{b}{(k+a)(k+s)}<0,\qquad
 -\frac{1}{k+s}-\frac{1}{k+b}<0 .
\]
Thus \(f_k\le k/(k-1)\), its value at \(a=b=-\tfrac12\). The product is at most \(n/m\le2(n+1)/(m+1)\). With \(z=(s+1)/2\in[0,\bar A]\), the prefactor besides \(1/(2(n-m))\) is bounded by
\[
 \frac{2\sqrt{(m+z)(n+z)}}{m+n+2z}
 \le2\sqrt{\frac{m+z}{n+z}}
 \le2\sqrt{\frac{\bar A(m+1)}{n+1}} .
\]
The last inequality follows from monotonicity of \((m+z)/(n+z)\) when \(z\le1\), and from \(m+z\le z(m+1)\) and \(n+z\ge n+1\) when \(z\ge1\). This gives \(|(G_2)_{m,n}|\le\sqrt{2\bar A}/(n-m)\) for \(m\ge1\).

For \(m=0\) and \(n\ge2\), the ratio in \Cref{lem:hahn-first-row} is at most \(2\sqrt2\), since \(v\ge\tfrac12\) and \(u<s+3\). Thus \(|(G_2)_{0,n}|\le4\sqrt{\bar A}/(n-1)\le8\sqrt{\bar A}/n\). For \(n=1\), the same lemma gives
\[
 |(G_2)_{0,1}|\le\tfrac12\sqrt{\frac{1+1/(s+2)}{v}}\le1,
\]
using \(u\le s+2\), \(s+2\ge1\), and \(v\ge\tfrac12\). The constant \(8\sqrt{\bar A}\) works for \(G_2\) and, by reflection, for \(G_1\).

For the normalization bound, let \(I_L=[\lceil\sqrt L/2\rceil,\lfloor\sqrt L\rfloor]\cap\mathbb Z\). On this band \(P_{L,n}\) is bounded above and below by positive constants, so \(|(G_2)_{0,n}|=\Theta_{a,b}(n^{-b-3/2})\) uniformly. The band has \(\Theta(\sqrt L)\) degrees, giving
\[
 \sum_{n\in I_L}|(G_2)_{0,n}|
 =\Theta_{a,b}\!\left(L^{-(2b+1)/4}\right).
\]
The reflection identity in \Cref{eq:hahn-connection-reflection} gives the corresponding estimate for \(G_1\) with \(b\) replaced by \(a\). Thus the sum for \(G_j\) is at least \(c_{a,b}L^{-(2\theta_j+1)/4}\) for some \(c_{a,b}>0\) and all sufficiently large \(L\).

Each \(V_k\) contributes at most one to the absolute sum of any row, since it is a contraction with at most one nonzero entry per row. The \(\ell_2\) norm of row zero of \(G_j-\widetilde G_j\) is at most \(\eta\). The triangle inequality and Cauchy--Schwarz therefore give
\[
 \sum_{k=1}^K|\lambda_k|
 \ge \sum_{n\in I_L}|(\widetilde G_j)_{0,n}|
 \ge \sum_{n\in I_L}|(G_j)_{0,n}|-\sqrt{|I_L|}\,\eta .
\]
Since \(|I_L|\le\sqrt L\), the error term is at most \(L^{1/4}\eta\). This proves the normalization bound and the stated consequence for \(\eta\le(c_{a,b}/2)L^{-(\theta_j+1)/2}\).
\end{proof}

For example, take \(a=0\), \(b=-\tfrac34\), and \(j=2\). At operator-norm error \(\eta=L^{-1/4}\), the error term is at most one, so the coefficient sum is \(\Omega(L^{1/8})\).

%% file: hahn_spin_appendix.tex
\section{Kravchuk and Clebsch--Gordan circuits}\label{app:hahn-spin}

We first prove the quantum Kravchuk transform theorem (\Cref{thm:imported-qkt}). For the Clebsch--Gordan circuit, we then implement spin rotations and lowest-weight preparation, analyze the success probability of the spin-record procedure, and prove the product- and coupled-basis circuit bounds used in \Cref{sec:cg-circuit-construction}.

\subsection{Proof of the quantum Kravchuk transform theorem}\label{sec:qkt-proof}
\begin{proof}[Proof of \Cref{thm:imported-qkt}]
Use Guan and Katiyar's circuit~\cite[Algorithm~1]{guan} at total occupation \(K\), encoding \(\ket k\) as \(\ket{K-k}\ket k\) by reversible subtraction. Let \(R_K\) be the matrix of its oscillator rotation \(e^{i\pi\hat S/2}\) in this ordered basis.

With \(N=K\) in the generating function and normalization of~\cite[Eqs.~(12) and (15)]{guan}, the binomial sum in \Cref{sec:qkt-algorithm} gives \(\varphi_k(j)=(-1)^k(M_K)_{j,k}\) for their normalized functions. Thus their matrix \(L\) in~\cite[Eq.~(22)]{guan} is \(P_K^2M_K\) by symmetry of \(M_K\), where \(P_K\ket k=(-i)^k\ket k\). Equating their phased transforms in~\cite[Eqs.~(25) and (58)]{guan} cancels the common scalar \(e^{-i\pi K/4}\) and gives \(R_K=P_K^3M_KP_K^\dagger\). Since \(P_K^3=P_K^\dagger\), we have \(M_K=P_KR_KP_K\). Each \(P_K\) uses at most two single-qubit Clifford gates.

Set \(\xi=\eta/8\) and use a common power-of-two grid \(M=\Theta(D+\log(D/\xi))\) with a sufficiently large constant. Apply the Hermite synthesis theorem~\cite[Theorem~3]{guan2026efficientquantumhermitetransform} with \(N=D\) and error \(\xi\) for each QHT. Let \(A\) be the unitary encoder through the two QHTs, extended by identity on mixer workspace. Let \(A_0\) be its restriction to initialized inputs and \(E\) the ideal sampled encoding with zero workspace. Since the single-QHT sampled map has norm at most \(1+\xi\), applying the error bound to the two tensor factors gives \(\|A_0-E\|\le(2+\xi)\xi\le3\xi\). The sampling and compilation bounds for the grid mixer \(G_M^\dagger\) on these registers~\cite[Lemmas~23--24, Eq.~(B.4)]{guan2026efficientquantumhermitetransform} give \(\|G_M^\dagger E-ER_K\|\le\xi\) and \(\|\bar G_M^\dagger-G_M^\dagger\|\le\xi\), including mixer workspace. Since \(A_0\) is an isometry,
\[
 \|\bar G_M^\dagger A_0-A_0R_K\|\le 2\|A_0-E\|+2\xi\le\eta .
\]
Applying \(A^\dagger\) and the exact phases gives the stated error bound for \(\bar M_{K,\eta}=P_K A^\dagger\bar G_M^\dagger A P_K\).

The two QHTs, their inverses, and the mixer use \(\widetilde O(B_D^3)\) gates and \(O(B_D^2)\) workspace qubits, including rotation synthesis~\cite[Theorem~3 and Lemma~23]{guan2026efficientquantumhermitetransform}. Subtraction and its inverse add \(O(\log D)\) gates and workspace qubits.
\end{proof}

\subsection{Spin rotations and lowest-weight preparation}
We establish the circuit ingredients for \Cref{thm:hahn-clebsch-gordan} using the spin conventions of \Cref{lem:hahn-spin-basis}. The product and coupled label spaces \(\mathcal H_s,\mathcal H_t\) are as in \Cref{sec:cg-circuit-construction}. Both bases retain the doubled local spin labels \(K_i=2j_i\).

\begin{lemma}[Spin rotations]\label{lem:hahn-spin-rotations}
Let \(D\ge0\) be an integer, \(0<\eta<1/10\), and \(b_\eta=\lceil\log_2((D+2)/\eta)\rceil\). An angle label \(\omega=(\alpha,\beta,\gamma)\) stores \(O(b_\eta)\)-bit Euler angles modulo \(4\pi\). On a spin-\(j\) register, set
\[
 R_j(\omega)=e^{-i\alpha J_z^{(j)}}e^{-i\beta J_y^{(j)}}
                   e^{-i\gamma J_z^{(j)}} .
\]
Let \(R_t(\omega)\) apply \(R_j(\omega)\) in each coupled sector, preserving \(K_1,K_2,j\), and let \(R_s(\omega)\) apply \(R_{K_1/2}(\omega)\otimes R_{K_2/2}(\omega)\) in each product sector.

For each \(\nu\in\{s,t\}\), there is a circuit \(\bar R_\nu\) such that, for every normalized input \(\ket\Psi=\sum_\omega\ket\omega\ket{\psi_\omega}\) with spin labels in \(\mathcal H_\nu\),
\[
 \left\|
 \bar R_\nu(\ket\Psi\ket0_W)
 -\left(\sum_\omega\ket\omega R_\nu(\omega)\ket{\psi_\omega}\right)
   \ket0_W
 \right\|_2\le\eta .
\]
Each circuit uses \(\widetilde O(b_\eta^3)\) gates and \(\widetilde O(b_\eta^2)\) ancilla qubits.
\end{lemma}
\begin{proof}
If $D=0$, the only spin is $j=0$, so the identity circuit implements every rotation exactly. Assume $D\ge1$. Write $J_x=(J_++J_-)/2$ and $J_y=(J_+-J_-)/(2i)$. Encode $\ket{j,m}$ as the two occupations $\ket{j+m,j-m}$ by reversible arithmetic. The number operators give $J_z=(N_1-N_2)/2$, and the operator $(a_1^\dagger a_2+a_2^\dagger a_1)/2$ has exactly the entries of $J_x$ on each space of fixed total occupation. Put $G=e^{-i\pi J_x/2}$. Since $G^\dagger J_zG=J_y$, a rotation in the $z,y,z$ convention equals
\[
 Z_z(\alpha)G^\dagger Z_z(\beta)G Z_z(\gamma),\qquad
 Z_z(\theta)=e^{-i\theta J_z}.
\]
Compute the diagonal phases by binary products. Store angles modulo $4\pi$, preserving the sign of a $2\pi$ rotation for half-integer spins. A perturbation $\xi$ of any angle costs at most $D\xi/2$ in operator norm. On the product space the same bound follows from $K_1+K_2\le D$.

Use the fixed oscillator mixer in Guan and Katiyar's Kravchuk construction~\cite[Algorithm~1]{guan}. We use the mixer before the Kravchuk phase corrections. Apply the Hermite synthesis theorem and the finite-grid mixer bounds of Guan, Katiyar, and Luo~\cite[Theorem~3 and Lemmas~23--24]{guan2026efficientquantumhermitetransform}. Take two identical Hermite transforms with cutoff $D+1$, error $\xi$ per coordinate and a common power-of-two grid of size
\[
 M=\Theta\bigl(D+1+\log((D+1)/\xi)\bigr)
\]
with a sufficiently large constant. Write $F$ for this circuit, $F_0$ for its restriction to initialized inputs, and $E$ for ideal sampling with zero ancillas. The one-coordinate synthesis circuit is isometric on initialized inputs. Its error bound gives norm at most $1+\xi$ for the one-coordinate sampling map. Expanding the tensor product gives $\norm{F_0-E}\le 2\xi+\xi^2$.

In their sampling estimate~\cite[Eq.~(B.3)]{guan2026efficientquantumhermitetransform}, take the total occupation cutoff to be $D$. The estimate applies to both $G$ and $G^\dagger$ on the span of the occupation labels $r+s\le D$. For the mixer in~\cite[Eq.~(B.4)]{guan2026efficientquantumhermitetransform}, split the position shear into four equal commuting factors and each momentum shear into three. Each coefficient then has magnitude at most $1/(2e)$, as in the single-shear error estimate used there. Take the grid error at most $\xi$ and the circuit error at most $\xi/2$. As $\norm E\le(1+\xi)^2<2$, we get
\[
 \norm{\bar G_M F_0-F_0G}
 \le 2\norm{F_0-E}+\norm{\bar G_M E-EG}
 \le 2(2\xi+\xi^2)+2\xi .
\]
Choose the angle precision for the diagonal phases separately as \(O(\eta/(D+1))\). Taking \(\xi\) a sufficiently small constant multiple of \(\eta\) and applying \(F^\dagger\) gives the single-spin circuit. The common grid and cutoff give the same bound on superpositions of spin labels. The circuit preserves the angle register, so the joint error is bounded by the maximum over its angle labels.

On product inputs, use the single-spin circuit on each spin register with the same angle controls and tolerance \(\eta/2\) per call. The triangle inequality gives joint error at most \(\eta\), with a constant number of Hermite transforms and fixed mixers. The diagonal phases use reversible fixed-point multiplication and single-qubit phases controlled by the bits of the product. The cited circuits count two-qubit gates. On $w$ wires with $g$ two-qubit gates, merge one-qubit gates along each wire between consecutive two-qubit gates. This leaves at most $2g+w$ one-qubit gates and preserves the claimed asymptotic bound.
\end{proof}

We use the projector \(\Pi\) from \Cref{sec:hahn-spin} and the circuit-block convention of \Cref{sec:cg-circuit-construction}.

\begin{lemma}[Lowest-weight preparation]\label{lem:hahn-lowest-weight-circuit}
With $b_\eta=\lceil\log_2((D+2)/\eta)\rceil$ and $0<\eta<1/10$, there is a circuit whose block approximates $C^\dagger$ on initialized coupled inputs with $m=-j$ to operator-norm error at most $\eta$. The success space consists of the product labels, the fixed success flag, and zero work qubits. The reverse circuit has a block within $\eta$ of $\Pi C$ when the input and success spaces are interchanged. The circuit uses $\widetilde O(b_\eta^3)$ gates and $\widetilde O(b_\eta^2)$ ancilla qubits.
\end{lemma}
\begin{proof}
Reject $m\ne-j$. For $m=-j$ use the probabilities $\pi_h$ in \Cref{eq:hahn-spin-seed}. Put $A_i=K_i-h$. The ratio of successive probabilities is
\[
 \frac{\pi_h(x+1)}{\pi_h(x)}
 =\frac{h-x}{K_1-x}\left(1+\frac{A_2}{x+1}\right),
 \qquad 0\le x<h.
\]
Each factor is nonincreasing in $x$. The ratio is at least one exactly when $(x+1)(A_1+A_2)\le(h+1)A_2$. Thus a mode is
\[
 z=\min\{h,\lfloor(h+1)A_2/(A_1+A_2)\rfloor\},
\]
with $z=0$ if both $A_i$ vanish. Approximate $-\log_2\pi_h(z)$ to within $1/16$ by $\ell$ and set $W=2^{1+\lceil\ell+1/16\rceil}$. Then $2\le W\pi_h(z)\le4\cdot2^{1/8}$ and $W\le5(h+1)$.

\emph{Probability bound.} On either side, if $z\pm W$ is in the support, monotonicity gives $\pi_h(z\pm W)\le1/(W+1)\le\pi_h(z)/2$. Log concavity makes every later ratio over $W$ steps at most this first ratio. Consequently, for $k\ge0$ and $0\le r<W$,
\[
 \pi_h(z\pm(kW+r))\le 2^{-k}\pi_h(z).
\]
Choose a sign uniformly, $k$ with probability $2^{-k-1}$, and $r$ uniformly on $0,\ldots,W-1$. Reject the second copy of $z$ and labels outside $[0,h]$. Each valid label $x$ has proposal probability $q(x)=2^{-k}/(4W)$, so $\pi_h(x)/q(x)\le4W\pi_h(z)<18$. Put $s=\sin(\pi/14)$ and use a flag with success amplitude
\[
 (-1)^x s\sqrt{\pi_h(x)/q(x)}.
\]
This amplitude is valid since $18s^2<1$. It gives the coefficient $(-1)^x s\sqrt{\pi_h(x)}$ on the accepted branch.

\emph{Finite registers and error.} Set $\zeta=\eta/14$ and take \(k_{\max}=\lceil 2\log_2(2/\zeta)\rceil\). Prepare \(k_{\max}\) bits in a uniform superposition and compute the position \(k\) of the first one, counting from zero. Reject the all-zero string. Conditional on \(k<k_{\max}\), the bits after the first one are still in a uniform superposition. Apply Hadamards to those bits and erase the bits up to and including the first one using \(k\). This produces the stated probabilities for \(k<k_{\max}\). The omitted squared norm is at most \(\sum_{k\ge k_{\max}}2^{-k-1}=2^{-k_{\max}}\) because every acceptance probability is at most one. On success, recover the sign, $k,r$ from $x,z,W$ and use those values to erase the proposal registers. Uncompute $z,W$ and replace the spin labels by $\ket{x,h-x}$, using their sum to erase $h$ and hence $j$. Distinct $h$ have disjoint outputs, so truncation costs at most $\zeta/2$ in operator norm.

Use the same deterministic computation of $W$ for preparation and erasure. For valid proposals, compute the log of the flag probability as $2\log s+\log\pi_h(x)-\log q(x)$. Write the binomial terms as differences of log-factorials and apply \Cref{lem:positive-log-gamma-arithmetic} with integer arguments. Exponentiate, clip to $[0,1]$, and set values below the required precision to zero. Compute the resulting probability to absolute error $O(\zeta^4)$, take the square root, and use \Cref{lem:success-amplitude-angle} to implement the flag to error at most $\zeta/2$. All arithmetic uses $O(b_\eta)$ bits per word. The log-factorials have magnitude $O((D+1)\log(D+2))$, and the proposal uses $k=O(\log(1/\eta))$ on the accepted labels. The log-gamma and angle computations therefore have the stated costs. Uncomputing the flag arithmetic gives labelwise errors that combine by taking their maximum in operator norm. The resulting circuit $U_{\rm prep}$ has block error at most $\zeta$ relative to $sC^\dagger$ on the initialized $m=-j$ inputs.

\emph{Amplification.} Let $P_{\rm in}$ project onto the valid initialized coupled labels with $m=-j$, and let $P_{\rm out}$ project onto the product labels with the success flag fixed and zero work qubits. Apply
\[
 \bigl[U_{\rm prep}(2P_{\rm in}-I)U_{\rm prep}^\dagger
           (I-2P_{\rm out})\bigr]^3 U_{\rm prep}.
\]
On each ideal singular pair the three iterations give success amplitude $\sin(7\arcsin s)=1$. The sign of the input reflection makes this amplitude positive. Since $C^\dagger$ is an isometry on the lowest-weight input space, the robust amplification bound of~\cite[Theorem~28]{gslw} gives block error at most $14\zeta=\eta$. Taking the adjoint interchanges the two spaces and preserves this error. The seven calls use the same registers. The reflections test label validity, the flag, and the required zero registers with reversible comparisons and reusable scratch, so the stated gate and ancilla bounds follow.
\end{proof}
\subsection{A common map to the lowest weights}
\label{sec:hahn-spin-records}
\noindent To use \Cref{lem:hahn-lowest-weight-circuit} on general inputs, we first rotate a state toward a lowest weight. The rotations depend on recorded values of the spin components. We keep the records coherent so that the change of basis can later be undone on the entire output.

\paragraph{Spin records.} Define isometries $V_s,V_t$ by the same operations in the product and coupled bases. Each recording uses a fresh pointer. To record a component $2J_i$, rotate the chosen axis to the $z$ axis, add the eigenvalue of $2J_z$ to the pointer, then undo the rotation. On $\mathcal H_s$ add the two doubled local eigenvalues without retaining them separately. Since each eigenvalue has magnitude at most $D$ and $w\le16\sqrt{D}$, $O(\log(D+2))$ signed bits suffice without wraparound. A leading-bit calculation gives $w$ in step~1. To prepare each uniform pointer in step~3, use Hadamards on the low bits of a zero register and subtract $w$. Uncompute $w$ after the additions.

\begin{enumerate}
\setlength{\itemsep}{3pt}
\item Prepare two uniform bits and use them to choose $i=x,y,z$ with probabilities $1/4,1/4,1/2$, retaining both bits. Record $2J_i$ in an initially zero pointer with output $z_0$. Compute
\[
 w=8\cdot 2^{\lceil\log_4\max(1,|z_0|)\rceil}.
\]
\item Apply a rotation $g$ with three fresh independent Euler labels. Each is uniform over $2\pi l/Q$, $0\le l<Q$, for the smallest power of two $Q>D$. Keep the labels.
\item For $i=x,y,z$ in this order, prepare a uniform pointer on $-w,\ldots,w-1$ and add the eigenvalue of $2J_i$. Write $y=(y_x,y_y,y_z)$ for the three resulting records.
\item Rotate the direction $y/|y|$ to the negative $z$ axis. Use the identity at $y=0$. On both spaces choose exactly the same rotation, including the lift to the spin representation.
\end{enumerate}
\noindent The rotations and pointer additions in one basis are conjugates by $C$ of those in the other basis. For the additions this follows from the spectral decomposition of the same total component. All later controls depend only on the retained records. Hence
\begin{equation}\label{eq:hahn-spin-record-intertwining}
 (C\otimes I)V_s=V_t C .
\end{equation}
In particular $V_s$ uses only local rotations, arithmetic, and the classical cutoff $D$.

\begin{lemma}[Width of the spin records]\label{lem:hahn-spin-record-width}
In any spin sector $d=2j\ge1$, step 1 gives $4\sqrt d\le w\le16\sqrt d$ with probability at least $1/5$ on every input state.
\end{lemma}
\begin{proof}
For $X=z_0$ the second moment is
\[
 \mathbb E X^2=\langle J_x^2+J_y^2+2J_z^2\rangle
 \ge j(j+1)=d(d+2)/4 .
\]
Write $p=\Pr(|X|\ge d/4)$. Since $|X|\le d$, we have $1/4\le p+(1-p)/16$, so $p\ge1/5$. On this event $\sqrt d/2\le\sqrt{|X|}\le\sqrt d$. Rounding the square root up to a power of two proves the claim.
\end{proof}
\begin{proof}[Proof of \Cref{lem:hahn-lowest-weight-probability}]
The first recording can change the input state in each branch, so we bound the success probability uniformly over the states at the selected width. Fix $d=2j\ge1$ and any record in \Cref{lem:hahn-spin-record-width} with $4\sqrt d\le w\le16\sqrt d$. First omit the rotation in step 2. Let $P_i(y_i)$ project onto eigenvalues $\lambda$ of $2J_i$ with $-w\le y_i-\lambda<w$. Translation of the uniform pointer gives the amplitude map $P_i(y_i)/\sqrt{2w}$. Thus the three records act by
\[
 K_y=(2w)^{-3/2}P_z(y_z)P_y(y_y)P_x(y_x).
\]
Write $\ket{\chi_y}$ for the inverse final rotation of $\ket{j,-j}$. The probability of success on a state $\ket\phi$ is $\sum_y|\bra{\chi_y}K_y\ket\phi|^2$. The associated positive operator $E_j=\sum_y K_y^\dagger\ket{\chi_y}\bra{\chi_y}K_y$ satisfies
\begin{equation}\label{eq:hahn-spin-trace}
 \operatorname{tr} E_j=(2w)^{-3}\sum_{y\in\mathbb Z^3}
 \norm{P_x(y_x)P_y(y_y)P_z(y_z)\ket{\chi_y}}_2^2 .
\end{equation}
The reversed order comes from $K_y^\dagger$. 

\emph{A lower bound on the trace.} Consider the lattice shell
\[
 \mathcal S=\{y\in\mathbb Z^3:\bigl|\|y\|_2-d\bigr|\le w/4\}.
\]
For nonzero $y\in\mathcal S$, $\ket{\chi_y}$ is a tensor product of $d$ spin-$1/2$ states pointing along $\hat y=y/\|y\|_2$ in the symmetric tensor representation. At $y=0$ the final rotation is the identity, so take $\hat y=-e_z$ for the state $\ket{\chi_0}=\ket{j,-j}$. In either case $|y_i-d\hat y_i|\le w/4$. Measuring $2J_i$ in $\ket{\chi_y}$ gives a sum of $d$ independent variables in $\{-1,1\}$ with mean sum $d\hat y_i$. Outside the projection window, the sum differs from this mean by at least $3w/4$. Hoeffding's inequality gives, with $q=2e^{-9/2}$,
\[
 \norm{(I-P_i(y_i))\ket{\chi_y}}_2^2
 \le 2e^{-9w^2/(32d)}\le q .
\]
Apply $P_z,P_y,P_x$ in that order. Before the $k$th projection the vector differs from $\ket{\chi_y}$ by at most $(k-1)\sqrt q$, by telescoping and contraction. The norm removed by that projection is at most $k\sqrt q$. Orthogonality of the retained and removed parts therefore gives
\[
 \norm{P_x(y_x)P_y(y_y)P_z(y_z)\ket{\chi_y}}_2^2
 \ge 1-14q>2/3 .
\]

Set $r=w/4-\sqrt3/2\ge w/8$, using $w\ge8$. Nearest-integer rounding sends every point with radius between $\max\{0,d-r\}$ and $d+r$ to a lattice point in $\mathcal S$. Unit cubes centered at those lattice points thus cover this annulus. For $r\le d$, $(d+r)^3-(d-r)^3\ge6d^2r$. For $r\ge d$, $(d+r)^3\ge8(dr)^{3/2}\ge8d^2r$. The annulus volume is therefore at least $8\pi d^2r$, so $|\mathcal S|\ge\pi d^2w$. Substituting into \Cref{eq:hahn-spin-trace} gives $\operatorname{tr} E_j\ge\pi d^2/(12w^2)$.

\emph{From the trace to every input.} The average of $g^\dagger E_jg$ in step 2 equals the continuous average over the three full periods. Conjugation by a single Euler rotation has frequencies given by differences of the eigenvalues of its spin component. In this sector those differences are integers of magnitude at most $d<Q$. Averaging over $Q$ equispaced angles removes exactly the nonzero frequencies for each of the three rotations. For a middle angle $\beta=2\pi-\vartheta$ with $0\le\vartheta\le\pi$, the conjugation is the same as that at middle angle $\vartheta$ after shifting the two outer angles by $\pi$ and $-\pi$, respectively. Indeed $R_y(-\vartheta)=R_z(\pi)R_y(\vartheta)R_z(-\pi)$ and a full spin rotation contributes only the scalar $(-1)^d$. The outer angles remain uniform under these shifts. Thus the middle-angle density after folding is $1/\pi$ on $[0,\pi]$, which is at least $2/\pi$ times the Haar density $\sin(\beta)/2$. Schur's lemma gives
\[
 \mathbb E_g[g^\dagger E_jg]
 \succeq\frac{2\operatorname{tr} E_j}{\pi(d+1)}I
 \succeq\frac{d^2}{6w^2(d+1)}I
 \succeq\frac{1}{3072}I .
\]
The good records have probability at least $1/5$. Distinct records and spin sectors are orthogonal, and spin zero always succeeds. Summing squared norms gives the bound $1/15360$.
\end{proof}
\subsection{Proofs of the circuit lemmas}\label{sec:cg-spin-record-precision}

\begin{lemma}[Spin-record circuits]\label{lem:hahn-spin-record-circuit}
Let \(D\ge1\) and \(0<\tau<1/10\), and use \(b_\tau\) from \Cref{sec:cg-circuit-construction}. For each \(\nu\in\{s,t\}\), there is a circuit \(\bar V_\nu\) such that, for every input state \(\ket\psi\in\mathcal H_\nu\),
\[
 \left\|\bar V_\nu(\ket\psi\ket0_{\rm rec}\ket0_W)
           -(V_\nu\ket\psi)\ket0_W\right\|_2\le\tau/2 .
\]
Here \(V_\nu\) is the isometry of \Cref{sec:hahn-spin-records}, \({\rm rec}\) holds its spin records, and \(W\) holds temporary qubits. Each circuit uses \(\widetilde O(b_\tau^3)\) gates and \(\widetilde O(b_\tau^2)\) ancilla qubits, including the record register.
\end{lemma}
\begin{proof}
The operations defining \(V_s,V_t\) use a constant number of spin rotations and pointer additions. The additions and pointer preparations use reversible arithmetic on \(O(b_\tau)\)-bit registers. For the final rotation, compute the azimuth \(\phi\) and polar angle \(\theta\) of the nonzero record \(y\) and apply \(e^{-i(\pi-\theta)J_y}e^{i\phi J_z}\). Use the identity when \(y=0\).

The angles use square roots and arctangents. For each arctangent, divide the smaller absolute coordinate by the larger and use the half-angle reduction to bring the ratio to at most \(\sqrt2-1\). Determine the quadrant by sign tests and handle zero coordinates separately. Nonzero record lengths are at least one, and the Taylor series uses \(O(b_\tau)\) terms on \(O(b_\tau)\)-bit words, including guard bits. Uncompute the width and the calculated angles from the retained records after their last use.

The angle sensitivity in \Cref{lem:hahn-spin-rotations} allows angle error at most a sufficiently small constant times \(\tau/(D+1)\). Use a sufficiently small constant fraction of \(\tau\) as the circuit tolerance for each rotation. Telescoping over the constant number of rotations gives total error at most \(\tau/2\) on initialized inputs. The rotations and reversible arithmetic have the stated costs, and the retained records use \(O(\log(D+2))\) qubits.
\end{proof}

\begin{proof}[Proof of \Cref{lem:hahn-cg-product-circuit}]
Apply \(\bar V_s\) from \Cref{lem:hahn-spin-record-circuit}. Initialize the preparation workspace to its forward success layout and reverse the amplified preparation of \Cref{lem:hahn-lowest-weight-circuit} at block error \(\tau/2\), preserving the spin records. The success test selects \(m=-j\) and the forward initialization of the preparation workspace. On this subspace the ideal block of the reversed preparation is \(\Pi C\). With the spin records retained, composing this block with \(V_s\) gives \(B_s\) in \Cref{lem:hahn-cg-factorization}. The block of the reversed preparation is a contraction, so replacing \(V_s\) by its approximation contributes at most \(\tau/2\) to the block error. Replacing the ideal preparation block contributes at most \(\tau/2\) more. The two circuit bounds give the claimed costs.
\end{proof}

\begin{proof}[Proof of \Cref{lem:hahn-cg-coupled-circuit}]
Apply \(\bar V_t\) from \Cref{lem:hahn-spin-record-circuit}. Pad and relabel the registers to match the common success layout \(E\) of \Cref{lem:hahn-cg-product-circuit}. The success test selects \(m=-j\) with zero work qubits, giving the ideal block \((\Pi\otimes I_{\rm rec})V_t=B_t\). Selecting the success subspace is a contraction, so the block error is at most \(\tau/2\). The spin-record circuit and the padding and relabeling give the stated gate and ancilla bounds.
\end{proof}

%% file: jacobi_cutoff_appendix.tex
\section{Proofs for Jacobi transforms on equispaced grids}
\label{app:jacobi-cutoff}

We first prove the Hahn--Jacobi beta-average identity and explain the endpoint offsets. We then bound the sampling error and use the weighted-cell isometry \(J_M\) to compare the samples with continuum Jacobi synthesis. Finally, we prove the offset and diagonal-rotation bounds in \Cref{lem:jacobi-flag-rotation}.

\subsection{Beta averages and the Hahn--Jacobi connection}
\label{app:jacobi-beta-average-proof}
We match our beta averages to the posterior polynomials of Griffiths and Span\`o and use their squared-norm formula to obtain the multiplier in \Cref{lem:jacobi-channel}. Throughout, $q_j$, $\widehat Q_n$, $p_n$, and $A_n$ are as in \Cref{sec:jacobi-algebra}.

\begin{proof}[Proof of Lemma~\ref{lem:jacobi-channel}]
For $n=0$, the normalized constants $p_0$ and $\widehat Q_0$ equal $1$, so $A_0(j)=\sigma_0=1$, including when $L=0$.

For $1\le n\le L$, apply Griffiths and Span\`o's posterior averaging formula~\cite[Eq.~(3.1)]{griffithsspano2013} with
\[
 d=2,\qquad N=L,\qquad \boldsymbol\alpha=(a+1,b+1),\qquad
 \boldsymbol r=(j,L-j),\qquad \boldsymbol x=(t,1-t).
\]
In these coordinates the Dirichlet density~\cite[Definition~1.1(i)]{griffithsspano2013} reduces to $w_{\rm J}(t)$, so take $Q_n^\circ(t,1-t)=p_n(t)$. The posterior parameters $\boldsymbol\alpha+\boldsymbol r$ are $(j+a+1,L-j+b+1)$, which gives $A_n(j)$ in \Cref{eq:jacobi-beta-average}. The count mass at $(j,L-j)$ in \cite[Eq.~(1.12)]{griffithsspano2013} is the beta--binomial probability $q_j$ in \Cref{eq:jacobi-beta-binomial}. The posterior averages are orthogonal under these weights. Substituting $|\boldsymbol\alpha|=a+b+2$ and $(N)_{[n]}=n!\binom Ln$ into the squared-norm formula~\cite[Eq.~(3.2)]{griffithsspano2013} gives
\[
 \sum_{j=0}^L q_j A_n(j)^2=\frac{n!\binom Ln}{(L+a+b+2)_n}.
\]

By \Cref{eq:beta-function},
\[
 \int_0^1 t^k\,D_{j+a+1,L-j+b+1}(dt)
 =\frac{\operatorname{Beta}(j+a+1+k,L-j+b+1)}
        {\operatorname{Beta}(j+a+1,L-j+b+1)}
 =\frac{(j+a+1)_k}{(L+a+b+2)_k}.
\]
The last numerator is monic of degree $k$ in $j$. Thus $A_n$ has degree $n$, with leading coefficient equal to that of $p_n$ divided by $(L+a+b+2)_n$. The polynomials $A_0,\ldots,A_{n-1}$ span the polynomials of degree less than $n$, so orthogonality and the squared norm give $A_n=\pm\sigma_n\widehat Q_n$. Both $p_n$ and $\widehat Q_n$ are positive at zero and have $n$ interior zeros~\cite[Sec.~18.2(vi)]{dlmf}, so both leading coefficients have sign $(-1)^n$. Since $(L+a+b+2)_n>0$, $A_n$ has the same leading sign, giving the positive multiplier.
\end{proof}

\subsection{Choosing the endpoint offsets}
\label{app:jacobi-offset-choice}
Let $Z=\operatorname{Beta}(a+1,b+1)$ be the normalizing constant in \Cref{eq:jacobi-weight}. For $x>0$, define the model density $g_x(y)=xy^{x-1}$ on $[0,1]$. Writing $y=t$ at the left endpoint and $y=1-t$ at the right gives
\[
 w_{\rm J}(y)=\frac{(1-y)^b}{(a+1)Z}\,g_{a+1}(y),\qquad
 w_{\rm J}(1-y)=\frac{(1-y)^a}{(b+1)Z}\,g_{b+1}(y).
\]
The factors multiplying the model densities approach positive constants as $y\downarrow0$. We therefore use $g_{a+1}$ to choose the left offset and $g_{b+1}$ to choose the right offset. For either model $g_x$, the first trial-grid cell has mass
\[
 \int_0^{1/M} g_x(y)\,dy=M^{-x}.
\]
For fixed $M$ this mass approaches one as $x$ decreases to zero, while the sum of the midpoint samples, weighted by $1/M$, approaches zero. This is why the sample nearest a singular endpoint may need to lie closer than half a grid spacing from it.

For a trial offset $r\in(0,\tfrac12]$, the sampled mass is
\[
 Q_{M,x}(r)=\frac1M\sum_{j=0}^{M-1}g_x((j+r)/M)
           =xM^{-x}\sum_{j=0}^{M-1}(j+r)^{x-1}.
\]
This is the squared norm of the weighted sample vector of the degree-zero polynomial, which is the constant one for $g_x$. For $0<x\le\tfrac12$, we choose $r_M(x)$ by requiring $Q_{M,x}(r_M(x))=1$, or equivalently
\begin{equation}\label{eq:jacobi-offset-calibration}
 \sum_{j=0}^{M-1}(j+r_M(x))^{x-1}=\frac{M^x}{x}.
\end{equation}
The midpoint sum is strictly below one by convexity of $g_x$. The sum is continuous and strictly decreasing in $r$, and its first term diverges as $r$ decreases to zero. Thus this equation determines a unique $r_M(x)\in(0,\tfrac12)$.

Sidi~\cite[Theorem~3.2]{sidi2004endpoint} gives an error expansion for the offset trapezoidal rule. Apply it to $y^{x-1}$ on $[0,1]$ with spacing $1/M$ and offset $r$, and multiply by $x$ to obtain
\[
 Q_{M,x}(r)-1=xM^{-x}\zeta(1-x,r)+O_{x,r}(M^{-1})
\]
for fixed $0<x<1$ and $r\in(0,\tfrac12]$, where $\zeta$ is the Hurwitz zeta function. The calibration in \Cref{eq:jacobi-offset-calibration} sets the full error to zero at the chosen $M$.

For \(\tfrac12\le x<1\) and \(r\in[\tfrac14,\tfrac12]\), the first-cell error is \(M^{-x}|xr^{x-1}-1|\le M^{-x}\), since \(0<xr^{x-1}\le2\). On the remaining cells, \(g_x\) decreases, so the sampled mass and the integral lie between the left and right rectangle sums. These sums differ by \((g_x(1/M)-g_x(1))/M\le M^{-x}\). Hence
\[
 |Q_{M,x}(r)-1|\le2M^{-x}\le2M^{-1/2}.
\]
At \(x=\tfrac12\), the comparison
\[
 \int_j^{j+1}y^{-1/2}\,dy
 =\frac{2}{\sqrt{j+1}+\sqrt j}
 \le (j+\tfrac14)^{-1/2}
 \qquad (j\ge0)
\]
gives \(r_M(\tfrac12)\ge\tfrac14\) by summing and using monotonicity in \(r\). At \(x=1\) the density is constant, and for \(x>1\) it is bounded and increasing, so the midpoint error is at most \(x/M\). We use the midpoint offset for \(x\ge1\) and interpolate linearly from \(r_M(\tfrac12)\) to \(\tfrac12\) on \(\tfrac12<x<1\). The interpolated offset stays in \([\tfrac14,\tfrac12]\), where the \(2M^{-1/2}\) bound applies.

On the combined grid in \Cref{eq:jacobi-shifted-grid}, \(dt_j=j+s_M(a+1)\) and \(d(1-t_j)=M-1-j+s_M(b+1)\). Using the spacing \(1/d\) and reversing the order at the right endpoint gives sampled model mass
\[
 \frac{1}{d}\sum_{j=0}^{M-1} g_x\!\left(\frac{j+s_M(x)}d\right)
 =\left(\frac Md\right)^x Q_{M,x}(s_M(x))
\]
with \(x=a+1\) at the left and \(x=b+1\) at the right. In the calibrated range \(0<x\le\tfrac12\), \(Q_{M,x}(s_M(x))=1\). Since \(M-1<d\le M\) and \(M\ge2\), the combined-grid mass lies between \(1\) and \(1+1/(M-1)\). The approximation bounds for the full Jacobi weight are proved in \Cref{app:jacobi-shifted-approximation}.

\begin{lemma}[Endpoint offset bound]\label{lem:jacobi-offset-bound}
For $0<x<1$, the offset satisfies $x/3\le s_M(x)\le1/2$.
\end{lemma}
\begin{proof}
For $0<x\le1/2$, let $r=r_M(x)$. The summands in \Cref{eq:jacobi-offset-calibration} decrease with the index. Bounding the sum over $1\le j<M$ below by $\int_{1+r}^{M+r} y^{x-1}\,dy$ gives
\[
 r^{x-1}
 \le \frac{M^x-(M+r)^x+(1+r)^x}{x}
 \le \frac{(1+r)^x}{x}.
\]
Consequently $r\ge x\,x^{x/(1-x)}(3/2)^{-x/(1-x)}\ge x/3$. Here $x^{x/(1-x)}$ decreases to $1/2$ on $(0,1/2]$, as follows by differentiating its logarithm. The linear interpolation in $s_M$ preserves the lower bound for $1/2<x<1$.
\end{proof}

\subsection{Approximation on the grid with endpoint offsets}
\label{app:jacobi-shifted-approximation}

Use $A,\delta,T,S$ and $M=L+1$ as in \Cref{sec:jacobi-implementation}. Set $\alpha=a+1$, $\beta=b+1$, and $u=S/\sqrt M$. In particular $u\le\epsilon/2^{16}$ and $M\ge\max\{N,1800,100(A+4)^2\}$.

Write $\|f\|_w^2=\int_0^1 w_{\rm J}(t)|f(t)|^2\,dt$.

\begin{lemma}[Weighted derivative bound]\label{lem:jacobi-weighted-derivative}
For every polynomial $f$ of degree less than $N$ and every integer $k\ge0$,
\[
 \|f^{(k)}\|_w\le(3S)^k\|f\|_w.
\]
\end{lemma}
\begin{proof}
Put $v(t)=t(1-t)$ and $\mathcal E(g)=\int_0^1 v w_{\rm J}|g'|^2$. The operator $-(v w_{\rm J}g')'/w_{\rm J}$ is symmetric on polynomials by integration by parts, since $v w_{\rm J}$ vanishes at both endpoints. The shifted Jacobi differential equation \cite[Table~18.8.1]{dlmf} gives eigenvalues $n(n+\alpha+\beta-1)$ on $p_n$. Hence $\mathcal E(g)\le T^2\|g\|_w^2$ for $\deg g<N$.

Put \(m_0=\|g\|_w^2\) and \(m_1=\int_0^1 v w_{\rm J}|g|^2\). Since $(v w_{\rm J})'=(\alpha-(\alpha+\beta)t)w_{\rm J}$ and
\[
 (\alpha-(\alpha+\beta)t)(1-2t)
 =\alpha(1-t)+\beta t-2(\alpha+\beta)v(t),
\]
integration by parts against $(1-2t)|g|^2$ gives
\[
 \delta m_0\le 2(1+\alpha+\beta)m_1+2\sqrt{m_1\mathcal E(g)}
 \le 3T\sqrt{m_0m_1}.
\]
The first inequality uses $\alpha,\beta\ge\delta$ and Cauchy--Schwarz for the derivative of $|g|^2$. For the second, \(m_1\le m_0/4\) and \(1+\alpha+\beta\le T\). Taking $g=f'$ gives $\|f'\|_w\le (3T/\delta)\sqrt{\mathcal E(f)}\le 3S\|f\|_w$. Iteration proves the result.
\end{proof}

\begin{proof}[Proof of \Cref{lem:jacobi-diagonal-average}]
\emph{Diagonal norm.} Set $\zeta=\alpha+\beta-1$. Substituting the beta--binomial probabilities from \Cref{eq:jacobi-beta-binomial} gives
\begin{equation}\label{eq:jacobi-diagonal-gamma}
 D_{jj}^2=\frac{\Gamma(M+\zeta)}{\Gamma(M)d^\zeta}\,
 G_\alpha(j)G_\beta(L-j),
 \qquad
 G_x(k)=\frac{(k+s_M(x))^{x-1}\Gamma(k+1)}{\Gamma(k+x)}.
\end{equation}
For a gamma random variable of shape $y$ and rate one, its moment of order $z>-y$ is $\Gamma(y+z)/\Gamma(y)$. If $\zeta>0$, monotonicity of moment norms and the gamma recurrence bound the first factor by
\[
 \left(\frac{M+\lceil\zeta\rceil-1}{d}\right)^\zeta
 \le e^{\zeta(\zeta+1)/(M-1)}\le1.1.
\]
For $-1<\zeta<0$, concavity of the power $-\zeta$ on the inverse gamma variable, whose mean is $1/(M-1)$, gives the bound $(d/(M-1))^{-\zeta}\le1.1$. For $\zeta=0$ the factor is one.

For $0<x<1$, concavity of the power $1-x$ at shape $k+x$ gives $G_x(k)\le((k+x)/(k+s_M(x)))^{1-x}$. For $k\ge1$, this is at most $e^{x(1-x)}\le e^{1/4}$. For $k=0$ and $1/2<x<1$, \Cref{lem:jacobi-offset-bound} gives $G_x(0)\le 3^{1-x}\le\sqrt3$. For $k=0$ and $x\le1/2$, the estimate on $r^{x-1}$ in the proof of \Cref{lem:jacobi-offset-bound} gives
\[
 G_x(0)\le \frac{(3/2)^x}{\Gamma(1+x)}
 \le (3/2)^x(1+x)^{1-x}\le\frac32.
\]
The second inequality uses concavity of the same power at shape $1+x$ and the last uses the weighted arithmetic--geometric mean inequality with $1+x\le3/2$.

For $1\le x\le2$, write $y=k+1$ and $z=x-1$. Concavity of the power $1-z$ at shape $y+z$ gives $\Gamma(y+1)/\Gamma(y+z)\le (y+z)^{1-z}$. Since $s_M(x)=1/2$,
\[
 G_x(k)\le
 \left(\frac{y-1/2}{y}\right)^z\left(1+\frac{z}{y}\right)^{1-z}
 \le e^{1/4}.
\]
For $x\ge2$, convexity of the power $x-1$ at shape $k+1$ gives $\Gamma(k+x)/\Gamma(k+1)\ge(k+1)^{x-1}$ and $G_x(k)\le1$. At most one of $j$ and $L-j$ is zero, so \Cref{eq:jacobi-diagonal-gamma} yields $\|D\|^2\le1.1\sqrt3\,e^{1/4}<1.57^2$.

\emph{Weighted beta-average error.} Use the pair $(X,Y)$ from \Cref{eq:jacobi-beta-binomial}. For a unit input $\ket c=\sum_{n<N}c_n\ket n$, set $f=\sum_{n<N}c_np_n$, so $\|f\|_w=1$. The $j$th component of $(U_{\rm J}-DK_{L,N})\ket c$ is $D_{jj}\sqrt{q_j}\,\mathbb E[f(t_X)-f(Y)\mid X=j]$ by \Cref{eq:jacobi-beta-average,eq:jacobi-diagonal-correction}. Conditional Jensen's inequality therefore gives
\[
 \|(U_{\rm J}-DK_{L,N})\ket c\|_2^2
 \le \|D\|^2\,\mathbb E|f(t_X)-f(Y)|^2 .
\]

Given $Y$, the variable $X$ is binomial with parameters $L,Y$. Integrating the Hoeffding tail $2e^{-2z^2/L}$ against $2k z^{2k-1}\,dz$ gives $\mathbb E[|X-LY|^{2k}\mid Y]\le 2k!(L/2)^k$ for $k\ge1$. Write $s_\alpha=s_M(\alpha)$ and $s_\beta=s_M(\beta)$. Since $d(t_X-Y)=(X-LY)+s_\alpha-(s_\alpha+s_\beta)Y$, the additional term has absolute value at most $1/2$. Minkowski's inequality and $d\ge L$ give
\[
 \bigl(\mathbb E[|t_X-Y|^{2k}\mid Y]\bigr)^{1/(2k)}
 \le (k!)^{1/(2k)}\frac{\sqrt L+1/2}{L}
 \le \frac{3(k!)^{1/(2k)}}{\sqrt M}.
\]
Expand $f(t_X)$ at $Y$. Applying the moment bound conditionally on $Y$ and using \Cref{lem:jacobi-weighted-derivative} gives
\[
 \bigl(\mathbb E|f(t_X)-f(Y)|^2\bigr)^{1/2}
 \le \sum_{k=1}^{N-1}\frac{(3/\sqrt M)^k}{\sqrt{k!}}\|f^{(k)}\|_w
 \le \sum_{k\ge1}(9u)^k
 \le 10u .
\]
The diagonal norm bound gives $\|D\|<2$, which proves the bound for all unit inputs. For $N=1$ the Taylor sum is empty.
\end{proof}

\paragraph{Weighted cells.} Let \(K=M/2\), which is an integer because \(M\) is a power of two greater than one. For \(x>0\), define
\[
 R_j(x)=\left(x\sum_{k=0}^{j-1}(k+s_M(x))^{x-1}\right)^{1/x},
 \qquad 0\le j\le K.
\]
Set
\[
 b_j=\frac{R_j(\alpha)}{2R_K(\alpha)},\qquad
 b_{M-j}=1-\frac{R_j(\beta)}{2R_K(\beta)}
 \qquad (0\le j\le K).
\]
Both formulas give \(b_K=1/2\). The sums defining \(R_j(x)\) strictly increase with \(j\), so the boundaries increase strictly from \(0\) to \(1\). Each cell \(I_j=[b_j,b_{j+1})\) therefore has positive Jacobi mass \(\mu_j=\int_{I_j}w_{\rm J}(t)\,dt\). Define \(J_M:\mathbb C^M\to L^2([0,1],dt)\) by
\begin{equation}\label{eq:jacobi-shifted-embedding}
 (J_M\ket j)(t)=\mathbf 1_{I_j}(t)\sqrt{w_{\rm J}(t)/\mu_j}.
\end{equation}
These functions have disjoint supports and unit norm, so \(J_M\) is an isometry.

\begin{proof}[Proof of \Cref{lem:jacobi-shifted-sampling}]
We first show $|R_j(x)-j|\le15\sqrt j$ for $j\ge1$. For $0<x\le1/2$, subtract the terms with $k\ge j$ from \Cref{eq:jacobi-offset-calibration}. Bounds on their sum by the integrals over $[j+s_M(x),M+s_M(x)]$ and $[j-1+s_M(x),M-1+s_M(x)]$ give $j-1+s_M(x)\le R_j(x)\le j+s_M(x)$. For $x\ge1$, comparison of the increasing power with the corresponding rectangle integrals gives the same inequalities. For $1/2<x<1$, separate the term $k=0$ and use $s_M(x)\ge1/6$ from \Cref{lem:jacobi-offset-bound}. Integral comparison gives $j^x-1\le R_j(x)^x\le j^x+\sqrt6$. The mean value theorem gives $(j^x-1)^{1/x}\ge j-2\sqrt j$, and $(j^x+3)^{1/x}\le(\sqrt j+3)^2$ since $2x\ge1$. These bounds imply $|R_j(x)-j|\le15\sqrt j$ in all cases.

Since $K\ge900$, we have $R_K\ge K/2$ and $|b_j-j/M|\le30/\sqrt K$ on both halves. Also $Mt_j-j=s_M(\alpha)+(1-s_M(\alpha)-s_M(\beta))t_j\in[0,1]$ by \Cref{eq:jacobi-shifted-grid}. Thus $|t-t_j|\le48/\sqrt M$ for $t\in I_j$. For $j<K$, the cell definition gives
\[
 \int_{I_j}t^{\alpha-1}\,dt
 =\left(\frac{d}{2R_K(\alpha)}\right)^\alpha
   \frac{t_j^{\alpha-1}}{d}.
\]
We have $M-1\le d\le M$ and $|\log(d/(2R_K(\alpha)))|\le45/\sqrt M$ by the bound on $R_K$. Both $t$ and $t_j$ belong to $[0,1/2]$, so $|\log(1-t)-\log(1-t_j)|\le96/\sqrt M$. Including the factor $(1-t)^{\beta-1}$ and using the reflected estimates on the other half gives
\[
 \left|\log\frac{\mu_j d}{w_{\rm J}(t_j)}\right|
 \le \frac{96T}{\sqrt M}.
\]

For a unit input $\ket c$ write $f=\sum_{n<N}c_np_n$ and set $f_s(t)=f(t_j)$ on $I_j$. Taylor expansion at $t$ and \Cref{lem:jacobi-weighted-derivative} give
\[
 \|f_s-f\|_w
 \le \sum_{k\ge1}\frac{(144u)^k}{k!}
 =e^{144u}-1 .
\]
On $I_j$, $J_M U_{\rm J}\ket c$ equals $\sqrt{w_{\rm J}(t)}\,f_s(t)\sqrt{w_{\rm J}(t_j)/(d\mu_j)}$. The last factor is between $e^{-48u}$ and $e^{48u}$. Using $\|f\|_w=1$ in the triangle inequality gives $\|J_M U_{\rm J}-F_N\|\le e^{192u}-1$. Since $u\le\epsilon/2^{16}$, this is less than $\epsilon/256$. The isometries $J_M$ and $F_N$ then imply that every singular value of $U_{\rm J}$ lies within $\epsilon/256$ of one. Squaring gives the stated bound on $U_{\rm J}^\dagger U_{\rm J}$.
\end{proof}

\subsection{Computing the offsets and the diagonal rotation}
\label{app:jacobi-shifted-arithmetic}

We prove \Cref{lem:jacobi-flag-rotation}. Select \(M\) by comparing powers of two with \((2^{16}S/\epsilon)^2\). Since \(A,\delta,\epsilon\) are powers of two, these are exact comparisons of binary rationals on \(O(B_{\rm J})\) bits. The selected \(M\) has \(\log_2 M=O(B_{\rm J})\), and \Cref{eq:jacobi-shifted-input-precision} gives
\[
 \log_2(1/\rho)=O(B_{\rm J}),\qquad
 \log_2(1/\xi)=O(B_{\rm J}).
\]
The parameter words therefore use \(O(B_{\rm J})\) bits, and bisection to precision \(\xi\) takes \(O(B_{\rm J})\) steps.

\paragraph{Computing the offsets.} For a rounded endpoint parameter $x$, solve \Cref{eq:jacobi-offset-calibration} when $0<x\le1/2$. When $1/2<x<1$, compute $r_M(1/2)$ and use the interpolation in $s_M$. Use $1/2$ when $x\ge1$. For $0<x\le1/2$, the root lies in $[x/3,1/2]$ by \Cref{lem:jacobi-offset-bound}. On that interval the magnitude of the derivative of the residual with respect to $r$ is at least $(1-x)(1/2)^{x-2}\ge1$.

Write $s=1-x$. The finite-shift identity for the Hurwitz zeta function~\cite[Eq.~25.11.4]{dlmf} gives the residual
\[
 \zeta(s,r)-\zeta(s,M+r)-M^x/x .
\]
Evaluate each zeta value using Johansson's Euler--Maclaurin formula~\cite[Sec.~2 and Theorem~1]{johanssonhurwitzzeta} with $k=\lceil\log_2(16/\xi)\rceil$ initial terms and $k$ correction terms. For either argument $q\in\{r,M+r\}$, the cited remainder bound is at most $4\pi^{-2k}\le\xi/16$, using $(s)_{2k}\le(2k)^{2k}$, $q+k\ge k$, and $1/2\le s<1$.

If $x$ has $p\ge1$ fractional bits, the bisection endpoints after $h$ steps have denominators dividing $3\cdot2^{p+h}$, so the trial offsets use $O(B_{\rm J})$ bits. Since $x\ge\delta$ and $q\ge\delta/3$, the largest initial term is at most $3/\delta$, and the term with denominator $s-1$ has magnitude at most $\sqrt{M+k+1}/\delta$. The rational correction coefficients have polynomial bit length. Thus interval arithmetic using polynomially many bits evaluates the $O(B_{\rm J})$ terms and $M^x/x$ with total arithmetic error at most $\xi/8$. Including the two remainders gives residual error at most $\xi/4$ in $\operatorname{poly}(B_{\rm J})$ bit operations.

In bisection, if the computed residual has magnitude at most $\xi/2$, the distance to the root is at most $3\xi/4$ by the derivative bound. Otherwise the sign is certified. With $O(\log(1/\xi))$ bisection steps and final rounding error at most $\xi/4$, we obtain each offset to error at most $\xi$ for the rounded parameters in $\operatorname{poly}(B_{\rm J})$ bit operations.

\paragraph{Stability under rounding.} At the root of the offset equation, the magnitude of the partial derivative of the residual in $x$ is at most
\[
 \frac{\sqrt M}{\delta}
 \left(2\log(6M/\delta)+1/\delta\right).
\]
This follows by differentiating the sum and $M^x/x$, using the equation to bound the sum, and using $r\ge x/3$. Together with the derivative bound in $r$, this gives an $M^3$ Lipschitz bound for $s_M(x)$ on the certified parameter range, including the junctions of the continuous interpolation. The selected $M$ ensures the displayed derivative bound is below $M^3$.

In the logarithm of \Cref{eq:jacobi-diagonal-gamma}, all arguments of logarithms and log-gamma functions lie in $[\delta/6,3M]$ along the interpolation from exact parameters and offsets to their approximations. The lower bound for the offsets follows from \Cref{lem:jacobi-offset-bound} and the precision above. The gamma recurrence and log-convexity of $\Gamma$ give
\[
 |\Gamma'(y)/\Gamma(y)|\le 2+6/\delta+\log(3M)
\]
on this range. Differentiating the logarithm of \Cref{eq:jacobi-diagonal-gamma}, treating the two offsets as independent variables, bounds each of its four partial derivatives by $100M^2$. For example, for the left offset the derivative is $-\zeta/d+(\alpha-1)/(j+s_M(\alpha))$. The total perturbation of $\log D_{jj}^2$ is therefore at most $1000M^5\xi<\theta/16$.

\paragraph{Reversible flag rotation.} For each valid label $j$, use \Cref{lem:positive-log-gamma-arithmetic} and the reversible elementary functions to evaluate the logarithm in \Cref{eq:jacobi-diagonal-gamma} on the rounded data. Each term has magnitude $O(M\log M)$, so $O(B_{\rm J})$ integer bits suffice even when terms cancel. With $p=\lceil\log_2(C/\theta)\rceil$ for a sufficiently large absolute constant $C$, use $O(B_{\rm J})$ bits including guards to compute the corresponding flag amplitude to error $O(2^{-2p})$. If the log amplitude falls below $-2p\log 2$ by more than its evaluation error, use zero. Otherwise exponentiate to the stated precision. By \Cref{lem:jacobi-diagonal-average} and the perturbation bound, the true and rounded amplitudes are in $[0,0.8]$. On this interval, $\arccos$ has derivative magnitude at most $5/3$. The amplitude is $\exp(\ell/2)/2$ for $\ell=\log D_{jj}^2$, so its derivative in $\ell$ is at most $0.4$. The parameter perturbation therefore changes twice the angle by at most $\theta/8$. \Cref{lem:success-amplitude-angle} controls the numerical angle error to $O(2^{-p})$.

Compute twice the resulting angle, apply the corresponding binary controlled rotations to the flag, and reverse the arithmetic. This gives error at most $\theta$ on initialized scratch, uniformly on superpositions of valid labels. It costs $O(B_{\rm J}^3)$ gates and $O(B_{\rm J}^2)$ ancilla qubits.

%% file: finite_gate_compilation.tex
\section{Finite gate sets}
\label{app:finite-gate-sets}

\Cref{cor:finite-gate-circuit-compilation} gives two ways to compile one- and two-qubit circuits into a fixed finite library. One uses a shared phase register for rotations, and the other synthesizes each gate with Solovay--Kitaev. We apply the shared register to the Hahn transform in \Cref{cor:hahn-transform-finite-gates} and give the compilation error budgets for the sampling transforms on their selected grids.

\paragraph{Finite gate library.} Fix a finite library containing exact one- and two-qubit decompositions of NOT, CNOT, Toffoli, Hadamard, phase-Clifford gates, and versions controlled on a fixed number of qubits. Include the elementary decompositions of a finite inverse-closed set that generates a dense subgroup of $SU(8)$. This library permits exact reversible Boolean arithmetic and fixed-dimensional Solovay--Kitaev synthesis. For a computed angle, evaluate the angle word in the original circuit and use bit-controlled fixed rotations.

\begin{lemma}[Finite-gate compilation with a reusable phase register]
\label{lem:shared-phase-compilation}
Let \(U\) be a circuit of exact library gates and at most \(R_{\rm ang}\) classically specified rotations of the forms \(R_z(\theta)=e^{-i\theta Z/2}\), \(R_y(\theta)=e^{-i\theta Y/2}\), and \(\operatorname{diag}(1,e^{i\theta})\). Count controlled rotations with a fixed number of controls and inverse rotations in \(R_{\rm ang}\). For \(0<\eta<1/2\), set
\[
 b=\left\lceil\log_2\frac{4\pi(R_{\rm ang}+1)}{\eta}\right\rceil.
\]
There is a circuit \(\bar U\) from the finite library such that for every input state \(\ket\psi\) on the original registers,
\[
 \|\bar U(\ket\psi\ket0_{\rm ph})-(U\ket\psi)\ket0_{\rm ph}\|_2\le\eta.
\]
Here \(\ket0_{\rm ph}\) initializes the \(O(b)\) added workspace qubits. In addition to the original exact gates, the circuit uses \(O(R_{\rm ang}b+b\log^4(b/\eta))\) gates.
\end{lemma}
\begin{proof}
Set the preparation tolerance to \(\eta_{\rm P}=\eta/4\) and use the phase-gradient state
\[
 \ket{\gamma_b}=2^{-b/2}\sum_{z=0}^{2^b-1}e^{-2\pi i z/2^b}\ket z.
\]
Addition of $k$ modulo $2^b$ gives this state the eigenphase $e^{2\pi i k/2^b}$, so a controlled addition implements a phase while preserving the register~\cite{namsumaslov}. With the addend supplied, the addition and the uncomputation of its carries use $O(b)$ Boolean gates.

For $R_z(\theta)$, precompute an integer $k$ within one of $2^b\theta/(4\pi)$. Add $-k$ or $k$ according to the target bit, reducing the addends modulo $2^b$. For $\operatorname{diag}(1,e^{i\theta})$, choose an integer within one of $2^b\theta/(2\pi)$ and add it only on the one branch. In both cases, evaluating the quotient to error at most $1/4$ and rounding suffices. For $R_y(\theta)$, conjugate $R_z(\theta)$ by the exact Clifford $\mathsf S\mathsf H$, where $\mathsf H$ is Hadamard and $\mathsf S=\operatorname{diag}(1,i)$. On a controlled call, condition the additions on the controls. The Cliffords then cancel on inactive branches, and the signed additions preserve the phases specified by $R_z(\theta)$ on active branches. Each rotation has operator-norm error at most $2\pi 2^{-b}$ on the exact phase state.

The phase-gradient state is a product of $b$ one-qubit states prepared by Hadamards and known phase gates. For a phase gate $V$, the extension $\operatorname{diag}(V,V^\dagger)$ has determinant one and applies $V$ with its specified phase on an added zero qubit. Use an identity spectator qubit when embedding the extension into $SU(8)$. The fixed-dimensional Solovay--Kitaev theorem~\cite[Sec.~5]{dawsonnielsen} gives a word of length $O(\log^4(b/\eta_{\rm P}))$ for accuracy $\eta_{\rm P}/b$. Telescoping over these $b$ approximations gives a preparation $\bar P$ of cost $O(b\log^4(b/\eta_{\rm P}))$ and $\|\bar P\ket0_{\rm ph}-\ket{\gamma_b}\ket0_{\rm scratch}\|_2\le\eta_{\rm P}$.

With the exact phase state, the compiled rotations give a circuit \(U_b\) on the original registers and preserve the added workspace. Success tests and reflections act only on the original registers. Telescoping the rotations gives \(\|U_b-U\|\le 2\pi R_{\rm ang}2^{-b}\). Using \(\bar P\) and \(\bar P^\dagger\) at the beginning and end adds at most \(2\eta_{\rm P}\) by unitarity. The joint-state error is therefore bounded by
\[
 2\pi R_{\rm ang}2^{-b}+2\eta_{\rm P}
 \le \frac{\eta}{2}+\frac{\eta}{2}=\eta.
\]
The estimates also hold with an untouched reference register. Reusing the carry and preparation scratch registers gives \(O(b)\) added workspace. The rotations cost \(O(R_{\rm ang}b)\) gates, and preparation and its inverse cost \(O(b\log^4(b/\eta))\) gates.
\end{proof}

\begin{corollary}[Finite-gate compilation of elementary-gate circuits]
\label{cor:finite-gate-circuit-compilation}
Let \(U\) be a circuit of \(G\ge1\) one- and two-qubit gates, let \(0<\eta<1/2\), and set \(\ell=\log_2(2+G/\eta)\). There are two implementations \(\bar U\) from the finite library that satisfy, for every input state \(\ket\psi\) on the original registers,
\[
 \|\bar U(\ket\psi\ket0_W)-(U\ket\psi)\ket0_W\|_2\le\eta,
\]
where \(W\) is the added workspace. Compilation with a shared phase register uses \(O(G\ell+\ell^5)\) gates and \(O(\ell)\) added ancilla qubits. Gatewise compilation uses \(O(G\ell^4)\) gates and \(O(1)\) added ancilla qubits.
\end{corollary}
\begin{proof}
\emph{Shared phase register.} By Vatan and Williams's two-qubit gate decomposition~\cite[Theorem~5]{vatanwilliams}, each two-qubit gate is a constant-size product of CNOT and one-qubit gates up to a scalar phase. Euler decomposition expresses each one-qubit gate as a scalar phase times three rotations about the \(y\) and \(z\) axes. Implement each scalar phase \(e^{i\theta}\) by applying \(\operatorname{diag}(1,e^{i\theta})\) to one reusable qubit kept in \(\ket1\), then return that qubit to zero at the end. This gives \(O(G)\) exact library gates and \(R_{\rm ang}=O(G)\) rotations. In \Cref{lem:shared-phase-compilation} we have \(b=O(\ell)\) and \(\log_2(b/\eta)=O(\ell)\), giving the first gate and ancilla bounds.

\emph{Gatewise compilation.} Pad each one-qubit gate with an identity. For each two-qubit gate \(V\), apply Solovay--Kitaev synthesis~\cite[Sec.~5]{dawsonnielsen} to its determinant-one extension \(\operatorname{diag}(V,V^\dagger)\). The extension applies \(V\) with its specified phase on the zero-initialized auxiliary qubit. Synthesizing each extension to operator-norm error at most \(\eta/G\) gives joint-state error at most \(\eta\) by telescoping. Each extension costs \(O(\ell^4)\) gates, and the same auxiliary qubit serves for the whole circuit.
\end{proof}

\begin{corollary}[Finite-gate Hahn transform]
\label{cor:hahn-transform-finite-gates}
Use the input format of \Cref{sec:hahn-transport-implementation} at tolerance \(\epsilon/2\). A circuit from the finite library implements the Hahn transform of \Cref{thm:main} with joint-state error at most \(\epsilon\), including the added ancilla qubits. It uses \(\widetilde O(B^6)\) gates and \(\widetilde O(B^2)\) ancilla qubits, where \(B\) is the bit bound of \Cref{thm:main} at tolerance \(\epsilon\).
\end{corollary}
\begin{proof}
Take the circuit of \Cref{thm:main} at tolerance \(\epsilon/2\), with \(G=\widetilde O(B^5)\) elementary gates. Apply the shared phase register construction of \Cref{cor:finite-gate-circuit-compilation} with \(\eta=\epsilon/2\) to obtain joint-state error at most \(\epsilon\). Since \(\ell=O(B)\), the compiled circuit uses \(O(GB+B^5)=\widetilde O(B^6)\) gates and adds \(O(B)\) ancilla qubits. Including the original ancillas gives \(\widetilde O(B^2)\) in total.
\end{proof}

\paragraph{Compiling circuits with a fixed output grid.} Either construction of \Cref{cor:finite-gate-circuit-compilation} applies for the same compilation tolerance \(\eta\). When the output map is independent of the tolerance, one may use \(\epsilon/2\) for the original circuit and \(\eta=\epsilon/2\) for compilation.

For the sampling transforms, select the output grids at tolerance \(\epsilon\) and use \(\eta=\epsilon/4\). For \Cref{alg:jacobi}, the circuit error in \Cref{eq:jacobi-amplified-output-error} is at most \(9\epsilon/64\), and normalization adds at most \(\epsilon/256\). The same sum bounds the continuum error by \Cref{eq:jacobi-shifted-embedding,lem:jacobi-shifted-sampling}. The generalized Jacobi, Chebyshev, and Gegenbauer circuits inherit the Jacobi budget through exact relabeling and phase operations. For \Cref{cor:legendre-grid}, the grid approximation, normalization, and integer Hahn circuit contribute at most \(\epsilon/8\), \(\epsilon/8\), and \(\epsilon/2\), respectively. For \Cref{thm:spherical-midpoint}, use the same \(M,K\) and run the integer Hahn subroutine at tolerance \(\epsilon/4\). The grid approximation and normalization each contribute at most \(\epsilon/4\), so the elementary-gate circuit on these grids has error at most \(3\epsilon/4\). In each case adding the compilation error gives total error at most \(\epsilon\). In the spherical circuit, the Hahn call at tolerance \(\epsilon/4\) still has bit bound \(O(B_{\rm sph})\).